\documentclass[journal]{IEEEtran}
\usepackage{amsmath,amsfonts,amssymb,amsthm,mathtools}
\usepackage{graphicx,booktabs,cite,xcolor,url,flafter}
\usepackage[caption=false,font=footnotesize]{subfig}
\newtheorem{theorem}{Theorem}
\newtheorem{corollary}{Corollary}
\newtheorem{proposition}{Proposition}
\newcommand{\E}{\mathbb{E}}
\newcommand{\Rsec}{R_{\mathrm s}}
\newcommand{\Hset}{\mathcal H}
\newcommand{\Pset}{\mathcal P}
\usepackage{bm,etoolbox}

\begin{document}
\pagestyle{headings}
\title{\parbox{\textwidth}{\centering\fontsize{19}{23}\selectfont Secrecy-Optimal Charging for Nonlinear\\[0pt]Energy-Harvesting Uplinks: Power Distributions,\\[0pt]Waveform Design, and Clipping}}
\author{Ahmed El Shafie,~\IEEEmembership{Senior Member,~IEEE}\thanks{Apple Inc., San Diego, CA, USA (e-mail: ahmed.salahelshafie@gmail.com)}}
\markboth{A. El Shafie: Secrecy-Optimal Charging for Nonlinear Energy-Harvesting Uplinks}{A. El Shafie: Secrecy-Optimal Charging for Nonlinear Energy-Harvesting Uplinks}
\maketitle
\begin{abstract}
A radio-frequency beacon powers a confidential uplink transmitter and a cooperative jammer. Stronger jamming can reduce secrecy by degrading the intended receiver's rate more than the eavesdropper's. With fixed energy utilization, we optimize the common charging-power distribution under mean and peak constraints, which determines both uplink powers. For continuous memoryless rectifiers, a one-dimensional search and at most three charging-power levels suffice for global optimality. With perfect instantaneous eavesdropper channel state information (CSI), we derive polynomial-root solutions for affine 4th-order, affine 6th-order, and piecewise rectifiers. We characterize diode load power, feasible moments, and the minimum peak under source saturation. For independent Rayleigh eavesdropper links with statistical CSI, we derive exact secrecy outage probability (SOP) and an average secrecy rate (ASR) benchmark involving exponential integrals. With aged CSI, we derive conditional SOP, polynomial-root solutions for an aged jammer link alone on piecewise-affine boundaries, and a series with a truncation bound for two aged links. Without eavesdropper CSI or statistics, we maximize the intended receiver rate under jamming and reception constraints without guaranteeing secrecy. Fej\'er and Jackson smoothing with spectral factorization construct asymptotically optimal finite-tone waveforms satisfying mean and peak constraints. A complete weighted circular-shift Zadoff--Chu basis spans the unrestricted multisine space. For Lipschitz rectifiers and known gains, the distribution-optimality gap and optimal clipping advantage have $O(1/N)$ upper bounds for $N$ unrestricted tones. In the sensitivity-and-saturation example, distribution optimization reduces SOP from $15.52\%$ with optimized Gaussian clipping to $9.87\%$. With perfect CSI, 63-tone Jackson synthesis achieves an ASR within $0.27\%$ of the grid-optimized benchmark.
\end{abstract}
\section{Introduction}
A radio-frequency (RF) beacon can power both a confidential transmitter and its cooperative jammer. Increasing the peaks of their common charging waveform may activate one rectifier while driving the other into saturation. During the uplink, the jammer (Jim) transmits artificial noise to impair reception at the eavesdropper (Eve), but this noise also reaches the legitimate receiver (Bob). At fixed source power, stronger jamming improves secrecy only if it reduces Eve's rate more than Bob's. Charging-waveform design must therefore account for both harvested powers.

The Third Generation Partnership Project (3GPP) Release 19 Ambient Internet of Things (IoT) supports devices that backscatter an externally supplied carrier, and its study considered active architectures~\cite{ambient3gpp,ambienthighlights}. IEEE P802.11bp addresses Ambient Power Communication (AMP) for energy-harvesting Wi-Fi stations~\cite{wifiamp}. Differences in charging-link gains, rectifier sensitivities, and saturation levels motivate common-waveform design for our active source and jammer, an architecture distinct from Release 19 passive backscatter.

Nonlinear energy harvesting (EH) creates a dependence on the distribution of instantaneous RF power, even when the mean radiated power is fixed. At low rectifier input powers, higher-order envelope moments can improve rectification~\cite{clerckx16}. Measurements with fixed direct-current (DC) transmitter input power also show that high waveform peaks can reduce end-to-end efficiency~\cite{ayir21}. A high peak-to-average power ratio (PAPR) increases the power-amplifier (PA) headroom requirement, and clipping can generate out-of-band (OOB) emissions~\cite{kageyama20}. In simultaneous wireless information and power transfer (SWIPT), prior work models rectifier saturation~\cite{boshkovska15} and sensitivity~\cite{alevizos18} and optimizes signals for multiple nonlinear harvesters~\cite{morsi20,shanin22}. Prior work on wireless-powered secrecy includes cooperative jamming~\cite{liu16,moon17} and beamforming~\cite{chen17}, as well as nonlinear EH in cooperative networks and networks with untrusted harvesters~\cite{sensors20,nguyen24}. Unlike harvested-power maximization or designs with prescribed minimum harvested outputs, secrecy optimization can favor an intermediate harvested power at Jim. The central question is how closely a peak-limited, finite-tone waveform can approach the best joint harvest allocation and whether clipping can improve that approximation.

We first optimize the charging-power distribution over the harvest region determined by the rectifiers and charging links, with an objective determined by the available channel state information (CSI) about Eve. We then synthesize finite-tone waveforms under the same power constraints, using the distribution optimum to quantify the effects of tone count, phase restrictions, and clipping.

The diode-based multisine design in~\cite{clerckx16} provides a basis for waveform optimization. Huang and Clerckx~\cite{huang17multisine} considered weighted-sum and minimum harvested voltage objectives for multiple receivers. Ilter et al.~\cite{ilter24} embed information in an orthogonal frequency-division multiplexing (OFDM) power-transfer waveform. We instead use the charging interval exclusively for energy transfer and examine Zadoff--Chu (ZC) phase constraints on its tones. A finite tone count or prescribed phase relationships can restrict attainable charging-power distributions even when the coefficients satisfy the peak constraint directly. Clipping can improve secrecy by enlarging this distribution family, but spectral regrowth can increase occupied bandwidth at the same input-tone count. Its optimal advantage vanishes as the unrestricted tone count increases. In cellular and Wi-Fi multicarrier transmitters, tone count, tone spacing, PA headroom, and emission constraints limit the radiated charging waveform. Zhang and Clerckx~\cite{zhang23pa} optimize waveforms with joint PA and rectifier nonlinearities, while Khattak et al.~\cite{khattak26hybrid} jointly design waveforms and hybrid beamforming for end-to-end power consumption. In contrast, our study establishes secrecy benchmarks under ideal radiated-power constraints.

Our main contributions are as follows.
\begin{itemize}
\item We characterize the joint source and jammer harvest region under fixed mean and peak charging-power constraints. Through an exact dual formulation, we show that at most two charging-power levels suffice to maximize any linear combination of the harvested powers. By exploiting the nondecreasing secrecy rate with respect to source harvest at fixed jammer harvest, we reduce the charging-power distribution optimization to a one-dimensional search and prove that at most three charging-power levels suffice to achieve the global secrecy optimum for continuous memoryless rectifier models.
\item For affine 4th-order rectifier models, we reduce secrecy optimization to a quadratic-root search over the second moment of the normalized charging power. We distinguish the diode-current metric from resistive load power and characterize the exact feasible moment region for 6th-order rectification. For affine 6th-order uplink powers and known gains, boundary polynomials of degree at most six give the global optimum. For rectifiers with sensitivity and saturation thresholds, we characterize the joint harvest polygon and obtain a finite-candidate secrecy optimum. Under the nested-threshold and favorable-gain assumptions, we characterize the minimum charging peak required to attain the source-saturated secrecy bound when that bound is attainable.
\item With perfect instantaneous Eve CSI, we maximize secrecy per channel state. For independent Rayleigh links to Eve with statistical CSI, we derive exact secrecy outage probability (SOP), a global quartic-root search for piecewise rectifiers, and exact conditional average secrecy rate (ASR) in terms of exponential integrals. For aged CSI on either link to Eve, we derive exact conditional SOP expressions using Laplace transforms and Marcum $Q$ functions. When only the jammer link estimate is aged, a polynomial-root search of degree at most six gives the global optimum on a piecewise-affine harvest boundary, with degree at most five for a saturated source. When both links have aged estimates, we obtain a convergent double series with an explicit truncation bound. The same harvest-boundary reduction applies to these CSI models for continuous memoryless rectifiers. We also characterize high signal-to-noise ratio (SNR) outage limits and derive a finite-support design maximizing Bob's rate under minimum jammer-power and reception constraints when neither Eve CSI nor channel statistics are available. This design does not guarantee positive secrecy without additional information about Eve.
\item We extend the distribution analysis to an absolute PA output-peak constraint with variable mean power and establish the corresponding finite-support bounds. For multiple cooperative jammers with affine 4th-order rectifier models, the aggregate interference remains affine in the common charging-power moment, so the quadratic-root solution and two-level construction remain applicable. For orthogonal uplinks with fixed jammer assignments, the weighted-sum and minimum secrecy-rate objectives also reduce to scalar optimization.
\item Positive-kernel smoothing and spectral factorization construct finite-tone waveforms approaching any admissible charging-power distribution, preserving the period-average power and instantaneous peak constraint without clipping. For $N$ tones, we establish an $O(N^{-1/2})$ Fej\'er $L^1$ error bound for two-level targets and a sharper $O((\log N)/N)$ bound for bounded-variation targets. For the latter targets, Jackson smoothing gives an $O(1/N)$ error bound. The resulting harvested powers and secrecy rates converge to those of the target distribution. For Lipschitz rectifier responses and known uplink gains, we further derive an explicit inverse-tone-count bound on the gap to the global distribution optimum and its fading-average counterpart under an integrability condition. We also establish convergence after fixed-threshold clipping to the corresponding clipped target.
\item We prove that a complete weighted circular-shift ZC basis realizes every unrestricted multisine waveform, whereas prescribed ZC phases restrict the coefficient space. We express the continuous-time 4th-order envelope moment through aperiodic tone correlations and prove that stronger clipping cannot increase this moment for a fixed input at equal radiated mean power. Allowing clipping nevertheless enlarges the attainable output-envelope family at a given input-tone budget. Its optimal secrecy advantage vanishes asymptotically for unrestricted multisines under the ideal power constraints. For Lipschitz memoryless rectifiers and known uplink gains, this advantage has an explicit inverse-tone-count upper bound.
\item We evaluate distribution optimization and waveform synthesis using SOP and ASR. We quantify the effects of sensitivity, saturation, diode-current and load-power mappings, and perfect instantaneous, aged, and statistical Eve CSI on the distribution benchmark. We compare finite-tone budgets, phase restrictions, clipping, and fixed-mean and absolute-peak constraints, reporting gaps to numerical distribution benchmarks for the best waveform candidates found.
\end{itemize}

\section{System Model and Problem Formulation}\label{sec:eh-hardware}

\begin{figure*}[!t]
\centering
\includegraphics[width=0.73\textwidth]{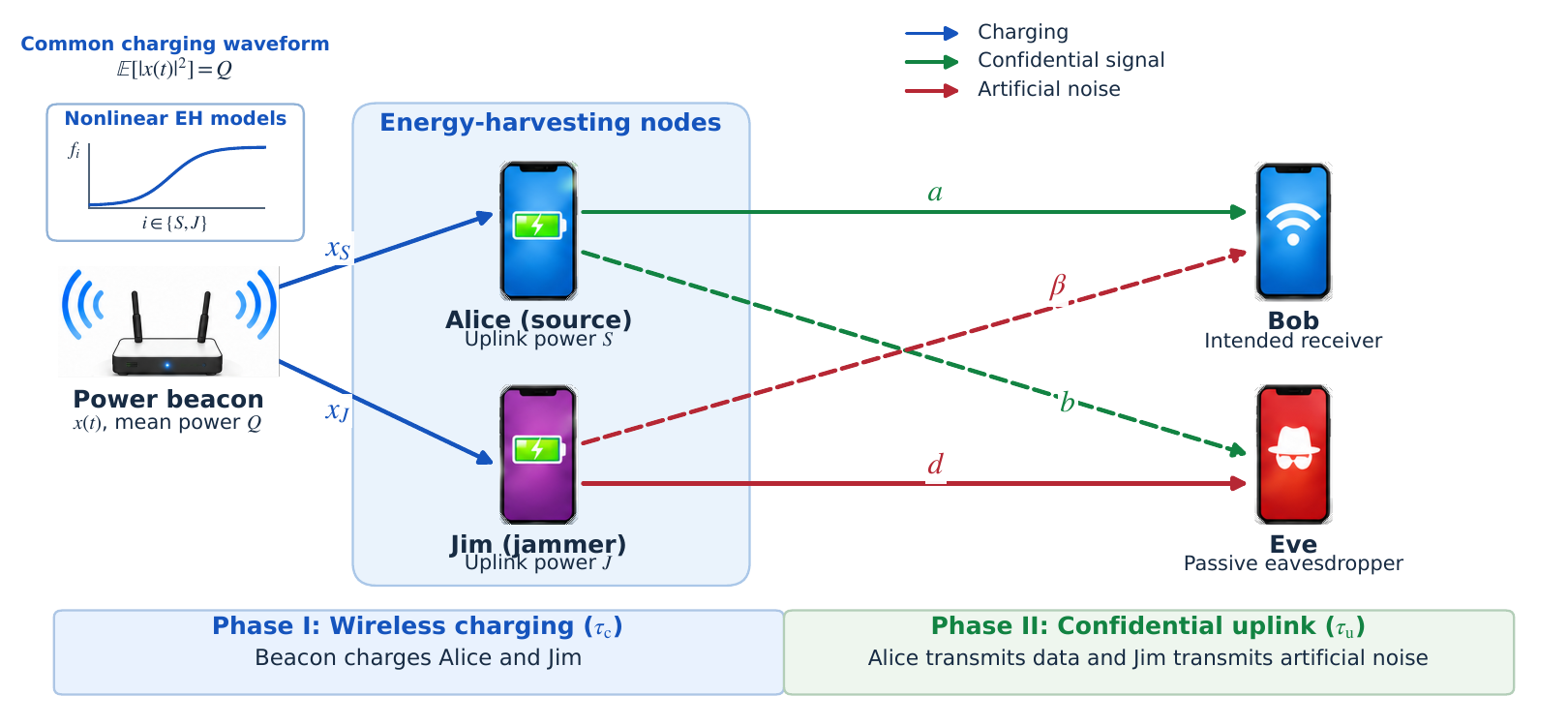}
\caption{Wireless-powered confidential uplink with a common charging beacon and a cooperative jammer. Alice and Jim harvest energy during $\tau_{\mathrm c}$ and transmit during $\tau_{\mathrm u}$. The charging inputs $x_S$ and $x_J$ denote the mean received powers in rectifier-model units. The uplink power gains $a$, $b$, $\beta$, and $d$ are defined in Section~\ref{sec:uplink_power}. The rectifier characteristic is illustrative, and the two nodes may have different responses.}
\label{fig:system_model}
\end{figure*}

As shown in Fig.~\ref{fig:system_model}, during a charging interval of duration $\tau_{\mathrm c}$, the beacon powers a confidential source, Alice (index $S$), and a cooperative jammer, Jim (index $J$). During the uplink interval of duration $\tau_{\mathrm u}$, the beacon is silent, the source transmits to Bob, and Jim transmits independent artificial noise that also reaches Bob. Eve passively receives the uplink. Both harvesting nodes have ideal short-term buffers and use all available transmission energy within the same frame. Fixed utilization factors account for conversion and circuit losses. Energy storage across frames would couple decisions through energy-causality constraints and is outside the harvest-then-transmit model.
The source and Jim receive the public charging waveform through different frequency-flat channels, as when the occupied charging bandwidth is small relative to each link's coherence bandwidth. Neither Bob nor Eve harvests energy, and the uplink devices have no other power supply. A common charging waveform avoids separate charging beams and couples the two harvested powers. The controller knows the charging-link gains, rectifier responses, and Bob's uplink gains before choosing the charging distribution. These gains remain constant within each frame. The available uplink CSI determines which secrecy objective the controller can optimize.

A rectenna consists of an antenna, matching network, nonlinear rectifier, DC filter, and load, often followed by storage and regulation. RF-to-DC conversion depends on the diode junction, impedance matching, and load and regulator limits~\cite{clerckx16,boshkovska15,alevizos18}. The linear, diode, sigmoid, and piecewise models describe different aspects of the same circuit response.

For a linear rectifier, fixed mean input power gives the same mean output for every envelope. The sigmoid uses circuit-dependent fitted parameters to describe saturation, and the piecewise model describes activation and saturation thresholds. Neither fitted response is equivalent to the diode-current equation.

A response measured as a function of average RF input power does not necessarily describe the response to a rapidly varying envelope. Averaging a static response over instantaneous input powers is an adopted memoryless model, appropriate when the envelope varies slowly relative to the relevant conversion dynamics or when the response is calibrated for such envelope variations. The diode expansion instead averages the passband moments over carrier cycles under the assumed steady-state conditions. These are distinct modeling assumptions.

Table~\ref{tab:eh-hardware2} summarizes how each model responds to changes in the charging envelope. Frequency-selective matching, junction capacitance, amplification, and filtering can change these predictions.

\begin{table}[!t]\centering
\caption{Energy-harvesting models and waveform relevance.}\label{tab:eh-hardware2}
\footnotesize\setlength{\tabcolsep}{3pt}
{\setlength{\tabcolsep}{3pt}\renewcommand{\arraystretch}{1.12}\begin{tabular}{|p{0.19\columnwidth}|p{0.34\columnwidth}|p{0.36\columnwidth}|}
\hline
Model & Waveform implication & Physical interpretation\\\hline
Linear & Same DC at equal received mean power & Locally constant conversion efficiency\\\hline
Sigmoid & Nonlinear distribution effect only under the adopted memoryless mapping & Fitted gradual activation and saturation\\\hline
Piecewise threshold/saturation & Clipping can shift time into useful operating range & Approximate startup and output limitation\\\hline
Diode moments & 2nd-, 4th-, and optionally 6th-order RF moments influence DC output & Diode current expansion and load model\\\hline
\end{tabular}}
\end{table}

\subsection{Charging-Power Distribution and Harvested Energy}
Let $x(t)$ denote the complex baseband waveform radiated by the beacon and $Q>0$ its fixed mean power. We define the normalized instantaneous power as $T=|x(t)|^2/Q$ and let $P$ denote its distribution over a charging interval. The feasible distributions satisfy
\begin{equation}\label{eq:feas}
P\in\Pset_M:\quad 0\le T\le M,\quad\E_{P}[T]=1,\quad M\ge 1,
\end{equation}
where $\Pset_M$ is the feasible set and $\E_P[\cdot]$ is expectation with respect to $P$. When no subscript is specified, the expectation is taken over the distribution under consideration. The actual PAPR is $M_{\rm act}=\operatorname{ess\,sup}_{T\sim P}T\le M$, with equality only if the peak cap is attained. Both quantities are expressed in linear units. The support points are power levels and their probabilities are time fractions, not individual tones.

For a two-level distribution $T\in\{\ell,u\}$ with probabilities $p$ and $1-p$, the mean constraint gives $p\ell+(1-p)u=1$. Switching and filtering these amplitude levels in a bandlimited waveform can change the distribution.

\par {For proper complex Gaussian excitation, the normalized power $Z\sim\mathrm{Exp}(1)$ has a unit-mean exponential distribution. Hard clipping at normalized power threshold $c>0$ followed by normalization to unit mean gives $T_c=\min(Z,c)/(1-e^{-c})$, whose actual PAPR is $M_c=c/(1-e^{-c})$. Without clipping, the Gaussian waveform cannot satisfy a finite hard peak constraint.}

\par {More generally, let $U_\iota=|z_\iota(t)|^2/\E[|z_\iota(t)|^2]$ denote the normalized power of the complex waveform $z_\iota(t)$ in family $\iota$ before clipping. After clipping and normalization to unit mean, we have
\begin{equation}\label{eq:genericclip}
T_{\iota,c}=\frac{\min\{U_\iota,c\}}{\E[\min\{U_\iota,c\}]},\quad
M_{\iota,c}=\operatorname{ess\,sup}T_{\iota,c}\le M.
\end{equation}
The resulting waveform is feasible only if its PAPR does not exceed $M$. For deterministic waveforms, the expectations are time averages.}

\par {In the following, we compare the clipped proper Gaussian waveform with the optimal charging-power distributions under the same mean and peak constraints.}

For a periodic waveform, $P$ is induced by uniform sampling over a complete period. We choose the tone spacing and charging duration so that the charging interval contains an integer number of periods, avoiding partial-period energy corrections. An $N$-tone beacon uses
\begin{equation}\label{eq:multisine-signal}
x_N(t)=\sqrt Q\sum_{k=0}^{N-1}w_ke^{\mathrm j2\pi k\Delta f t},\quad \sum_k|w_k|^2=1,
\end{equation}
where $w_k$ is the complex coefficient of tone $k$, $\Delta f>0$ is the tone spacing, and $\mathrm j=\sqrt{-1}$. The sum extends over $k=0,\ldots,N-1$. Clipping can introduce frequency components outside the $N$ input tones. The input-tone count refers to the waveform before clipping, whereas the peak constraint applies to the normalized radiated output. The continuous-time envelope, rather than only its nominal samples, determines the harvested power in the assumed model.

For device $i\in\{S,J\}$, let $x_i$ denote the mean received charging power in the units of the rectifier model and let $t$ denote a realization of $T$. Each device has its own frequency-flat, memoryless harvesting response, given by
\begin{equation}\label{eq:harvest}
F_i(t)=f_i(x_i t),\qquad H_i(P)=\int_0^{M}F_i(t)\,dP(t),
\end{equation}
where $f_i$ is the continuous normalized rectifier response and $H_i(P)$ is its mean normalized output. The input $x_i$ is normalized for fitted responses; the physical input power $P_{\rm RF,i}$ in watts is used for the diode circuit. Let $\omega_{H,i}>0$ denote the scale that converts this output to watts. The energy harvested during the charging interval is
\begin{equation}\label{eq:energybalance}
E_i^{\mathrm{harv}}=\tau_{\mathrm c}\omega_{H,i}H_i(P),\qquad i\in\{S,J\}.
\end{equation}

\subsection{Joint Harvest Region and Its Boundary}
The set of harvest pairs that the beacon can achieve is
\begin{equation}\label{eq:region}
\Hset_M=\left\{(H_S(P),H_J(P)):P\in\Pset_M\right\}.
\end{equation}
The feasible measure set is compact and convex, and the harvests are continuous linear expectations. Hence, $\Hset_M$ is compact and convex. Related multiuser wireless power transfer (WPT) formulations exploit this convex structure~\cite{shanin22,morsi20}. The following dual characterization describes the boundary needed for secrecy optimization.

\begin{proposition}[Supporting boundary of the harvest region]\label{thm:support}
For $M>1$, support weights $\mathbf c_{\rm h}=(c_{\rm h,S},c_{\rm h,J})^\top\in\mathbb R^2$, harvest vector $\mathbf h=(h_S,h_J)^\top$, and $G_{\rm h}(t)=c_{\rm h,S}F_S(t)+c_{\rm h,J}F_J(t)$,
\begin{equation}\label{eq:dual}
\max_{\mathbf h\in\Hset_M}\mathbf c_{\rm h}^\top\mathbf h =
\min_{\lambda_{\rm h}\in\mathbb R}\left\{\lambda_{\rm h}+\max_{t\in[0,M]}[G_{\rm h}(t)-\lambda_{\rm h}t]\right\}.
\end{equation}
There exists a maximizing distribution with at most two normalized instantaneous beacon power levels $\ell\le1\le u$, with probabilities
\begin{equation}\label{eq:probabilities}
\Pr(T=\ell)=\frac{u-1}{u-\ell},\qquad
\Pr(T=u)=\frac{1-\ell}{u-\ell}.
\end{equation}
If the two levels coincide at $1$, or if $M=1$, the sole required level is $T\equiv1$.
\end{proposition}
\begin{proof}
For any real slope $\lambda_{\rm h}$, the inequality
$G_{\rm h}(t)\le\lambda_{\rm h}t+\max_{t_0\in[0,M]}[G_{\rm h}(t_0)-\lambda_{\rm h}t_0]$ bounds $\E[G_{\rm h}(T)]$ from above because $\E[T]=1$. The least concave majorant of $G_{\rm h}$ at $1$ is the upper boundary of $\operatorname{conv}\{(t,G_{\rm h}(t)):0\le t\le M\}$ at that point. Since $1\in(0,M)$, a finite supporting slope exists and attains the minimum in (\ref{eq:dual}). A point on this upper boundary is either on the curve itself or on a chord joining two contact points on opposite sides of $1$. The normalization and mean constraints then give (\ref{eq:probabilities}).
\end{proof}

\subsection{Uplink Transmit Powers and Secrecy Rate}\label{sec:uplink_power}

Let $0<\xi_i\le1$ denote the fixed fraction of the harvested energy available for RF transmission after storage, circuit, and conversion losses. Since each device uses all this available energy during the uplink interval, its mean transmit power is
\begin{equation}\label{eq:powerbalance}
P_i^{\mathrm{tx}}=\frac{\xi_iE_i^{\mathrm{harv}}}{\tau_{\mathrm u}}
=\underbrace{\frac{\xi_i\tau_{\mathrm c}\omega_{H,i}}{\tau_{\mathrm u}}}_{\rho_i}H_i(P).
\end{equation}
We denote the uplink transmit powers of the source and Jim by $S=\rho_SH_S(P)$ and $J=\rho_JH_J(P)$, respectively. The fixed durations and utilization factors determine both uplink powers from the charging distribution. For example, a continuous normalized logistic response with slope $\kappa_i>0$, based on~\cite{boshkovska15}, is
\begin{equation}\label{eq:logistic}
f_i(u)=\frac{\sigma(\kappa_i(u-1))-\sigma(-\kappa_i)}{1-\sigma(-\kappa_i)},\quad \sigma(z)=\frac{1}{1+e^{-z}}.
\end{equation}
During the uplink, the source transmits a Gaussian-coded confidential message with mean power $S$, and Jim transmits independent Gaussian artificial noise with mean power $J$. Neither receiver knows the jamming-noise realization, so both treat it as additive noise. We normalize the uplink power gains by the corresponding receiver-noise power so that the noise term is unity. For fixed and known uplink gains, the achievable Gaussian wiretap secrecy rate is
\begin{equation}\label{eq:secrecy}
\Rsec(S,J)=\left[\log_2\frac{1+aS/(1+\beta J)}{1+bS/(1+dJ)}\right]^+,
\end{equation}
where $a$ and $b$ are the noise-normalized source-to-Bob and source-to-Eve power gains, respectively, and $\beta$ and $d$ are the corresponding jammer gains. The positive part is denoted by $[x]^+=\max\{x,0\}$, and $\Rsec$ is measured in bits per channel use (bits/channel use). For the favorable-gain special cases considered below, we assume $a>b>0$ and $d>\beta>0$, representing a stronger source link to Bob and a stronger jamming link to Eve, with nonzero jamming interference at Bob. \begingroup
These inequalities are sufficient but not necessary for positive secrecy. For $S>0$, the secrecy rate is positive if and only if
\begin{equation}\label{eq:generalpositive}
a(1+dJ)>b(1+\beta J).
\end{equation}
In particular, a positive secrecy rate is possible even when $a\le b$, provided that $ad>b\beta$ and $J>(b-a)/(ad-b\beta)$. In the subsequent fading analysis, the favorable gain ordering can fail in individual realizations.
\endgroup

With fixed charging and uplink durations, the distribution-level design variable is $P$. The subsequent waveform design realizes this distribution using finite-tone coefficients. We fix the energy-use fractions to isolate the influence of the charging waveform on the relative powers available at the source and Jim. Both uplink powers are therefore determined by the common charging waveform. Separate charging beams and battery scheduling remain outside the scope of this work. Under fixed energy utilization, the problem is
\begin{equation}\label{eq:problem}
\max_{P\in\Pset_M}\ \Rsec\left(\rho_S H_S(P),\rho_J H_J(P)\right).
\end{equation}

Maximizing secrecy and maximizing both harvested powers are generally different objectives. In particular, the optimum may lie outside the conventional Pareto boundary when additional jammer power reduces secrecy. Proposition~\ref{thm:support} accounts for this possibility by allowing negative weights. For differentiable $F_i$, two interior contact points satisfy
\begin{equation}\label{eq:tangent}
G_{\rm h}'(\ell)=G_{\rm h}'(u)=\frac{G_{\rm h}(u)-G_{\rm h}(\ell)}{u-\ell},
\end{equation}
if both points attain the global maximum of $G_{\rm h}(t)-\lambda_{\rm h}t$. Equality of the derivatives alone does not guarantee that the line supports the entire curve.

For subsequent waveform comparisons, define the distribution benchmark
\begin{align}\label{eq:distbenchmark}
R_{\mathrm{dist}}^\star&=\max_{P\in\Pset_M}\mathcal R(P),\\
\mathcal R(P)&=\Rsec\big(\rho_SH_S(P),\rho_JH_J(P)\big).
\end{align}
\section{Global Optimization and Three-Level Sufficiency}\label{sec:global}
At a fixed jammer power, increasing the source power cannot reduce secrecy. This property allows us to reduce the distribution optimization to the upper boundary of the joint harvest region. Let $R_S=\partial\Rsec/\partial S$ and $R_J=\partial\Rsec/\partial J$ denote the derivatives with respect to the source and jammer powers, respectively, in the region where the secrecy rate is positive. Differentiating (\ref{eq:secrecy}) gives
\begin{align}\label{eq:partials}
R_S&=\frac{1}{\ln2}\left[\frac{a}{1+\beta J+aS}-\frac{b}{1+dJ+bS}\right]>0,\\
R_J&=\frac{S}{\ln2}\left[\frac{bd}{(1+dJ)(1+dJ+bS)}\right.\nonumber\\
&\hspace{13mm}\left.-\frac{a\beta}{(1+\beta J)(1+\beta J+aS)}\right].
\end{align}
The condition $a(1+dJ)>b(1+\beta J)$ ensures $R_S>0$, whereas $R_J$ can have either sign depending on $J$. Let $[h_-,h_+]$ denote the projection of $\Hset_M$ onto the jammer-harvest axis, with endpoints equal to the minimum and maximum normalized jammer harvests. At each fixed harvest $h$, define the upper source-harvest envelope
\begin{equation}\label{eq:gdef}
g_M(h)=\max_{P\in\Pset_M}\{H_S(P):H_J(P)=h\}.
\end{equation}

The envelope eliminates the source-harvest variable. The next result establishes whether the remaining scalar search can be attained with finitely many power levels.
\begin{theorem}[Global secrecy optimization and three-level sufficiency]\label{thm:three}
For nonnegative uplink gains, the optimal value of (\ref{eq:problem}) is
\begin{equation}\label{eq:1d}
{\max_{h\in[h_-,h_+]}\Rsec\big(\rho_S g_M(h),\rho_J h\big).}
\end{equation}
For every feasible $h$, the envelope has the exact dual
\begin{align}\label{eq:gdual}
g_M(h)=\inf_{\lambda,\nu\in\mathbb R}\Big\{\lambda+\nu h+\max_{0\le t\le M}\big[&F_S(t)\\
&-\lambda t-\nu F_J(t)\big]\Big\}.\nonumber
\end{align}
A global maximizer of (\ref{eq:problem}) can be chosen to employ \emph{at most three distinct instantaneous beacon power levels}, with occurrence probabilities satisfying the average-power constraint in (\ref{eq:feas}).
\end{theorem}
\begin{proof}
At fixed $h$, secrecy is nondecreasing in $H_S$ since $R_S>0$ on the positive branch and the positive-part operation preserves monotonicity. Thus, $(g_M(h),h)$ is optimal at each $h$, giving (\ref{eq:1d}). The maximization in (\ref{eq:gdef}) is linear in the measure subject to $\int dP=1$, $\int t\,dP=1$, and $\int F_J(t)\,dP=h$. Separation of the compact convex moment set gives the dual (\ref{eq:gdual}) without a gap. By the extreme-point characterization~\cite{winkler88}, an optimal extreme measure has at most three support points. If the measure has more than three support points, four disjoint sets of positive measure give a nonzero bounded perturbation, constant on each set, that preserves all three equalities. Perturbing in both directions by a sufficiently small amount preserves nonnegativity and contradicts extremality. A global maximizer exists by compactness and continuity, and replacing it by an extreme optimizer at the same $h$ cannot decrease secrecy.
\end{proof}

Theorem~\ref{thm:three} determines the optimal power distribution. Waveform synthesis additionally requires the phases, switching times, or spectrum. On the differentiable positive-rate branch, let $\ell<1<u$ and $p=(u-1)/(u-\ell)$ be the probability of the lower level. Define $G_{\rm h}(t)=c_{\rm h,S}F_S(t)+c_{\rm h,J}F_J(t)$, where the weights are determined by the secrecy derivatives as follows.
\begin{equation}\label{eq:weights}
c_{\rm h,S}=\rho_SR_S,\qquad c_{\rm h,J}=\rho_JR_J.
\end{equation}
Let $g_{\ell u}=[G_{\rm h}(u)-G_{\rm h}(\ell)]/(u-\ell)$ be the chord slope. For $F_i$ differentiable at both levels, varying each level under the mean constraint gives
\begin{equation}\label{eq:grad}
\frac{\partial\Rsec}{\partial\ell}=p[G_{\rm h}'(\ell)-g_{\ell u}],\quad
\frac{\partial\Rsec}{\partial u}=(1-p)[G_{\rm h}'(u)-g_{\ell u}].
\end{equation}
An interior two-level optimum therefore satisfies (\ref{eq:tangent}) with the weights in (\ref{eq:weights}). At $\ell=0$ or $u=M$, the derivative equality for that level is replaced by the corresponding one-sided Karush--Kuhn--Tucker (KKT) condition. These conditions identify candidate solutions and global optimality for a logistic rectifier requires further analysis.

The boundary reduction applies to general continuous rectifier responses. We next exploit the structure of specific response models to determine the optimal distribution from a smaller set of candidates.

\section{Closed-Form Secrecy Optimization for 4th-Order Rectifiers}\label{sec:fourth-order}
In the weak-input regime, a single moment can determine both harvested powers. We consider the approximation $f_i(z)=\alpha_i z+\gamma_i z^2$, where $\alpha_i$ and $\gamma_i$ are the nonnegative linear and quadratic coefficients of the normalized rectifier response. We assume that this approximation is valid over the entire input interval $0\le z\le x_iM$. With $v=\E[T^2]$ denoting the second moment of the normalized charging power, we obtain
\begin{equation}\label{eq:moment}
H_i=A_i+B_iv,\quad A_i=\alpha_i x_i,\quad B_i=\gamma_i x_i^2.
\end{equation}
Jensen's inequality and $T^2\le MT$ yield $1\le v\le M$. The endpoints are attained by $T\equiv1$ and by $\Pr(T=M)=1/M$, $\Pr(T=0)=1-1/M$, respectively. Mixtures attain every intermediate $v$. Thus, the joint-harvest region is a line segment with $S(v)=s_0+s_1v$, $J(v)=j_0+j_1v$, where $s_0=\rho_S A_S$, $s_1=\rho_S B_S$, $j_0=\rho_J A_J$, and $j_1=\rho_J B_J$ for the 4th-order model.

The affine dependence on the second moment permits an explicit search for the secrecy-maximizing moment.
\begin{corollary}[Quadratic-root solution for affine 4th-order rectifiers]\label{thm:poly}
For the 4th-order model, put
\begin{align*}
{U_4}&=1+\beta J+aS=u_{4,0}+u_{4,1}v,\\
{V_4}&=1+dJ=v_{4,0}+v_{4,1}v,\\
W_4&=1+\beta J=w_{4,0}+w_{4,1}v,\\
Y_4&=1+dJ+bS=y_{4,0}+y_{4,1}v,
\end{align*}
where $S=S(v)$ and $J=J(v)$. For $k=0,1$, the coefficients $u_{4,k},v_{4,k},w_{4,k},y_{4,k}$ denote the constant and linear terms of the corresponding affine functions. Define
\begin{align*}
N_4(v)&={U_4}(v){V_4}(v)=n_{4,0}+n_{4,1}v+n_{4,2}v^2,\\
D_4(v)&=W_4(v)Y_4(v)=d_{4,0}+d_{4,1}v+d_{4,2}v^2,
\end{align*}
where $n_{4,0}=u_{4,0}v_{4,0}$, $n_{4,1}=u_{4,0}v_{4,1}+u_{4,1}v_{4,0}$, $n_{4,2}=u_{4,1}v_{4,1}$, $d_{4,0}=w_{4,0}y_{4,0}$, $d_{4,1}=w_{4,0}y_{4,1}+w_{4,1}y_{4,0}$, and $d_{4,2}=w_{4,1}y_{4,1}$. Let
\begin{equation}\label{eq:qcoeff}
\begin{aligned}
q_0&=n_{4,1}d_{4,0}-n_{4,0}d_{4,1},\quad q_1=2(n_{4,2}d_{4,0}-n_{4,0}d_{4,2}),\\
q_2&=n_{4,2}d_{4,1}-n_{4,1}d_{4,2}.
\end{aligned}
\end{equation}
A global maximizer is attained at one of the endpoints $v=1,M$ or at a feasible real root of $q_0+q_1v+q_2v^2=0$. When $q_2\ne0$, the roots are
\begin{equation}\label{eq:quadratic}
v_{\pm}=\frac{-q_1\pm\sqrt{q_1^2-4q_2q_0}}{2q_2}\quad(q_2\ne0).
\end{equation}
For $q_2=0$ and $q_1\ne0$, test $v=-q_0/q_1$. If $q_2=q_1=0$, the ratio is either monotone or constant, so the endpoints suffice. The objective at each candidate is $[\log_2(N_4(v)/D_4(v))]^+$.
\end{corollary}
\begin{proof}
Since all four factors $U_4,V_4,W_4,Y_4$ are positive on $[1,M]$, both $N_4$ and $D_4$ are positive. Differentiating the logarithm of their ratio gives
\begin{equation}\label{eq:deriv}
\frac{d}{dv}\log_2\frac{N_4(v)}{D_4(v)}
=\frac{N_4'D_4-N_4D_4'}{(\ln2)N_4D_4}
=\frac{q_0+q_1v+q_2v^2}{(\ln2)N_4D_4}. \end{equation}
The cubic terms in the numerator cancel. The continuous secrecy rate attains its maximum on $[1,M]$ either at an endpoint or at a stationary point of the positive branch, unless it is identically zero. The roots in (\ref{eq:qcoeff})--(\ref{eq:quadratic}) and the endpoints thus suffice. If the derivative numerator is identically zero, the ratio is constant and either endpoint is optimal.
\end{proof}

For $M>1$, any $v\in[1,M]$ is realized by $\{\ell,M\}$ with $\ell=(M-v)/(M-1)$ and probabilities $(M-1)/(M-\ell)$ and $(1-\ell)/(M-\ell)$. Indeed, $\E[T^2]=M+(1-M)\ell=v$. For $M=1$, only $T\equiv1$ is feasible. Both harvested powers are nondecreasing in $v$ for $\gamma_S,\gamma_J\ge0$. The 4th-order model is restricted to its weak-input range because it does not describe rectifier saturation.

{Alternatively, every $v\in[1,M]$ can be realized using $T\in\{0,v\}$ with probabilities $\{1-1/v,1/v\}$. The two constructions are equivalent in terms of the moments that determine harvesting in the 4th-order model.}

\section{Diode Current and Load-Power Models}\label{sec:diode-clerckx}
To connect the preceding moment formulation to physical rectification, let $P_{\rm RF,i}$ denote the mean RF input power in watts.
\begingroup
Unlike the fitted harvesting responses, the diode current-balance model explicitly accounts for the feedback of the load voltage~\cite{clerckx16}. We assume a fixed load, a frequency-flat charging link, carrier-cycle averaging, and steady-state operation. With $v=\E[T^2]$ and $w_3=\E[T^3]$, the received passband signal at angular frequency $\omega_c$ and envelope phase $\phi(t)$ is
\begin{equation}\label{eq:diode-rf}
y_i(t)=\sqrt{2P_{\rm RF,i}T(t)}\cos(\omega_ct+\phi(t)),
\end{equation}
and carrier averaging yields
\begin{equation}\label{eq:diode-rf-moments}
\E[y_i^2]=P_{\rm RF,i},\quad \E[y_i^4]=\frac{3}{2}P_{\rm RF,i}^2v,\quad
\E[y_i^6]=\frac{5}{2}P_{\rm RF,i}^3w_3.
\end{equation}
The 4th-order diode-current \emph{metric} of~\cite{clerckx16} is
\begin{equation}\label{eq:clerckx-zdc}
z_{i,\mathrm{DC}}=k_{2,i}R_{a,i}P_{\rm RF,i}+
\frac{3}{2}k_{4,i}R_{a,i}^2P_{\rm RF,i}^2v
=A_i^{\mathrm D}+B_i^{\mathrm D}v.
\end{equation}
The 2nd- and 4th-order diode coefficients are $k_{2,i}$ and $k_{4,i}$, and $R_{a,i}$ is the antenna resistance. The constants $A_i^{\mathrm D},B_i^{\mathrm D}$ collect the fixed and second-moment terms, respectively. The diode-current metric is not the DC load power. If the uplink powers are affine in this metric, Corollary~\ref{thm:poly} and its extension to affine jammer aggregates apply. At second order ($k_{4,i}=0$), the metric is independent of the waveform at fixed mean power, as in the linear model.

The harvest-boundary reduction applies to continuous memoryless EH responses. To relate the moment-based optimization to physical output power, we next consider a resistive diode load.

\subsection{4th-Order Load Power and Secrecy Optimization}
Let $R_{L,i}$ be the load resistance and $I_{0,i}$ the saturation current. We write $\vartheta_i=n_iV_{T,i}$, where $n_i$ is the ideality factor and $V_{T,i}$ is the thermal voltage. For the 4th-order truncation of the ideal diode current-balance equation in~\cite[eqs. (18)--(20)]{clerckx16}, define
\begingroup
\begin{equation}\label{eq:diode-coeff}
g_i=\frac{R_{L,i}}{\vartheta_i},\quad d_{i0}=\frac{R_{a,i}P_{\rm RF,i}}{2\vartheta_i^2},\quad d_{i1}=\frac{R_{a,i}^2P_{\rm RF,i}^2}{16\vartheta_i^4}.
\end{equation}
\endgroup
For positive circuit parameters and nonnegative received RF power, the load current satisfies
\begingroup
\begin{equation}\label{eq:diode-implicit}
\bigl(I_i+I_{0,i}\bigr)e^{g_i I_i}=I_{0,i}\bigl(1+d_{i0}+d_{i1}v\bigr).
\end{equation}
\endgroup
\paragraph{Established diode current mapping and second-moment realization}\label{thm:diode-load}

Under this truncation, the unique nonnegative load current and the corresponding DC load power are
\begin{align}
 I_i(v)&=\frac{W_0\left(g_iI_{0,i}e^{g_iI_{0,i}}
 (1+d_{i0}+d_{i1}v)\right)}{g_i}-I_{0,i},
 \label{eq:diode-lambert}\\
 P_{i,\mathrm{DC}}(v)&=R_{L,i}I_i(v)^2,\qquad 1\le v\le M,
 \label{eq:diode-load-power}
\end{align}
where $W_0$ denotes the principal real branch of the Lambert-$W$ function, which satisfies $W(z)e^{W(z)}=z$. If $d_{i1}>0$, both the current and load power increase strictly with $v$. Any feasible $v$ can be realized using the two power levels
\begin{equation}\label{eq:diode-onoff}
\Pr(T=v)=1/v,\qquad\Pr(T=0)=1-1/v.
\end{equation}

\par \emph{Derivation.} 
The left-hand side of (\ref{eq:diode-implicit}) is strictly increasing in $I_i\ge0$. Substituting $z=g_i(I_i+I_{0,i})$ and solving for the current gives the established Lambert-$W$ expression. Implicit differentiation gives
\begin{equation}\label{eq:diode-current-derivative}
I_i'(v)=\frac{I_{0,i}d_{i1}}{e^{g_iI_i(v)}[1+g_i(I_i(v)+I_{0,i})]}\ge0.
\end{equation}
The derivative is positive if $d_{i1}>0$. The probabilities in (\ref{eq:diode-onoff}) follow directly from the mean and second-moment constraints.

With conversion factors $\Gamma_i=\xi_i\tau_{\mathrm c}/\tau_{\mathrm u}$, the uplink powers are $S(v)=\Gamma_SR_{L,S}I_S(v)^2$ and $J(v)=\Gamma_JR_{L,J}I_J(v)^2$. Unlike the affine model based on the diode-current metric, these powers are generally nonlinear in $v$.
The common moment remains the only charging variable, so the following result gives the exact scalar search for physical load power.
\begin{corollary}[Scalar secrecy optimization for the diode load model]\label{cor:diode-scalar}
The exact optimization under the 4th-order \emph{load} model is
\begin{equation}\label{eq:diode-secrecy-1d}
\max_{1\le v\le M}\Rsec(S(v),J(v)).
\end{equation}
Interior stationary points on the region of strictly positive secrecy rate obey
\begin{equation}\label{eq:diode-stationary}
R_S(S,J)S'(v)+R_J(S,J)J'(v)=0.
\end{equation}
If positive secrecy is attainable, the global maximum occurs at an endpoint or at a stationary point of the positive branch. For positive circuit parameters, the untruncated rate derivative is real analytic near $[1,M]$. Its roots on $[1,M]$ are finite unless it vanishes identically. Since $S$ and $J$ depend on $v$ through Lambert-$W$ functions, the quadratic-root solution of the affine 4th-order model does not generally apply.
\end{corollary}
\begin{proof}
The on/off distribution (\ref{eq:diode-onoff}) realizes every $v\in[1,M]$. The chain rule gives (\ref{eq:diode-stationary}). Continuity gives attainment. The positive Lambert-$W$ arguments and positive logarithm arguments extend analytically to a neighborhood of $[1,M]$. The derivative of the untruncated rate thus has finitely many zeros there unless it is identically zero, in which case either endpoint suffices.
\end{proof}
For $\Gamma_J>0$, $d_{J1}>0$, and a feasible jammer-power requirement $J_{\min}$, the corresponding load current is $I_{J,\min}=\sqrt{J_{\min}/(\Gamma_JR_{L,J})}$. Substituting this current into the current-balance equation gives the minimum required second moment
\begin{equation}\label{eq:diode-minimum-moment}
v_{J,\min}=\frac{(I_{J,\min}+I_{0,J})e^{g_JI_{J,\min}}/I_{0,J}-1-d_{J0}}{d_{J1}}.
\end{equation}
The minimum peak cap is $\max\{1,v_{J,\min}\}$, provided the corresponding inputs remain within the diode model's validity range. If $\beta=0$ and $a\ge b$, increasing $v$ raises the source power and jamming at Eve without adding interference at Bob. Hence, $v^\star=M$ maximizes secrecy. These results hold within the weak-input range of the diode truncation.

\subsection{Clipping and 6th-Order Moment Analysis}
For equal-mean clipping $T_c=\min(T,c)/\E[\min(T,c)]$ of a fixed waveform, lowering $c$ cannot increase the second moment or diode load power. Secrecy can nevertheless improve if the reduction in jammer interference at Bob compensates for the associated changes in the source power and Eve's interference. For unit-mean proper complex Gaussian power before clipping,
\begin{equation}\label{eq:diode-gauss-moment}
v_c=\frac{2[1-(1+c)e^{-c}]}{(1-e^{-c})^2},\quad
M_c=\frac{c}{1-e^{-c}}.
\end{equation}
The known-gain rate (\ref{eq:secrecy}), statistical SOP (\ref{eq:outage}), and conditional SOP in Section~\ref{sec:aging} depend on the uplink powers rather than the EH circuit. They remain valid after substituting $S(v),J(v)$ from the diode load model, but the optimum $v$ must be recomputed. Minimum-peak formulas for hard sensitivity and saturation thresholds do not apply to this model.

Retaining the 6th-order term in the diode expansion adds $d_{i2}w_3$ to the bracket in (\ref{eq:diode-implicit}), where
\begin{equation}\label{eq:diode-sixth}
d_{i2}=R_{a,i}^3P_{\rm RF,i}^3/(288\vartheta_i^6),\quad w_3=\E[T^3].
\end{equation}
To optimize a sixth-order response, we must determine which second and third moments can coexist under the same mean and peak constraints.
\begin{proposition}[Exact 6th-order moment region]\label{thm:diode-sixth}
For $M>1$, the feasible second- and third-moment pairs are precisely
\begin{equation}\label{eq:diode-moment-region}
{1\le v\le M,\quad v^2\le w_3\le Mv-\frac{(M-v)^2}{M-1}.}
\end{equation}
Every feasible pair can be realized with at most two charging-power levels. For $v>1$, define
\begin{equation}\label{eq:diode-quadrature}
\alpha_{\rm q}=\frac{w_3-v}{v-1},\quad
\delta_{\rm q}=\frac{w_3-v^2}{v-1},\quad
t_\pm=\frac{\alpha_{\rm q}\pm\sqrt{\alpha_{\rm q}^2-4\delta_{\rm q}}}{2}.
\end{equation}
Their probabilities are $\Pr(T=t_-)=(t_+-1)/(t_+-t_-)$ and $\Pr(T=t_+)=(1-t_-)/(t_+-t_-)$. For $v=1$, $T\equiv1$.
\end{proposition}
\begin{proof}
Cauchy--Schwarz gives $v^2\le w_3$ and $(M-v)^2\le(M-1)(Mv-w_3)$. The lower and upper bounds are attained on $\{0,v\}$ and $\{(M-v)/(M-1),M\}$, respectively. Mixing at fixed $v$ attains every intermediate $w_3$. The nodes follow from two-node Gaussian quadrature~\cite{gautschi04}. For $v>1$, the quadratic $t^2-\alpha_{\rm q}t+\delta_{\rm q}$ is nonnegative at $0$ and $M$ by the moment bounds and equals $1-v<0$ at $1$. Thus, $0\le t_-<1<t_+\le M$. The stated positive weights give unit mean. The node identity $T^2=\alpha_{\rm q}T-\delta_{\rm q}$ gives $\E[T^2]=v$ and $\E[T^3]=w_3$.
\end{proof}
The 6th-order model depends on two moments of the charging-power distribution. For an affine 6th-order rectifier metric, the uplink powers have the form $S=s_0+s_1v+s_2w_3$ and $J=j_0+j_1v+j_2w_3$, where $s_k$ and $j_k$ are the respective coefficients after scaling the rectifier outputs to uplink powers, $k=0,1,2$. The following result shows that even with two free moments, the affine model requires only a finite search along the boundary of the moment region. The nonlinear diode load-power mapping may require a different analysis.
\begin{corollary}[Global solution for affine 6th-order rectifiers]\label{cor:sixthroots}
For known uplink gains and nonnegative powers, evaluate the endpoints $v=1,M$ and the feasible real roots on each boundary $w_3=v^2$ and $w_3=Mv-(M-v)^2/(M-1)$ of
\begin{equation}\label{eq:sixthroots}
 {U_6}'(v){V_6}(v)-{U_6}(v){V_6}'(v)=0,
\end{equation}
where ${U_6}=(1+\beta J+aS)(1+dJ)$, ${V_6}=(1+\beta J)(1+dJ+bS)$, and the prime denotes differentiation with respect to $v$ after boundary substitution. For $M>1$, a global maximizer of $[\log_2({U_6}/{V_6})]^+$ is among these candidates. The polynomial has degree at most six. If it vanishes identically on a boundary, the endpoints suffice on that boundary. For $M=1$, only $T\equiv1$ is feasible.
\end{corollary}
\begin{proof}
If the affine map has rank two, the image of the interior of the moment region is open. From any interior image point, we can increase $S$ while keeping $J$ fixed until the boundary is reached. Since secrecy is nondecreasing in $S$ at fixed $J$, a boundary point is optimal. If the map has rank one, the line through any feasible moment pair on which both uplink powers remain fixed intersects the boundary. If its rank is zero, both powers and hence the objective are constant. On either boundary, $S,J$ are at most quadratic, so ${U_6},{V_6}>0$ have degree at most four. The terms of degree seven in ${U_6}'(v){V_6}(v)-{U_6}(v){V_6}'(v)$ cancel. Thus, the polynomial has degree at most six. Maximizing the untruncated logarithm over these candidates also maximizes its positive part, including when secrecy is zero everywhere. Proposition~\ref{thm:diode-sixth} realizes the optimizing moments.
\end{proof}
The two moments still describe the nonlinear diode load power exactly within the adopted truncation. However, the resulting dependence of $S$ and $J$ on the moments is not generally polynomial, so the finite-root argument does not extend directly.
\endgroup

\section{Secrecy Optimization with Rectifier Sensitivity and Saturation}\label{sec:threshold}
The 4th-order expansion describes weak-input rectification but does not capture the activation and saturation thresholds. To account for these two effects while retaining an analytically tractable problem, we use a continuous three-segment special case of the piecewise-linear harvesting approximation in~\cite{alevizos18}, given by
\begin{equation}\label{eq:hardf}
 f_i(z)=\left[\frac{z-\eta_i}{\zeta_i-\eta_i}\right]_0^1,
 \qquad [u]_0^1=\min\{1,\max\{u,0\}\},
\end{equation}
where $0<\eta_i<\zeta_i$ are the activation and saturation thresholds in the same units as the rectifier input $z$. The piecewise-affine response enables an exact global search over finitely many candidates without assuming that two charging-power levels suffice.

\begin{theorem}[Global optimization for piecewise-linear rectifiers]\label{thm:knot}
For positive charging inputs $x_S,x_J$, let $\mathcal K=\{0,M\}\cup(\{\eta_i/x_i,\zeta_i/x_i:i=S,J\}\cap(0,M))$ denote the ordered set of rectifier breakpoints within the feasible interval, including its endpoints. The values $\eta_i/x_i$ and $\zeta_i/x_i$ express the activation and saturation thresholds in normalized beacon-power units. For every $\ell,u\in\mathcal K$ satisfying $\ell\le1\le u$ and $\ell<u$, define the harvest pair
\begin{equation}\label{eq:vertex}
\mathbf h_{\ell u}=\frac{u-1}{u-\ell}\mathbf F(\ell)
 +\frac{1-\ell}{u-\ell}\mathbf F(u),\quad
\mathbf F(t)=\begin{bmatrix}F_S(t)\\F_J(t)\end{bmatrix}.
\end{equation}
Include $\mathbf F(1)$ if $1\in\mathcal K$. Then $\Hset_M$ is the convex hull of these pairs. On a segment $\mathbf h({\lambda_{\rm e}})=\mathbf h_0+{\lambda_{\rm e}}(\mathbf h_1-\mathbf h_0)$ with endpoints $\mathbf h_0,\mathbf h_1$, let ${\lambda_{\rm e}}\in[0,1]$ denote the interpolation parameter. Secrecy is $[\log_2(N_4({\lambda_{\rm e}})/D_4({\lambda_{\rm e}}))]^+$, with $N_4,D_4$ quadratic as in Corollary~\ref{thm:poly}. The global maximum is obtained from the endpoints and feasible real roots (\ref{eq:qcoeff})--(\ref{eq:quadratic}) on all polygon edges.
\end{theorem}
\begin{proof}
Between consecutive knots, $F_i(t)$ is affine, so $(t,F_S(t),F_J(t))$ interpolates the vectors at the endpoints. Replacing the probability mass in each interval by its endpoint mixture preserves $\E[T],H_S,H_J$. The knot probabilities satisfy $\sum_k p_k=1$, $\sum_k p_k t_k=1$, and $p_k\ge0$. Each polytope vertex has at most two positive entries and gives a pair in (\ref{eq:vertex}), so its linear image is the stated polygon. By $R_S>0$ on the positive branch, a global maximizer lies on the upper source-harvest boundary. Since $S,J$ are affine on each edge, the cancellation in (\ref{eq:deriv}) leaves a quadratic derivative numerator. Evaluating the endpoints and positive-branch stationary points on every edge gives the global maximum.
\end{proof}

For a clipped Gaussian waveform, the piecewise rectifier also admits an elementary expression for its mean output. Let $L_i=\eta_i/x_i$ and $U_i=\zeta_i/x_i$ be the normalized activation and saturation levels. Denote the clipping threshold before normalization by $c>0$, the mean after clipping by $m=1-e^{-c}$, and the normalized peak by $M_c=c/m$. Since the survival probability of the normalized clipped exponential power is $\Pr(T_c>t)=e^{-mt}$ for $0\le t<M_c$, integration of the ramp in (\ref{eq:hardf}) yields
\begin{equation}\label{eq:cliphard}
H_i^{\mathrm{clip}}(c)=
\begin{cases}
0,&M_c\le L_i,\\
\displaystyle\frac{e^{-mL_i}-e^{-m\min\{U_i,M_c\}}}{m(U_i-L_i)},&M_c>L_i.
\end{cases}
\end{equation}
In the absence of clipping, the expression reduces to $H_i^{\mathrm G}=(e^{-L_i}-e^{-U_i})/(U_i-L_i)$. For a prescribed normalized peak $M>1$, the unique positive clipping threshold is
\begin{equation}\label{eq:invertpeak}
c=M+W_0(-Me^{-M}),
\end{equation}
where $W_0$ is the principal Lambert-$W$ branch defined earlier. These expressions give the harvested powers of a clipped Gaussian waveform at a prescribed realized PAPR without numerical integration.

When the source can reach saturation, the remaining design question is whether charging can also supply the jammer power that maximizes secrecy at that source power.
Relaxing the attainable harvest region at full source saturation gives a secrecy bound. The resulting jammer power specifies a harvest target, not an independent uplink control; the charging distribution must attain it.
\begin{corollary}[Global optimality under source saturation]\label{cor:saturated}
Suppose that $H_S(P)\le H_{S,\max}$ for every feasible $P$ and that a feasible distribution $P^\circ$ attains both $H_S(P^\circ)=H_{S,\max}$ and $\rho_JH_J(P^\circ)=J^\star(\rho_SH_{S,\max})$, where $J^\star(S)$ is a nonnegative maximizer of (\ref{eq:secrecy}) for fixed $S$. Then $P^\circ$ globally solves (\ref{eq:problem}) and attains the secrecy upper bound $\max_{J\ge0}\Rsec(\rho_SH_{S,\max},J)$. For $S>0$, $a>b>0$, and $d>\beta>0$, the jammer power required to attain this upper bound is $J^\star=0$ if $A_0\le0$. Otherwise, it is given by
\begin{equation}\label{eq:jclosed}
J^\star=\frac{-A_1-\sqrt{A_1^2-4A_2A_0}}{2A_2},
\end{equation}
with $A_0=bd(1+aS)-a\beta(1+bS)$, $A_1=2\beta d(b-a)$ and $A_2=\beta d(b\beta-ad)$.
\end{corollary}
\begin{proof}
Monotonicity in $S$ gives $\Rsec(\rho_SH_S(P),\rho_JH_J(P))\le\max_{J\ge0}\Rsec(\rho_SH_{S,\max},J)$, and $P^\circ$ attains the bound. Differentiating at fixed $S$ and clearing the positive denominator gives $A_0+A_1J+A_2J^2$, which decreases strictly on $J\ge0$ for $a>b$ and $d>\beta$. The optimum is zero if $A_0\le0$ and otherwise the positive root (\ref{eq:jclosed}).
\end{proof}

We next determine the smallest charging peak that permits both conditions in the preceding corollary.
\begin{theorem}[Minimum peak power for attaining the secrecy bound]\label{thm:minpeak}
Suppose the normalized source output satisfies $0\le F_S(t)\le1$, with $F_S(t)=1$ if and only if $t\ge s$ for $0<s<1$, and Jim's normalized activation and saturation thresholds are $L_J$ and $U_J$, respectively. This nested-threshold regime models a source with a stronger charging link or lower normalized saturation threshold than the jammer. The jammer response is
\begin{equation}\label{eq:nested}
F_J(t)=\left[\frac{t-{L_J}}{{U_J}-{L_J}}\right]_0^1,\qquad s<1<{L_J}<{U_J}.
\end{equation}
Assume $a>b>0$ and $d>\beta>0$. Let $S_{\max}=\rho_S$ denote the source transmit power at full saturation, and let $J^\star=J^\star(S_{\max})$ be given by (\ref{eq:jclosed}). Define $R^\star(S)=\max_{J\ge0}\Rsec(S,J)$. The normalized harvest required at Jim to attain this jammer power is $h^\star=J^\star/\rho_J$. Among the distributions that fully saturate the source and satisfy a peak cap $M\ge1$, the largest jammer harvest is
\begin{equation}\label{eq:hmax}
\bar h(M)=\begin{cases}
0,&1\le M\le {L_J},\\
\displaystyle\frac{(1-s)(M-{L_J})}{(M-s)({U_J}-{L_J})},&{L_J}<M<{U_J},\\
\displaystyle\frac{1-s}{{U_J}-s},&M\ge {U_J}.
\end{cases}
\end{equation}
If $0<h^\star\le(1-s)/({U_J}-s)$, the smallest peak cap at which the secrecy bound $R^\star(S_{\max})$ can be attained is
\begin{equation}\label{eq:mcrit}
{M_{\min}=\frac{A_{\rm pk} {L_J}-s h^\star}{A_{\rm pk}-h^\star},\quad A_{\rm pk}=\frac{1-s}{{U_J}-{L_J}}.}
\end{equation}
At this minimum peak, a globally optimal charging distribution uses exactly two power levels with probabilities
\begin{equation}\label{eq:twoconstruct}
\Pr\{T=M_{\min}\}=\frac{1-s}{M_{\min}-s},\quad
\Pr\{T=s\}=\frac{M_{\min}-1}{M_{\min}-s}.
\end{equation}
The same distribution remains optimal for all larger peak caps. If $h^\star=0$, the constant-power signal $T\equiv1$ attains the secrecy bound with $M_{\min}=1$. If $h^\star>(1-s)/({U_J}-s)$, no feasible distribution can fully saturate the source while supplying the energy required for $J^\star$.
\end{theorem}
\begin{proof}
Full source saturation requires $T\ge s$ almost surely. For $t>s$, the ratio $F_J(t)/(t-s)$ is zero below ${L_J}$, strictly increasing on $({L_J},{U_J})$, and decreasing above ${U_J}$. Its maximum on $(s,M]$ is at ${t_{\rm pk}}=\min\{M,{U_J}\}$ when $M>{L_J}$ and zero otherwise. Thus, $F_J(t)\le F_J({t_{\rm pk}})(t-s)/({t_{\rm pk}}-s)$. Averaging with $\E[T]=1$ gives (\ref{eq:hmax}), with equality for $\{s,{t_{\rm pk}}\}$ and $\Pr\{T={t_{\rm pk}}\}=(1-s)/({t_{\rm pk}}-s)$. Solving $\bar h(M)=h^\star$ over ${L_J}<M\le {U_J}$ yields (\ref{eq:mcrit}). The distribution in (\ref{eq:twoconstruct}) attains $S=S_{\max}$ and $J=J^\star$, hence the bound in Corollary~\ref{cor:saturated}. Conversely, attaining the bound requires $S=S_{\max}$ by strict monotonicity of $R^\star(S)$ and the unique optimal jammer power. Equation (\ref{eq:hmax}) then forces $M\ge M_{\min}$.
\end{proof}

For $M>{L_J}$, two power levels suffice for every jammer harvest $0\le h\le\bar h(M)$ with full source saturation. Let ${t_{\rm pk}}=\min\{M,{U_J}\}$ and assign probability $q_{\rm pk}=h/F_J({t_{\rm pk}})$ to $T={t_{\rm pk}}$. The mean-power constraint gives the other level as $(1-q_{\rm pk}{t_{\rm pk}})/(1-q_{\rm pk})$. This level belongs to $[s,1]$, so it keeps the source saturated without activating Jim's rectifier. Equation~(\ref{eq:mcrit}) therefore identifies the peak beyond which secrecy cannot improve in this regime.

To illustrate this result, let $\eta_S=\eta_J=0.5$, $\zeta_S=\zeta_J=1.5$, $x_S=2.5$, $x_J=0.4$, and $(a,b,\beta,d)=(3,2,0.5,1)$. These parameters give $(s,{L_J},{U_J})=(0.6,1.25,3.75)$. For $\rho_S=1/H_S^{\rm G}$ and $\rho_J=2/H_J^{\rm G}$, (\ref{eq:jclosed}) gives $S_{\max}=1.48$, $J^\star=1.78$, and $h^\star=0.09$. The minimum peak obtained from (\ref{eq:mcrit}) is $M_{\min}=2.17$, and the exact probabilities follow from (\ref{eq:twoconstruct}). The secrecy rate of $0.7$ bit per channel use is globally optimal for every $M\ge M_{\min}$. At $M=4$, an alternative optimal distribution uses $(0.72,3.75)$ with probabilities $(0.91,0.09)$. Thus, two levels suffice in this source-saturated example, although three may be required for general rectifier responses.

At a normalized peak of exactly $4$, clipped Gaussian charging achieves $0.59$ bit per channel use. Because $M=4$ is an upper bound on PAPR, the Gaussian benchmark optimizes clipping over $1\le M_{\rm clip}\le4$. Equations (\ref{eq:cliphard})--(\ref{eq:invertpeak}) give $M_{\rm clip}\simeq1.66$ and $0.62$ bit per channel use. The optimal rate exceeds the optimized and full-cap Gaussian rates by $12.25\%$ and $19.32\%$, respectively, relative to the corresponding Gaussian rate. Relative to the optimum, the shortfalls are $10.9\%$ and $16.2\%$. The Gaussian optimization is numerical, whereas the finite-knot optimum and minimum peak are analytical.

The preceding results assume known uplink gains. We next retain the same harvest region but replace the instantaneous secrecy objective by the probability of failing to support a prescribed confidential rate.

\section{Secrecy Outage Optimization with Statistical Eve CSI}\label{sec:csi}
With known Eve gains $b,d$, the controller optimizes (\ref{eq:secrecy}) directly. For passive Eve with only channel statistics available, it must instead optimize a statistical measure. Related secrecy optimization for wireless-powered jamming is studied in~\cite{moon17}. Here, we optimize the charging-power distribution and its required peak. Bob's gains $a,\beta$ are known throughout and must be available at the controller to adapt the charging waveform. Outdated or noisy Eve estimates require conditional distributions of the current gains, not a perfect-CSI calculation.

The harvest region depends on the charging links and rectifier responses, whereas the available Eve CSI determines the secrecy objective on that region.

\subsection{SOP Analysis and Global Optimization}
The SOP analysis does not require the favorable ordering of the channel gains to hold in every channel state.
\begingroup
Let $\bar b=\E[b]$ and $\bar d=\E[d]$ denote the mean source--Eve and jammer--Eve power gains, respectively. As a baseline for independently scattered, non-line-of-sight Eve links, we adopt independent Rayleigh fading. The instantaneous gains are $b=\bar b X_0$ and $d=\bar d G_0$, where $X_0,G_0\sim\mathrm{Exp}(1)$ are independent unit-mean exponential variables. The probability that the noise-normalized source gain is larger at Bob than at Eve and the corresponding jammer gain is larger at Eve than at Bob is
\begin{equation}\label{eq:orderingprob}
\Pr\{b<a,\ d>\beta\}=(1-e^{-a/\bar b})e^{-\beta/\bar d}.
\end{equation}
This ordering is sufficient for positive secrecy when $S>0$, but is not required for positive secrecy or for the following SOP analysis.
\endgroup

For the harvested uplink powers $S,J$, which are fixed during a frame, Bob's achievable rate is $R_B=\log_2(1+aS/(1+\beta J))$. Let $r>0$ denote the target confidential rate in bits per channel use. If $R_B>r$, the largest Eve signal-to-interference-plus-noise ratio (SINR) compatible with this target is $z=2^{R_B-r}-1$. We define the SOP as $\Pr\{\Rsec<r\}$. Averaging over the two independent Eve gains gives
\begin{equation}\label{eq:outage}
P_{\rm out}(r\mid S,J)=\begin{cases}
1, & R_B\le r,\\
\displaystyle\frac{\exp[-z/(\bar b S)]}{1+z\bar d J/(\bar b S)},&R_B>r.
\end{cases}
\end{equation}
For $R_B>r$, outage occurs if $bS/(1+dJ)>z$. Averaging the conditional exponential tail of $X_0$ over $G_0$ yields the second branch. The target $r$ is the rate per uplink channel use, not an average over the charging phase. SOP measures the probability that the channel cannot support the prescribed confidential rate. A finite-blocklength leakage guarantee requires a separate coding analysis. Under statistical Eve CSI, ASR averages the channel-conditioned Gaussian wiretap capacity and provides a performance benchmark. Its interpretation as an achievable confidential transmission rate requires additional coding assumptions. For fixed-rate transmission without instantaneous Eve CSI, SOP is the operational secrecy metric.

For the same independent statistical Eve gains, the conditional ASR of a fixed charging design also admits an exact expression. For $S>0$, let $Z_B=aS/(1+\beta J)$, $\lambda_{\rm E}=1/(\bar b S)$, and ${\gamma_{\rm E}}=\bar dJ/(\bar b S)$. Integration of the survival function of Eve's SINR up to $Z_B$ gives
\begin{equation}\label{eq:asrstatint}
 \overline R_s=\log_2(1+Z_B)-\frac{1}{\ln2}\int_0^{Z_B}\frac{e^{-\lambda_{\rm E} x}}{(1+x)(1+{\gamma_{\rm E}}x)}\,dx.
\end{equation}
This follows by integrating the cumulative distribution of Eve's SINR, $bS/(1+dJ)$, against $1/((1+x)\ln2)$ over $[0,Z_B]$. Define the exponential integral $E_1(y)=\int_y^\infty e^{-t}/t\,dt$ for $y>0$ and
\begin{equation}\label{eq:asrF}
 F(k)=\frac{e^{\lambda_{\rm E}/k}}{k}\left[E_1(\lambda_{\rm E}/k)-E_1(\lambda_{\rm E}/k+\lambda_{\rm E} Z_B)\right],\quad k>0.
\end{equation}
Partial fractions for ${\gamma_{\rm E}}\ne0,1$ and integration by parts for ${\gamma_{\rm E}}=1$ yield
\begin{equation}\label{eq:asrstatclosed}
\begin{aligned}
 \overline R_s={}&\log_2(1+Z_B)\\
 &-\frac{1}{\ln2}\begin{cases}
 F(1),&{\gamma_{\rm E}}=0,\\
 1-\dfrac{e^{-\lambda_{\rm E} Z_B}}{1+Z_B}-\lambda_{\rm E} F(1),&{\gamma_{\rm E}}=1,\\
 \dfrac{F(1)-{\gamma_{\rm E}}F({\gamma_{\rm E}})}{1-{\gamma_{\rm E}}},&{\gamma_{\rm E}}>0,\ {\gamma_{\rm E}}\ne1.
 \end{cases}
\end{aligned}
\end{equation}
For $S=0$, the ASR is zero. For the fixed-rate model with $r>0$ and the stated continuous Eve-gain distributions, the SOP is one whenever $R_B\le r$, including $S=0$. Equations~(\ref{eq:asrstatint})--(\ref{eq:asrstatclosed}) apply when the design does not depend on the current Eve gains. Averaging preserves rate monotonicity in $S$ at fixed $J$, so the same harvest-boundary and three-level reduction applies to ASR maximization. Its scalar search may involve nonpolynomial functions. With instantaneous Eve CSI, optimize per realization before averaging. For fixed-rate SOP, the next theorem establishes the same harvest-boundary reduction.

\begin{theorem}[Statistical-CSI outage optimization and three-level sufficiency]\label{thm:statreduce}
For $a,\bar b,\bar d>0$, $\beta\ge0$, and fixed $r>0$, $P_{\rm out}(r\mid S,J)$ is nonincreasing in $S\ge0$ for every fixed $J\ge0$, and strictly decreasing whenever $R_B>r$. Consequently,
\begin{equation}\label{eq:statoned}
\begin{aligned}
&\min_{P\in\Pset_M}P_{\rm out}(r\mid\rho_SH_S(P),\rho_JH_J(P))\\
&=\min_{h\in[h_-,h_+]}P_{\rm out}(r\mid\rho_Sg_M(h),\rho_Jh).
\end{aligned}
\end{equation}
At least one global optimizer uses at most three power levels. For the sensitivity--saturation rectifiers (\ref{eq:hardf}), the global solution is among the real roots of nonzero polynomials of degree at most four and the endpoints of the finite harvest-region edges.
\end{theorem}
\begin{proof}
Let $t_r=2^r$ and $B=1+\beta J$ denote the target-rate exponent and Bob's normalized noise-plus-interference power, respectively. The normalized Eve threshold is $q_{\rm st}=z/(\bar b S)=[a/B-(t_r-1)/S]/(\bar b t_r)$. For $R_B>r$, we have $q_{\rm st}>0$ and $\partial q_{\rm st}/\partial S=(t_r-1)/(\bar b t_r S^2)>0$. Differentiating the logarithm of the SOP gives
\begin{equation}\label{eq:statmono}
\frac{\partial\ln P_{\rm out}}{\partial S}=-\frac{\partial q_{\rm st}}{\partial S}\left(1+\frac{\bar d J}{1+\bar d Jq_{\rm st}}\right)<0.
\end{equation}
For $R_B\le r$, the SOP equals one. Hence, the SOP is nonincreasing in $S$ over the entire feasible range, and the largest attainable source harvest $g_M(h)$ is optimal at each fixed jammer harvest $h$. Applying the moment-set argument of Theorem~\ref{thm:three} shows that at most three charging-power levels suffice.

For the rectifiers in (\ref{eq:hardf}), the harvest region is the finite polygon of Theorem~\ref{thm:knot}. On an edge, write $S({\lambda_{\rm e}})=S_0+S_1{\lambda_{\rm e}}$ and $J({\lambda_{\rm e}})=J_0+J_1{\lambda_{\rm e}}$ for ${\lambda_{\rm e}}\in[0,1]$, and define
\begin{align}\label{eq:quarticdefs}
N_{\rm st}({\lambda_{\rm e}})&=aS({\lambda_{\rm e}})-(t_r-1)[1+\beta J({\lambda_{\rm e}})],\nonumber\\
D_{\rm st}({\lambda_{\rm e}})&=\bar b t_r S({\lambda_{\rm e}})[1+\beta J({\lambda_{\rm e}})],\nonumber\\
{A_{\rm st}}({\lambda_{\rm e}})&=D_{\rm st}({\lambda_{\rm e}})+\bar d J({\lambda_{\rm e}})N_{\rm st}({\lambda_{\rm e}}).
\end{align}
When $N_{\rm st}({\lambda_{\rm e}})>0$, Bob's rate exceeds the target, and (\ref{eq:outage}) can be written as $\exp[-N_{\rm st}({\lambda_{\rm e}})/D_{\rm st}({\lambda_{\rm e}})]D_{\rm st}({\lambda_{\rm e}})/{A_{\rm st}}({\lambda_{\rm e}})$. Differentiating its logarithm and clearing the positive denominator gives the stationarity condition
\begin{equation}\label{eq:quartic}
\begin{aligned}
Q_{\rm st}(\lambda_{\rm e})={}&(D_{\rm st}'A_{\rm st}-D_{\rm st}A_{\rm st}')D_{\rm st}\\
&-(N_{\rm st}'D_{\rm st}-N_{\rm st}D_{\rm st}')A_{\rm st}=0.
\end{aligned}
\end{equation}
Here, $N_{\rm st}$ describes Bob's rate margin, $D_{\rm st}$ is its positive normalization, and ${A_{\rm st}}$ accounts for Eve's interference. Since $N_{\rm st}$ is affine and $D_{\rm st},{A_{\rm st}}$ are at most quadratic, leading derivative terms cancel and $Q_{\rm st}$ has degree at most four. Evaluating the real roots in $[0,1]$, the endpoints, and any point with $N_{\rm st}=0$ on each edge gives the global minimum. For $N_{\rm st}\le0$, SOP is one. If $Q_{\rm st}$ vanishes identically, SOP is constant over the positive-margin interval and its endpoints suffice. Otherwise, root enumeration is finite and does not require convexity or unimodality.
\end{proof}

\subsection{Minimum Charging-Power Peak under Source Saturation}
When the source is fully saturated, minimizing SOP over nonnegative $J$ gives a lower bound on the SOP attainable through charging-waveform design. Attaining this bound requires the corresponding harvested power at Jim. For $\beta>0$, set $S=S_{\max}=\rho_S$, $t_r=2^r$, and ${h_r}=t_r-1$, and define
\begin{equation}\label{eq:cubdef}
\begin{aligned}
B&=1+\beta J,\quad N_{\rm pk}=aS-{h_r}B,\quad C_{\rm pk}=\bar b t_r S,\\
D_{\rm pk}&=C_{\rm pk}B,\quad {A_{\rm pk,st}}=D_{\rm pk}+\bar d JN_{\rm pk}.
\end{aligned}
\end{equation}
The constants $C_{\rm pk}$ and ${h_r}$ are local to this subsection, and ${A_{\rm pk,st}},B,D_{\rm pk},N_{\rm pk}$ are functions of $J$ given in (\ref{eq:cubdef}). If $aS>{h_r}$, Bob's rate exceeds the target only for $0\le J<J_B=(aS/{h_r}-1)/\beta$. Over this interval, the sign of the SOP derivative is determined by the cubic polynomial
\begin{equation}\label{eq:statcubic}
{\Psi(J)=\bar d C_{\rm pk} B\,[{h_r}B^2-aS]+\beta aS A_{\rm pk,st}.}
\end{equation}
To see this, write $\ln P_{\rm out}=-N_{\rm pk}/D_{\rm pk}+\ln D_{\rm pk}-\ln {A_{\rm pk,st}}$ and differentiate with respect to $J$ to obtain
\begin{equation}\label{eq:statcubicproof}
\frac{d\ln P_{\rm out}}{dJ}=\frac{C_{\rm pk}\Psi(J)}{{A_{\rm pk,st}}(J)D_{\rm pk}(J)^2}.
\end{equation}
It follows that the global minimum over $J\ge0$ is attained at $J=0$, at $J=J_B$, where the SOP is one, or at a feasible real root of (\ref{eq:statcubic}). Although Cardano's formula gives the cubic roots explicitly, evaluating the feasible candidates avoids the lengthy radical expressions. If $aS\le {h_r}$, SOP is one for all nonnegative $J$. The result assumes independent Rayleigh Eve channels and positive jammer leakage at Bob ($\beta>0$).

The same harvest target construction can now identify the minimum peak needed to attain the statistical-CSI outage bound.
\begin{corollary}[Minimum peak power under statistical Eve CSI]\label{cor:csiminpeak}
Under the nested-threshold conditions of Theorem~\ref{thm:minpeak}, let $J_{\rm st}^{\star}$ denote the smallest nonnegative global SOP minimizer from the cubic candidate set (\ref{eq:statcubic}) for $S=S_{\max}=\rho_S$. Let $h_{\rm st}^{\star}=J_{\rm st}^{\star}/\rho_J$ be the corresponding normalized jammer harvest. If SOP is below one and $0<h_{\rm st}^{\star}\le(1-s)/({U_J}-s)$, the minimum peak that attains the unconstrained statistical-CSI bound $P_{\rm out}(r\mid S_{\max},J_{\rm st}^{\star})$ is
\begin{equation}\label{eq:statminpeak}
{M_{\rm st,min}=\frac{A_{\rm pk}{L_J}-s h_{\rm st}^{\star}}{A_{\rm pk}-h_{\rm st}^{\star}},\quad A_{\rm pk}=\frac{1-s}{{U_J}-{L_J}}.}
\end{equation}
The optimal distribution uses the two levels $\{s,M_{\rm st,min}\}$, with probability $(1-s)/(M_{\rm st,min}-s)$ at the higher level. If several jammer powers attain the same minimum SOP, the smallest admissible $h_{\rm st}^{\star}$ yields the minimum peak. If the minimum SOP is one or $h_{\rm st}^{\star}=0$, constant-envelope charging attains the bound at $M=1$. If no unconstrained SOP minimizer is attainable with full source saturation, the finite-quartic search of Theorem~\ref{thm:statreduce} gives the constrained optimum.
\end{corollary}
\begin{proof}
By (\ref{eq:statmono}), $\min_{J\ge0}P_{\rm out}(r\mid S_{\max},J)$ is a lower bound on the SOP of every waveform. For SOP below one, strict source-power monotonicity requires full saturation and hence $T\ge s$ almost surely, for which the maximum jammer harvest is $\bar h(M)$ in (\ref{eq:hmax}), attained on $\{s,\min(M,{U_J})\}$. All smaller harvests are feasible by the construction following Theorem~\ref{thm:minpeak}. Thus, $h^\star_{\rm st}$ is attainable if and only if $\bar h(M)\ge h^\star_{\rm st}$. Inverting the increasing branch ${L_J}<M\le {U_J}$ gives (\ref{eq:statminpeak}) and its probabilities. A smaller peak cannot attain this harvest. If the SOP minimizer is not unique, the smallest admissible optimum gives the least peak.
\end{proof}

\section{Charging-Power Optimization with Aged or Unavailable Eve CSI}\label{sec:aging}
The statistical-CSI design uses only the marginal distributions of Eve's channels. Prior secrecy studies examine outdated transmitter CSI for antenna selection~\cite{ferdinand13} and partial Eve CSI~\cite{chen17}. With earlier or partial estimates, we use the conditional distributions of the current gains to adapt the charging-power distribution.

\subsection{Channel Aging Model and Joint Harvest Boundary}

Let $\widehat h_{SE}$ and $\widehat h_{JE}$ denote the earlier noise-normalized complex channel observations from the source and Jim to Eve, respectively. The corresponding coefficients during the uplink are $h_{SE}$ and $h_{JE}$. Conditioned on the earlier observations, we model the current coefficients using the Gauss--Markov model with independent proper Gaussian innovations
\begin{equation}\label{eq:agedmodel}
 h_{SE}=\varrho_s\widehat h_{SE}+e_s,\quad
 h_{JE}=\varrho_j\widehat h_{JE}+e_j,
\end{equation}
where $\mathcal{CN}(\mu,{\upsilon})$ denotes a proper circularly symmetric complex Gaussian random variable with mean $\mu$ and variance ${\upsilon}$. The innovations satisfy $e_s\sim\mathcal{CN}(0,\upsilon_s)$ and $e_j\sim\mathcal{CN}(0,\upsilon_j)$, with $\upsilon_s=\bar b(1-|\varrho_s|^2)$ and $\upsilon_j=\bar d(1-|\varrho_j|^2)$. Under stationary Rayleigh fading, the earlier coefficients have the stationary Gaussian distributions and the innovations are independent of them. The parameters $\varrho_s$ and $\varrho_j$ are the normalized complex temporal correlations of the two Eve channels and differ from the harvesting-to-uplink factors $\rho_S$ and $\rho_J$. The current Eve power gains are $b=|h_{SE}|^2$ and $d=|h_{JE}|^2$, with unconditional means $\bar b$ and $\bar d$, respectively. Also define $\nu_s=|\varrho_s\widehat h_{SE}|^2$ and $\nu_j=|\varrho_j\widehat h_{JE}|^2$. All probabilities in this subsection are conditioned on the earlier observations.
Such observations are available only if there is a mechanism to obtain them, for example, if Eve is an identifiable network node or an external estimate is provided to the controller. The controller obtains these observations independently of feedback from passive Eve. For Bob's rate $R_B>r>0$, the source power is positive. Define
\begin{equation}\label{eq:agedthreshold}
 z=2^{R_B-r}-1,\quad u_{\rm E}=\frac{z}{S},\quad w_{\rm E}=\frac{zJ}{S}.
\end{equation}
For positive source-channel innovation variance, $P_{\rm out}=1$ when $R_B\le r$. When $R_B>r$, the outage event is $b>u_{\rm E}+w_{\rm E}d$. We therefore evaluate the conditional probability $P_{\rm out}=\Pr(b>u_{\rm E}+w_{\rm E}d\mid\widehat h_{SE},\widehat h_{JE})$.

\begingroup
We first establish whether the harvest-boundary reduction remains valid after conditioning on channel observations.
\begin{corollary}[Harvest-boundary reduction for general Eve-channel distributions]\label{thm:agedboundary}
For a target rate $r>0$ and any joint conditional distribution of the nonnegative Eve gains $(b,d)$ that is independent of $P$, the SOP is nonincreasing in $S$ for fixed $J$. The boundary search with $S=\rho_Sg_M(h)$ and $J=\rho_Jh$ therefore applies to aged, statistical, and bounded-Eve distributions. The strict outage probability is lower semicontinuous in $(S,J)$, so the minimum is attained on the compact harvest region. At most three charging-power levels suffice, as in Theorem~\ref{thm:three}.
\end{corollary}
\begin{proof}
For $R_B>r$, write
\begin{equation}
 \frac zS=\frac{a}{2^r(1+\beta J)}-\frac{1-2^{-r}}S.
\end{equation}
For fixed $J$, the right-hand side increases with $S$. Hence, increasing $S$ raises the threshold in the event $\{b>(z/S)(1+Jd)\}$ and reduces its probability. If $R_B<r$, outage is certain. If $R_B=r$, outage is also certain unless Eve has zero received source power with positive probability, in which case that atom is excluded by the strict outage inequality. This monotonicity does not require particular marginal distributions or independence between $b$ and $d$. For any fixed $(b,d)$, the secrecy rate is continuous in $(S,J)$. The indicator of strict outage is lower semicontinuous, and Fatou's lemma extends this property to its expectation. Compactness therefore gives an attained minimum. We may maximize the source harvest at each fixed jammer harvest and apply the same moment-set argument. The statistical-CSI quartic-root solution does not generally extend to aged CSI, but a finite-root solution is available for the partial-CSI case below.
For each pair of aged observations, the optimum can thus be sought along the same harvested-power boundary.
\end{proof}
\endgroup

\subsection{Conditional SOP with One Aged Eve Channel Estimate}
For a complex Gaussian channel with innovation variance ${\upsilon}>0$ and squared mean magnitude $\nu\ge0$, write the Rician-power survival function as $\mathcal Q(q_{\rm R},\nu,{\upsilon})=Q_1(\sqrt{2\nu/{\upsilon}},\sqrt{2q_{\rm R}/{\upsilon}})$, where $Q_1$ is the first-order Marcum $Q$ function. The Laplace transform of the corresponding power distribution is
\begin{equation}\label{eq:QandL}
 \mathcal L(t_{\rm L},\nu,{\upsilon})=\frac{\exp[-\nu t_{\rm L}/(1+{\upsilon}t_{\rm L})]}{1+{\upsilon}t_{\rm L}}.
\end{equation}
\begingroup
For independent innovations with $\upsilon_s,\upsilon_j>0$, the conditional probability of favorable channel-gain ordering is
\begin{align}\label{eq:agedordering}
&\Pr\{b<a,\,d>\beta\mid\widehat h_{SE},\widehat h_{JE}\}\nonumber\\
&\qquad=[1-\mathcal Q(a,\nu_s,\upsilon_s)]\,\mathcal Q(\beta,\nu_j,\upsilon_j).
\end{align}
The conditional SOP derivation does not require this ordering to hold.
\endgroup

When only the jammer--Eve channel estimate is aged and the unobserved source--Eve gain satisfies $b\sim\mathrm{Exp}(\bar b)$, conditioning on $d$ gives
\begin{equation}\label{eq:jamaged}
 {P_{\rm out}=e^{-u_{\rm E}/\bar b}\,\mathcal L(w_{\rm E}/\bar b,\nu_j,\upsilon_j).}
\end{equation}
The expression recovers the statistical-CSI case for $\varrho_j=0$ and the known jammer-channel gain as $\upsilon_j\downarrow0$.

The conditional expression also permits a finite candidate search when both transmit powers are affine along a harvest-region edge.
\begin{corollary}[Finite-root SOP optimization with aged jammer--Eve CSI]\label{cor:agedroots}
Suppose only the jammer--Eve estimate is aged, the independent source--Eve power gain is exponential with mean $\bar b>0$, and the harvest boundary is piecewise affine. On an edge, parameterize $S$ and $J$ as affine functions of $\theta\in[0,1]$. Define $t_r=2^r$, $h_r=t_r-1$, $B=1+\beta J$, $N_{\rm ag}=aS-h_r B$, $D_{\rm ag}=\bar b t_r SB$, $L_{\rm ag}=JN_{\rm ag}$, and $A_{\rm ag}=D_{\rm ag}+\upsilon_jL_{\rm ag}$, all local to this result. The optimum on each edge is attained at an endpoint, a boundary of the region $S>0,N_{\rm ag}>0$, or a feasible real root of
\begin{equation}\label{eq:agedroots}
\begin{aligned}
0={}&(D_{\rm ag}'A_{\rm ag}-D_{\rm ag}A_{\rm ag}')D_{\rm ag}A_{\rm ag}\\
 &-(N_{\rm ag}'D_{\rm ag}-N_{\rm ag}D_{\rm ag}')A_{\rm ag}^2\\
 &-\nu_j(L_{\rm ag}'{A_{\rm ag}}-L_{\rm ag}{A_{\rm ag}}')D_{\rm ag}^2,
\end{aligned}
\end{equation}
where primes denote differentiation in $\theta$. This polynomial has degree at most six. For a saturated source with fixed $S>0$, $J$ itself may be used as the parameter, and the polynomial reduces to
\begin{equation}\label{eq:agedquintic}
\begin{aligned}
0={}&\beta aS {A_{\rm ag}}^2\\
 &-(aS-h_r B^2)(\upsilon_jA_{\rm ag}D_{\rm ag}+\nu_jD_{\rm ag}^2),
\end{aligned}
\end{equation}
which has degree at most five. For $\beta>0$, the relaxed saturated-source bound uses $0\le J\le(aS/h_r-1)/\beta$ if $aS>h_r$. Otherwise, outage is certain. Intersect this interval with the jammer-power range attainable by charging distributions at full source saturation. If $\beta=0$, use the feasible range directly if $aS>h_r$. Otherwise, outage is certain.
\end{corollary}
\begin{proof}
On $S>0,N_{\rm ag}>0$, substitution in (\ref{eq:jamaged}) gives $\ln P_{\rm out}=\ln D_{\rm ag}-\ln {A_{\rm ag}}-N_{\rm ag}/D_{\rm ag}-\nu_jL_{\rm ag}/A_{\rm ag}$. Multiplying its derivative by $D_{\rm ag}^2{A_{\rm ag}}^2>0$ gives (\ref{eq:agedroots}). Here $N_{\rm ag}$ is affine and $D_{\rm ag},L_{\rm ag},{A_{\rm ag}}$ are at most quadratic. The terms of degree three in each derivative product of two quadratic polynomials cancel. Each term of the stationarity polynomial therefore has degree at most six. Outside $S>0,N_{\rm ag}>0$, outage is certain. If the polynomial vanishes identically on a feasible interval, its endpoints suffice by continuity. Testing all edges gives the global optimum by Corollary~\ref{thm:agedboundary}. At fixed $S$, differentiating $N_{\rm ag}/D_{\rm ag}$ and $L_{\rm ag}/D_{\rm ag}$ yields (\ref{eq:agedquintic}) after cancellation of positive factors. Since $D_{\rm ag}$ is affine and ${A_{\rm ag}}$ at most quadratic, its degree is at most five.
\end{proof}
This extends the finite-candidate approach to piecewise rectifiers under partial aged CSI. The case of a single affine 4th-order harvest segment follows directly. The source-aged and two-link-aged cases below retain the scalar search.

If only the source--Eve channel estimate is aged and $d\sim\mathrm{Exp}(\bar d)$, the SOP for $w_{\rm E}>0$ can be expressed in terms of two Marcum $Q$ functions. Setting $t_{\rm tilt}=(w_{\rm E}\bar d)^{-1}$ gives
\begin{align}\label{eq:sourceaged}
 P_{\rm out}={}&\mathcal Q(u_{\rm E},\nu_s,\upsilon_s)\\
 &-e^{u_{\rm E} t_{\rm tilt}}\mathcal L(t_{\rm tilt},\nu_s,\upsilon_s)\nonumber\\ &\quad\times 
 \mathcal Q\left(u_{\rm E},\frac{\nu_s}{(1+\upsilon_s t_{\rm tilt})^2},
 \frac{\upsilon_s}{1+\upsilon_s t_{\rm tilt}}\right).\nonumber
\end{align}
For $J=0$, only the Rician survival function remains. To derive (\ref{eq:sourceaged}), condition on $b=x>u_{\rm E}$. The probability that $d<(x-u_{\rm E})/w_{\rm E}$ is $1-e^{-(x-u_{\rm E})/(w_{\rm E}\bar d)}$. Averaging the first term gives the original Rician tail, while exponential tilting of $h_{SE}\sim\mathcal{CN}(\varrho_s\widehat h_{SE},\upsilon_s)$ gives $\mathcal L$ times the modified Rician tail in the second term. Both expressions are exact at finite signal-to-noise ratio (SNR).

\subsection{Conditional SOP with Two Aged Eve Channel Estimates}
When both innovation variances are positive, let $\lambda_s=\nu_s/\upsilon_s$ and $\lambda_j=\nu_j/\upsilon_j$ denote the ratios of noncentrality to innovation variance, and define the dimensionless thresholds ${A_{\rm th}}=u_{\rm E}/\upsilon_s$ and ${B_{\rm th}}=w_{\rm E}\upsilon_j/\upsilon_s$. We express the SOP as a nonnegative double series whose individual coefficients involve only finite sums.
\begin{proposition}[Conditional SOP with two aged Eve-channel estimates]\label{thm:bothaged}
For the independent innovations in (\ref{eq:agedmodel}) and $R_B>r$,
\begin{equation}\label{eq:twoseries}
 P_{\rm out}=\sum_{k=0}^{\infty}\sum_{\ell=0}^{\infty}
 \pi_k(\lambda_s)\pi_{\ell}(\lambda_j)\,C_{k\ell}({A_{\rm th}},{B_{\rm th}}),
\end{equation}
where $\pi_n(\lambda_{\rm P})=e^{-\lambda_{\rm P}}\lambda_{\rm P}^n/n!$ denotes the probability mass function of a Poisson random variable with mean $\lambda_{\rm P}$, and
\begin{equation}\label{eq:ckl}
 C_{k\ell}=e^{-{A_{\rm th}}}\sum_{n=0}^{k}\sum_{p=0}^n
 \frac{{A_{\rm th}}^{n-p}{B_{\rm th}}^p(\ell+1)_p}
 {(n-p)!p!(1+{B_{\rm th}})^{\ell+p+1}}.
\end{equation}
The rising factorial is $(q_{\rm P})_p=q_{\rm P}(q_{\rm P}+1)\cdots(q_{\rm P}+p-1)$ for $p>0$, with $(q_{\rm P})_0=1$. The summation indices $k,\ell,n,p$ are nonnegative integers. If the outer sums are truncated at nonnegative integers ${K_s}$ and ${K_j}$, the absolute error is bounded by
\begin{equation}\label{eq:trunc}
 \Pr\{\operatorname{Pois}(\lambda_s)>{K_s}\}
 +\Pr\{\operatorname{Pois}(\lambda_j)>{K_j}\}.
\end{equation}
\end{proposition}
\begin{proof}
A noncentral exponential variable is a Poisson mixture of gamma variables. Conditioned on $k$ and $\ell$, we have $b\sim\operatorname{Gamma}(k+1,\upsilon_s)$ and $d\sim\operatorname{Gamma}(\ell+1,\upsilon_j)$. The survival function of $b$ is $e^{-x/\upsilon_s}\sum_{n=0}^k(x/\upsilon_s)^n/n!$. Substitute $x=u_{\rm E}+w_{\rm E}d$, expand $({A_{\rm th}}+{B_{\rm th}}\,d/\upsilon_j)^n$, and average over the unit-scale gamma variable $d/\upsilon_j$ of shape $\ell+1$ to obtain (\ref{eq:ckl}). Since $C_{k\ell}\in[0,1]$, truncation omits at most the excluded Poisson probability, yielding (\ref{eq:trunc}). The expression approaches the corresponding deterministic-channel probability as an innovation variance tends to zero, provided the limiting outage threshold has zero probability mass at equality.
\end{proof}
The series thus permits conditional SOP evaluation to a prescribed accuracy, while the search for the optimal charging-power distribution remains one-dimensional.

\begingroup
\subsection{Bob's Rate Maximization Without Eve Statistics}\label{sec:noeveqos}
{If neither the distribution nor a finite upper bound on Eve's gains is known, no positive secrecy rate can be guaranteed for all possible Eve channels. We can instead maximize Bob's achievable rate while imposing quality-of-service (QoS) constraints and a minimum harvested-energy-derived transmit power at Jim. Let $J_{\min}>0$ denote the required jammer transmit power and $\Gamma_{\min}>0$ the minimum SINR at Bob. The resulting problem is
\begin{equation}\label{eq:noeveprob}
\begin{aligned}
\max_{P\in\Pset_M}&\quad R_B(S(P),J(P))\\
\mathrm{s.t.}&\quad J(P)\ge J_{\min},\;\frac{aS(P)}{1+\beta J(P)}\ge\Gamma_{\min},
\end{aligned}
\end{equation}
where $R_B(S,J)=\log_2(1+aS/(1+\beta J))$. These constraints ensure a minimum SINR at Bob and a minimum transmit power at Jim. Without Eve CSI, they do not guarantee a minimum interference level at Eve or a positive secrecy rate.}

The next result reduces this constrained Bob-rate design to the same attainable harvest boundary.
\begin{corollary}[Bob's rate maximization without Eve CSI]\label{thm:noeveqos}
Define
\begin{align*}
\mathcal I_{\rm QoS}=\{h\in[h_-,h_+]:\ &\rho_Jh\ge J_{\min},\\
 &a\rho_Sg_M(h)\ge\Gamma_{\min}(1+\beta\rho_Jh)\}.
\end{align*}
If $\mathcal I_{\rm QoS}$ is nonempty, the optimal value of (\ref{eq:noeveprob}) equals
\begin{equation}\label{eq:noeveoned}
\max_{h\in\mathcal I_{\rm QoS}}
\log_2\left(1+\frac{a\rho_Sg_M(h)}{1+\beta\rho_Jh}\right).
\end{equation}
There exists an optimal distribution with at most three instantaneous power levels. For the sensitivity and saturation model, the optimum can be found by checking the upper harvest-boundary vertices and the intersections of its edges with either active constraint, $J=J_{\min}$ or $aS=\Gamma_{\min}(1+\beta J)$.
\end{corollary}
\begin{proof}
At fixed $J$, Bob's rate and SINR increase with $S$. Replacing a feasible pair by $(g_M(h),h)$ preserves feasibility and cannot decrease the objective. The three equality constraints of the moment problem imply an extreme optimizer with at most three levels. On an edge $(S,J)=(S_0,J_0)+z(\Delta S,\Delta J)$, the linear-fractional ratio $S/(1+\beta J)$ has a derivative of constant sign, and Bob's rate increases with this ratio. Both QoS constraints are affine in $z$, so the maximum on the feasible edge occurs at an endpoint or an active constraint.
\end{proof}

{Under the nested-threshold assumptions of Theorem~\ref{thm:minpeak}, suppose $J_{\min}/\rho_J\in(0,(1-s)/({U_J}-s)]$ and $aS_{\max}/(1+\beta J_{\min})\ge\Gamma_{\min}$. The smallest peak that fully saturates the source and supplies the required jammer power is obtained from (\ref{eq:mcrit}) by replacing $h^\star$ with $J_{\min}/\rho_J$. The probabilities in (\ref{eq:twoconstruct}) attain this peak. Since no feasible design can exceed $S_{\max}$ or use a jammer power below $J_{\min}$, the construction attains the Bob-rate optimum $R_B(S_{\max},J_{\min})$ and uses the least peak among designs attaining full source saturation and the required jammer power. For $a>0$ and $\beta>0$, attaining this Bob-rate bound requires both conditions.}
\endgroup

{Corollary~\ref{thm:noeveqos} determines a feasible charging-power distribution. When realizing it with a finite-bandwidth waveform, the QoS constraints must be checked again, particularly if they are active at the distribution-level optimum.}

\section{High-SNR SOP and Peak-Power Constraints}\label{sec:highsnr}
\paragraph{High-SNR SOP limits under proportional power scaling}\label{thm:highsnr}

To isolate the interference-limited behavior, we consider common uplink SNR scaling at a fixed power ratio, equivalently a common reduction of receiver-noise powers at fixed harvested transmit powers. The limit does not require unbounded rectifier output. Set $S=\Lambda S_{\rm ref}$ and $J=\Lambda J_{\rm ref}$, where $\Lambda>0$ tends to infinity and $S_{\rm ref},J_{\rm ref},\beta>0$ are fixed. Define
\begin{equation}\label{eq:highdef}
 R_{B,\infty}=\log_2\left(1+\frac{aS_{\rm ref}}{\beta J_{\rm ref}}\right),\quad
 w_\infty=\frac{J_{\rm ref}}{S_{\rm ref}}(2^{R_{B,\infty}-r}-1).
\end{equation}
If the limiting rate at Bob satisfies $R_{B,\infty}\le r$, the SOP tends to one. Otherwise, for the continuous Eve fading distributions considered here, its limit is
\begin{equation}\label{eq:highgeneral}
 {P_{\rm out,\infty}=\Pr\{b>w_\infty d\}.}
\end{equation}
For independent Rayleigh Eve channels, this limit is $\bar b/(\bar b+w_\infty \bar d)$. When both Eve channel estimates are aged and their innovation variances are positive, the limit for $R_{B,\infty}>r$ can be expressed as the noncentral-beta series
\begin{equation}\label{eq:highbeta}
 {P_{\rm out,\infty}=\sum_{k,\ell\ge0}
 \pi_k(\lambda_s)\pi_{\ell}(\lambda_j)
 I_{q_{\rm B}}(\ell+1,k+1),}
\end{equation}
where $q_{\rm B}=\upsilon_s/(\upsilon_s+w_\infty \upsilon_j)$ and $I_{q_{\rm B}}(\alpha,\delta)=\mathcal B(q_{\rm B},\alpha,\delta)/\mathcal B(\alpha,\delta)$ is the regularized incomplete beta function. The incomplete and complete beta integrals are $\mathcal B(q_{\rm B},\alpha,\delta)=\int_0^{q_{\rm B}} t_{\rm B}^{\alpha-1}(1-t_{\rm B})^{\delta-1}d t_{\rm B}$ and $\mathcal B(\alpha,\delta)=\mathcal B(1,\alpha,\delta)$, respectively. The truncation error satisfies the same Poisson tail bound as in (\ref{eq:trunc}).

\par \emph{Derivation.} 
As $\Lambda\to\infty$, Bob's rate tends to $R_{B,\infty}$, $z/S\to0$, and $zJ/S\to w_\infty$. For diffuse fading, equality has zero probability and outage converges to $b>w_\infty d$. Conditioned on the Poisson indices, $b/\upsilon_s$ and $d/\upsilon_j$ are independent unit-scale gamma variables with shapes $k+1$ and $\ell+1$. Their ratio gives the beta probability $I_{q_{\rm B}}(\ell+1,k+1)$. For Rayleigh fading, $k=\ell=0$ and $q_{\rm B}=\bar b/(\bar b+w_\infty \bar d)$.

Increasing the source and jammer powers together does not eliminate the SOP floor because the interference from Jim increases with the desired signal power at both receivers. With aged CSI, the floor depends on the particular channel observations rather than on the average gains alone. Let $t_r=2^r$ and $\chi=J_{\rm ref}/S_{\rm ref}$. Substitution into (\ref{eq:highdef}) gives
\begin{equation}\label{eq:asymratio}
 w_\infty=\frac{a}{t_r\beta}
 -\left(1-\frac1{t_r}\right)\chi,
 \quad 0<\chi<\frac{a}{\beta(t_r-1)}.
\end{equation}
For a positive target rate $r$, increasing the ratio $\chi$ lowers $w_\infty$ in (\ref{eq:asymratio}). Since $d\ge0$, the event in (\ref{eq:highgeneral}) then becomes more likely. Thus, under proportional power scaling, raising the jammer power relative to the source power increases the asymptotic SOP in the nonstrict sense because of the interference at Bob. This does not imply that removing the jammer is optimal at finite SNR. Taking $\chi\downarrow0$ after $\Lambda\to\infty$ differs from setting the jammer power to zero before increasing the source power.

{The ratio of the uplink powers depends on the common charging-power distribution $P$. For $H_S(P)>0$, the energy-balance equation (\ref{eq:powerbalance}) gives}
\begin{equation}\label{eq:harvest-jammer-ratio}
{\frac{J}{S}=\chi(P)=
\frac{\rho_J\E[F_J(T)]}{\rho_S\E[F_S(T)]}.}
\end{equation}
{Here, $T\sim P$, and the factors $\rho_S,\rho_J$ account for the charging duration, available fraction of harvested energy, and uplink duration. If both uplink powers are scaled by the same factor, $\chi(P)$ equals the high-SNR reference ratio $J_{\rm ref}/S_{\rm ref}$. The set of attainable harvest pairs therefore determines the range of asymptotic outage thresholds.}

For comparison, the SOP limit also depends on how link SNRs scale. The following unequal-power scaling limit is an analytical channel benchmark, not an additional charging or uplink-control design. If $S\to\infty$ with $J$ fixed, the finite-SNR expressions apply with $u_\infty=a/[2^r(1+\beta J)]$ and $w_\infty=Ju_\infty$. For Rayleigh Eve channels, the resulting limit is
\begin{equation}\label{eq:sourcehigh}
 P_{\rm out,\infty}=\frac{\exp[-u_\infty/\bar b]}
 {1+w_\infty \bar d/\bar b}.
\end{equation}
If $a>0$, Jim causes no interference at Bob ($\beta=0$), and both $S=\Lambda S_{\rm ref}$ and $J=\Lambda J_{\rm ref}$ increase with $\Lambda$, the Rayleigh SOP instead satisfies
\begin{equation}\label{eq:zeroleak}
 P_{\rm out}=\frac{2^r \bar b}{a\,\Lambda J_{\rm ref}\bar d}
 e^{-a/(2^r\bar b)}+o(\Lambda^{-1}),
\end{equation}
Hence, without jammer leakage at Bob, the SOP decreases asymptotically in proportion to $1/\Lambda$ instead of approaching a nonzero floor. The numerical results below assume positive leakage, $\beta>0$.

{For a given proportional-scaling family, the charging-power distribution selects the attainable ratio $\chi=J_{\rm ref}/S_{\rm ref}$ without changing the form of the SOP floor expressions for the assumed fading distributions.}

\paragraph{Required charging peak.}
Under the nested-threshold conditions of Theorem~\ref{thm:minpeak}, for the conditional fading model (\ref{eq:agedmodel}) with positive innovation variances, $\beta>0$, and minimum SOP below one, the source-saturation bound and minimum-peak construction of Corollary~\ref{cor:csiminpeak} still apply. In this case, let $J_{\rm aged}^\star$ denote the least jammer power minimizing the conditional SOP at full source saturation and set $h^\star=J_{\rm aged}^\star/\rho_J$. If $0<h^\star\le(1-s)/({U_J}-s)$, the minimum peak is
\begin{equation}\label{eq:agedminpeak}
 M_{\rm aged,min}=\frac{A_{\rm pk}{L_J}-sh^\star}{A_{\rm pk}-h^\star},
 \qquad A_{\rm pk}=\frac{1-s}{{U_J}-{L_J}}.
\end{equation}
The distribution on $\{s,M_{\rm aged,min}\}$ with the probabilities of (\ref{eq:twoconstruct}) attains the conditional SOP bound. The peak is one if $J_{\rm aged}^\star=0$. Equation (\ref{eq:agedminpeak}) is explicit once the jammer power required to attain the conditional SOP bound is known. In contrast to the statistical Rayleigh case, a finite-degree polynomial characterization of this value is unavailable under general aged CSI, so we determine it by a scalar search.

\subsection{Fixed PA Output Peak with Variable Mean Power}\label{sec:papk}
The main constraint (\ref{eq:feas}) fixes the beacon's mean radiated power. We separately consider an absolute beacon PA output peak $P_{\rm pk}$ with variable mean. The uplink energy-utilization rule is unchanged. Let $Y_{\rm rad}$ denote the absolute instantaneous output power and let $g_{\mathrm{ch},i}$ denote the rectifier-normalized received power per watt of beacon radiation. The constraint then becomes
\begin{equation}\label{eq:pa_feas}
0\le Y_{\rm rad}\le P_{\rm pk},\qquad Q_{\rm rad}=\E[Y_{\rm rad}]\le P_{\rm pk}/M_{\rm act},
\end{equation}
where, for $Q_{\rm rad}>0$, $M_{\rm act}=\operatorname{ess\,sup}Y_{\rm rad}/Q_{\rm rad}$. The zero-power waveform is feasible separately. Equality holds when the essential peak equals $P_{\rm pk}$. Allowing the radiated mean power to vary changes the attainable harvest region relative to the fixed-mean model. The following corollary gives the support bound.

{
\begin{corollary}[Finite support under peak and optional average power constraints]\label{thm:pa_two}
Under the common frequency-flat model with continuous memoryless EH responses and the source-harvest monotonicity of Theorem~\ref{thm:three}, consider secrecy optimization over distributions of the absolute beacon power $Y_{\rm rad}\in[0,P_{\rm pk}]$ with no fixed mean. There exists an optimal distribution supported on at most two absolute-power levels. If an additional constraint $\E[Y_{\rm rad}]\le Q_{\max}$ is imposed, at most three levels suffice. Two levels suffice if an optimal extreme solution has an inactive average-power constraint.
\end{corollary}
\begin{proof}
For each feasible jammer harvest $h$, we maximize $\int f_S(g_{\mathrm{ch},S}y)\,dP(y)$ subject to $\int dP=1$ and $\int f_J(g_{\mathrm{ch},J}y)\,dP(y)=h$ on $[0,P_{\rm pk}]$. The compact moment set now has only two equality constraints, so its extreme optimizer has at most two support points by the argument of Theorem~\ref{thm:three}. Since the secrecy objective is nondecreasing in the source harvest at fixed $h$, maximizing over the resulting boundary proves the first claim. If the average-power ceiling is active, it imposes one additional moment equality and thus increases the support bound by one. If an optimal extreme solution has a slack average-power ceiling, the original two-constraint argument applies.
\end{proof}
}

{\par  For a candidate input waveform $\iota$, use the normalized pre-clipping power $U_\iota$ from (\ref{eq:genericclip}). Define $V_{\iota,c}=\min\{U_\iota,c\}$, its mean $m_\iota(c)=\E[V_{\iota,c}]$, and its essential peak $p_{\iota,\max}(c)=\operatorname{ess\,sup}V_{\iota,c}$. At fixed radiated mean $Q_{\rm ref}=Q$, the clipped output power is $Q_{\rm ref}V_{\iota,c}/m_\iota(c)$, feasible only if $p_{\iota,\max}(c)/m_\iota(c)\le M$. For the full-peak clipped baseline under the alternative peak constraint $P_{\rm pk}$, scaling the \emph{clipped output} gives
\begin{equation}\label{eq:pa_clip}
\begin{aligned}
Y_{\iota,c}&=P_{\rm pk}\frac{V_{\iota,c}}{p_{\iota,\max}(c)},\quad Q_{\iota,c}=P_{\rm pk}\frac{m_\iota(c)}{p_{\iota,\max}(c)},\\
M_{\iota,c}&=\frac{p_{\iota,\max}(c)}{m_\iota(c)}.
\end{aligned}
\end{equation}
Here, $Y_{\iota,c}$ is the instantaneous radiated power after clipping and scaling to the allowed peak. For proper complex Gaussian excitation, $U_\iota\sim\mathrm{Exp}(1)$ has a unit-mean exponential distribution, $m_\iota(c)=1-e^{-c}$, and $p_{\iota,\max}(c)=c$, yielding
\begin{equation}\label{eq:pa_gauss}
Q_{\rm G,c}=P_{\rm pk}\frac{1-e^{-c}}{c}.
\end{equation}
For the ideal Gaussian model, reducing $c$ increases the resulting mean radiated power at the same output peak. The comparison concerns ideal radiated power and does not account for PA efficiency or emission-mask constraints.}

{\par  Because the mean radiated power changes, the received rectifier inputs must be recomputed rather than reused from the fixed-mean model. Using the charging-link coefficient $g_{\mathrm{ch},i}$ defined above, $x_i=g_{\mathrm{ch},i} Q_{\rm ref}$ in the fixed-mean model. The two comparisons are
\begin{align}\label{eq:pa_harvest}
H_i^{(Q)}(\iota,c)&=\E\left[f_i\left(g_{\mathrm{ch},i} Q_{\rm ref}\frac{V_{\iota,c}}{m_\iota(c)}\right)\right],\\
H_i^{({\rm pk})}(\iota,c)&=\E\left[f_i\left(g_{\mathrm{ch},i} P_{\rm pk}\frac{V_{\iota,c}}{p_{\iota,\max}(c)}\right)\right].\nonumber
\end{align}
The source and jammer uplink powers remain $S=\rho_S H_S$ and $J=\rho_JH_J$. Varying $Q_{\iota,c}$ changes the received RF power and therefore changes the feasible pair of harvested outputs.}

\section{Extensions to Multiple Energy-Harvesting Uplinks and Jammers}\label{sec:multiple-nodes}
\begingroup
We extend the analysis to one confidential source and $N_J$ cooperative jammers powered by the same beacon, with peak cap $M$. Each device receives a scaled version of the common instantaneous charging power and follows the memoryless 4th-order model within its operating range. All harvested powers therefore depend on the same second moment, which is not generally true for frequency-selective links or coupled rectifier dynamics.

We use the shared moment to determine whether multiple jammers alter the algebraic order of the secrecy optimization.
\begin{corollary}[Global optimization with multiple jammers under 4th-order harvesting]\label{thm:multi-jammer}
Consider one confidential source and ${N_J}\ge1$ jammers transmitting independent Gaussian noise. Let $S(v)=s_0+s_1v$ and $J_j(v)=j_{j0}+j_{j1}v$, where $v=\E[T^2]\in[1,M]$ and $s_1,j_{j1}\ge0$. Let $a,b>0$ denote the normalized source-to-Bob and source-to-Eve gains, respectively, and let $\beta_j,d_j\ge0$ denote the gains from jammer $j$ to Bob and Eve, respectively. The aggregate interference powers $B_{\rm J}(v)=\sum_{j=1}^{N_J}\beta_jJ_j(v)$ and $D_{\rm J}(v)=\sum_{j=1}^{N_J}d_jJ_j(v)$ are both affine in $v$, so that
\begin{equation}\label{eq:multi-aggregate}
B_{\rm J}(v)=B_{{\rm J},0}+B_{{\rm J},1}v,\qquad D_{\rm J}(v)=D_{{\rm J},0}+D_{{\rm J},1}v.
\end{equation}
For known channel gains, the secrecy rate is
\begin{equation}\label{eq:multi-rate}
\Rsec^{({N_J})}(v)=\left[\log_2\frac{N_{\rm mj}(v)}{D_{\rm mj}(v)}\right]^+,
\end{equation}
where $N_{\rm mj}(v)=[1+B_{\rm J}(v)+aS(v)][1+D_{\rm J}(v)]$ and $D_{\rm mj}(v)=[1+B_{\rm J}(v)][1+D_{\rm J}(v)+bS(v)]$ are positive polynomials of degree at most two. Writing $N_{\rm mj}(v)=\sum_{i=0}^2 n_{{\rm mj},i} v^i$ and $D_{\rm mj}(v)=\sum_{i=0}^2 d_{{\rm mj},i} v^i$, differentiation gives the numerator
\begin{equation}\label{eq:multi-quadratic}
N_{\rm mj}'(v)D_{\rm mj}(v)-N_{\rm mj}(v)D_{\rm mj}'(v)=q_{{\rm mj},0}+q_{{\rm mj},1}v+q_{{\rm mj},2}v^2,
\end{equation}
where $q_{{\rm mj},0},q_{{\rm mj},1},q_{{\rm mj},2}$ follow from (\ref{eq:qcoeff}) using the multi-jammer numerator and denominator coefficients.
A global maximizer is attained at $v=1$, $v=M$, or a real root of $q_{{\rm mj},0}+q_{{\rm mj},1}v+q_{{\rm mj},2}v^2=0$ in $[1,M]$. If the polynomial is identically zero, either endpoint suffices. Each of these moments is realized exactly using the two charging-power levels $\{0,v\}$ with probabilities $\{1-1/v,1/v\}$. Additional jammers change the quadratic coefficients but do not increase the polynomial degree or the number of charging-power levels needed to attain the optimum.
\end{corollary}
\begin{proof}
Since both interference aggregates in (\ref{eq:multi-aggregate}) are affine in $v$, the proof of Corollary~\ref{thm:poly} applies with $B_{\rm J}(v)$ and $D_{\rm J}(v)$ in place of the single-jammer interference terms. The same on/off distribution realizes each feasible second moment. Thus, the number of jammers introduces no additional moment constraints or stationary-point equations.
\end{proof}

The result also applies to a countably infinite set of jammers if the nonnegative coefficient series satisfy $\sum_j\beta_j(j_{j0}+Mj_{j1})<\infty$ and $\sum_jd_j(j_{j0}+Mj_{j1})<\infty$. These conditions give uniform convergence on $[1,M]$, so the interference aggregates remain affine in $v$ with finite coefficients. The quadratic-root solution is therefore unchanged. For instance, if $J_j(v)=\bar J(v)/{N_J}$ and $\beta_j=\beta$, $d_j=d$, then the aggregate interference powers are $\beta\bar J(v)$ and $d\bar J(v)$ for every finite ${N_J}$ and converge to the same values as ${N_J}\to\infty$. In contrast, if each jammer has a fixed positive transmit power and the gains $\beta_j=\beta$ and $d_j=d$ are fixed and positive, both receivers' SINRs tend to zero as ${N_J}\to\infty$, and so does the secrecy rate. If $\beta=0$ and $d>0$, only Eve's SINR tends to zero, so the secrecy rate approaches Bob's rate. The effect of adding jammers therefore depends on the scaling of the individual powers and on the interference they cause at Bob.

For general continuous EH responses, the multiple-jammer problem still involves optimization of the common charging distribution through the joint harvest region, but the scalar quadratic-root solution is not generally available.

\par
The multiple-jammer formulation extends directly to $N_U$ confidential uplink transmitters operating on orthogonal time or frequency resources, as in uplink scheduling in 3GPP New Radio (NR). Each source may be assisted by one or more of the $N_J$ cooperative jammers assigned to its uplink resources. The sources may transmit to a common receiver, such as a base station, or to distinct receivers. If a jammer serves several uplinks, fixed fractions of its available energy are assigned to their respective resources so that its energy is not counted more than once. With a common charging beacon, affine 4th-order rectifiers, fixed resource durations and energy fractions, and known uplink gains, all transmit powers remain affine in the same second moment $v$. Each uplink retains the secrecy-rate expression in (\ref{eq:multi-rate}) with its corresponding channel gains and jammer aggregates. The corresponding weighted-sum (with fixed nonnegative weights) and minimum secrecy-rate maximization problems thus reduce to scalar optimization over $v\in[1,M]$, including jamming interference at the legitimate receivers. The quadratic-root solution applies to each individual uplink, whereas the joint objectives generally require a separate scalar search.

Under the additional assumptions below, the scalar multi-uplink problem has an explicit common optimum.

\begin{corollary}[Any number of orthogonal EH uplinks]\label{cor:multi-ul}
Consider $N_U\ge1$ confidential EH uplink users on orthogonal time-frequency resources, each with source power $S_u(v)=s_{u0}+s_{u1}v$, $s_{u1}\ge0$. Each user sees independent jamming at Eve with total power $D_u(v)=\sum_{j=1}^{N_J}d_{uj}J_j(v)$, $d_{uj}\ge0$, where $J_j(v)$ is nonnegative and nondecreasing in $v$. There is no jammer leakage at its legitimate receiver. Assume the known gains satisfy $a_u\ge b_u\ge0$. Then every user's channel-conditioned secrecy rate
\begin{equation}\label{eq:multiple-user-secrecy}
R_{s,u}(v)\!=\!\biggl[\log_2\!\bigl(1\!+\!a_uS_u(v)\bigr)\!-\!\log_2\!\biggl(1\!+\!\frac{b_uS_u(v)}{1\!+\!D_u(v)}\biggr)\biggr]^+
\end{equation}
is nondecreasing in $v$. Thus, for arbitrary nonnegative weights $\omega_u$, the weighted sum $\sum_{u=1}^{N_U}\omega_u R_{s,u}(v)$, and the minimum user secrecy rate, are maximized by
\begin{equation}\label{eq:multi-ul-optimal}
v^\star=M,\;\Pr(T=M)=\frac1M,\;\Pr(T=0)=1-\frac1M.
\end{equation}
The same solution applies to countably many users and jammers with finite aggregate jammer powers and a finite weighted secrecy-rate sum, using an infimum over users.
\end{corollary}
\begin{IEEEproof}
On the region of strictly positive rate, differentiation with respect to $S_u$ and $D_u$ gives
\begin{align}\label{eq:multi-ul-derivatives}
\frac{\partial R_{s,u}}{\partial S_u}
&=\frac{a_u(1+D_u)-b_u}{\ln2(1+a_uS_u)(1+D_u+b_uS_u)}\ge0,\\
\frac{\partial R_{s,u}}{\partial D_u}
&=\frac{b_uS_u}{\ln2(1+D_u)(1+D_u+b_uS_u)}\ge0.
\end{align}
Because all 4th-order harvested powers and jammer aggregates are nondecreasing functions of $v$, so is each $R_{s,u}(v)$, including its zero-rate branch. Hence, all nonnegative weighted sums and their pointwise minimum are maximized at $v=M$. The two-level distribution in~(\ref{eq:multi-ul-optimal}) attains this maximum feasible second moment. For a countable family, the nonnegative sum and the infimum preserve monotonic ordering. The stated summability conditions ensure finite interference and weighted sums.
\end{IEEEproof}

\endgroup

\section{Finite-Tone Waveform Synthesis and ZC Representations}\label{sec:construction}
We now construct finite-tone waveforms that approach the optimal charging-power distribution while preserving the mean and peak constraints. The construction also gives convergence of harvested powers and continuous performance objectives, including SOP under the applicable fading models.
\subsection{Peak-Feasible Multisine Synthesis and Convergence}\label{sec:mt-construct}
\begingroup
We start with the optimal power profile, smooth its transitions, and factor the resulting nonnegative trigonometric polynomial into a multisine. The construction gives an analytical peak guarantee and establishes asymptotic achievability, not global optimality at a fixed tone count.

\begin{theorem}[Asymptotic multisine realization]\label{thm:multitone-density}
Assume frequency-flat charging links, continuous memoryless rectifier responses $F_i$ on $[0,M]$, and a finite peak cap $M$. For every target $P\in\Pset_M$ and integer $n\ge1$, there is a periodic charging waveform with at most $n+1$ equally spaced tones, mean radiated power $Q$, and instantaneous power no greater than $MQ$. Let $P_n$ denote the normalized power distribution induced by uniform sampling over one complete waveform period. The charging interval contains an integer number of waveform periods, so these averages also equal the within-frame charging averages. Define the secrecy functional $\mathcal R(P)=\Rsec(\rho_SH_S(P),\rho_JH_J(P))$. Then
\begin{equation}\label{eq:multitone-conv}
{\lim_{n\to\infty}H_i(P_n)=H_i(P),\quad i\in\{S,J\},}
\end{equation}
\begin{equation}\label{eq:multitone-rate-limit}
{\lim_{n\to\infty}\mathcal R(P_n)=\mathcal R(P).}
\end{equation}
Let $T^\star$ be a target power profile with distribution $P$, and let $\|g\|_1=(2\pi)^{-1}\int_0^{2\pi}|g(\theta)|\,d\theta$ denote the normalized $L^1$ norm. For a periodic target of finite total variation $V(T^\star)$ over one period, including the periodic boundary, let $N=n+1$. The $L^1$ approximation error of the Fej\'er construction satisfies
\begin{equation}\label{eq:fejer-bv-error}
\|T_n-T^\star\|_1\le\frac{V(T^\star)(1+2\ln N)}{4N}.
\end{equation}
If $F_i$ is Lipschitz with constant $L_{\mathrm{Lip},i}$, the harvested-power error is bounded by $L_{\mathrm{Lip},i}$ times (\ref{eq:fejer-bv-error}). For a target with two power levels $\ell<u$ arranged in two contiguous phase intervals, the constructed power profiles obey
\begin{equation}\label{eq:multitone-error}
\|T_n-T^\star\|_1\le \frac{2(u-\ell)}{\pi\sqrt n}.
\end{equation}
If $F_i$ is Lipschitz continuous with constant $L_{\mathrm{Lip},i}$ on $[0,M]$, then $|H_i(P_n)-H_i(P)|\le2L_{\mathrm{Lip},i}(u-\ell)/(\pi\sqrt n)$. Here, the Lipschitz constants are specific to the rectifier maps, and are distinct from their normalized activation thresholds.
\end{theorem}
\begin{proof}
\emph{Target and smoothing.} Represent $P$ by a bounded periodic power profile $T^\star(\theta)$ with mean one. One construction assigns power levels to phase intervals according to the quantile function of $P$. For $n\ge1$, define the nonnegative Fej\'er kernel
\begin{equation}\label{eq:fejer-kernel}
K_n(\theta)=\frac1{n+1}\left|\sum_{k=0}^ne^{\mathrm jk\theta}\right|^2
\end{equation}
and the smoothed profile
\begin{equation}\label{eq:fejer-power}
T_n(\theta)=\frac1{2\pi}\int_0^{2\pi}
K_n(\theta-\phi)T^\star(\phi)\,d\phi.
\end{equation}
Because $K_n\ge0$ and its average over one period equals one, $T_n$ retains mean one and satisfies $0\le T_n(\theta)\le M$ pointwise. The convolution therefore preserves both constraints exactly.

\emph{Multisine representation.} The convolution in (\ref{eq:fejer-power}) is a nonnegative trigonometric polynomial of degree at most $n$. Fej\'er--Riesz factorization~\cite{dumitrescu07} provides complex weights $w_0,\ldots,w_n$ such that
\begin{equation}\label{eq:multitone-factor}
{T_n(\theta)=\left|\sum_{k=0}^nw_ke^{\mathrm jk\theta}\right|^2.}
\end{equation}
Thus, $x_n(t)=\sqrt Q\sum_{k=0}^nw_ke^{\mathrm j2\pi k\Delta f t}$ with $\tau_{\mathrm c}\Delta f$ a positive integer has normalized power profile $T_n(2\pi\Delta f t)$ and uses at most $n+1$ tones.

As $n$ increases, Fej\'er smoothing approaches the target in mean absolute difference, so $\|T_n-T^\star\|_1\to0$. As a result, the distributions $P_n$ converge weakly to $P$. Continuity of each $F_i$ on the bounded interval $[0,M]$ implies convergence of its time-averaged response, proving (\ref{eq:multitone-conv}). Continuity of the secrecy function then proves (\ref{eq:multitone-rate-limit}). For a two-level target taking values $\ell$ and $u$, choose the quantile profile $T^\star$ to have one contiguous interval at each level. This placement preserves the distribution and gives Fourier coefficients satisfying $|\widehat T^\star(k)|\le(u-\ell)/(\pi|k|)$. Fej\'er smoothing multiplies the $k$th coefficient by $(1-|k|/(n+1))_+$. Parseval's identity yields
\begin{equation}\label{eq:multitone-parseval}
\begin{aligned}
\|T_n-T^\star\|_2^2
&\le\frac{2(u-\ell)^2}{\pi^2}\left[
\frac{n}{(n+1)^2}+\sum_{k>n}\frac1{k^2}\right]\\
&\le\frac{4(u-\ell)^2}{\pi^2n},
\end{aligned}
\end{equation}
where $\|\cdot\|_2$ denotes the normalized $L^2$ norm. Using $\|g\|_1\le\|g\|_2$ gives (\ref{eq:multitone-error}), followed by the Lipschitz harvesting bound.

For a bounded-variation target, with $N=n+1$ and $|\delta_\phi|\le1/2$, $K_{N-1}(2\pi\delta_\phi)\le\min\{N,1/(4N\delta_\phi^2)\}$. Integration of $|\delta_\phi|K_{N-1}(2\pi\delta_\phi)$ on this interval, splitting at $1/(2N)$, gives an upper bound of $(1+2\ln N)/(4N)$. The bounded-variation translation estimate $\|T^\star(\cdot-2\pi\delta_\phi)-T^\star\|_1\le V(T^\star)|\delta_\phi|$ then bounds the Fej\'er profile error by $V(T^\star)(1+2\ln N)/(4N)$. This proves (\ref{eq:fejer-bv-error}) and its harvesting bound by Lipschitz continuity.
\end{proof}

The Fej\'er construction preserves both power constraints. For targets with a finite number of power-level transitions, a faster approximation follows by concentrating the positive smoothing kernel near the origin.

\begin{proposition}[Jackson approximation for bounded-variation power profiles]\label{prop:jackson-refinement}
Let $T^\star$ be a periodic normalized power profile with mean one, $0\le T^\star\le M$, and finite total variation $V(T^\star)$. For $m\ge2$, define
\begin{equation}\label{eq:jackson-kernel}
\mathcal J_m(\theta)=\frac{3m}{2m^2+1}K_{m-1}(\theta)^2.
\end{equation}
Under normalized periodic convolution, $T_N^J=\mathcal J_m*T^\star$ retains mean one and satisfies the peak cap. Since $\mathcal J_m$ has degree $2m-2$, Fej\'er--Riesz factorization realizes $T_N^J$ with at most $N=2m-1$ tones. The resulting $L^1$ approximation error satisfies
\begin{equation}\label{eq:jackson-error}
\|T_N^J-T^\star\|_1\le\frac{3V(T^\star)}{2(N+1)}.
\end{equation}
For an ordered three-level target whose power levels $p_1\le p_2\le p_3$ occupy consecutive phase intervals, $V(T^\star)=2(p_3-p_1)$. The upper bound on its $L^1$ power-profile error is therefore $3(p_3-p_1)/(N+1)$. If receiver $i$ has a Lipschitz harvesting response with constant $L_{\mathrm{Lip},i}$, its output error is at most $L_{\mathrm{Lip},i}$ times~(\ref{eq:jackson-error}). If the secrecy objective is Lipschitz in both harvested powers, its error is bounded by the sum of the two harvesting-error bounds weighted by the corresponding secrecy Lipschitz constants.
\end{proposition}
\begin{proof}
The Fourier coefficients of $K_{m-1}$ are $1-|k|/m$ for $|k|<m$ and zero otherwise. Parseval's identity gives its mean square $(2m^2+1)/(3m)$, so $\mathcal J_m$ has unit mean. The positive kernel has trigonometric degree $2m-2$. Convolution thus preserves the pointwise interval $[0,M]$ and the mean, while Fej\'er--Riesz factorization gives at most $N$ complex tones. With $\delta_\phi\in[-1/2,1/2]$, the earlier Fej\'er kernel satisfies $K_{m-1}(2\pi\delta_\phi)\le\min\{m,(4m\delta_\phi^2)^{-1}\}$. Splitting the weighted integral at $|\delta_\phi|=1/(2m)$ gives $\int_{-1/2}^{1/2}|\delta_\phi|K_{m-1}(2\pi\delta_\phi)^2\,d\delta_\phi\le1/2$. Because $(2m^2+1)/(3m)\ge2m/3$, the first absolute moment of $\mathcal J_m$ is no greater than $3/(4m)$. The bounded-variation translation estimate $\|T^\star(\cdot-2\pi\delta_\phi)-T^\star\|_1\le V(T^\star)|\delta_\phi|$ proves~(\ref{eq:jackson-error}). The harvesting and secrecy bounds follow by Lipschitz continuity.
\end{proof}
Both kernels construct feasible coefficients and approximate the same distribution benchmark. Global coefficient optimization at a fixed tone count remains a separate problem. For bounded-variation targets, Jackson smoothing has an $O(1/N)$ $L^1$ error bound. The earlier Fourier-coefficient argument gives an $O(N^{-1/2})$ Fej\'er $L^1$ error bound for two-level profiles, but a direct bounded-variation estimate improves it to $O((\log N)/N)$. These comparisons concern analytical bounds, and the secrecy-rate ordering of the two kernels can depend on the target and channel. The construction uses a classical positive-kernel approximation technique~\cite{devore93}.

Equations~(\ref{eq:multitone-conv}) and~(\ref{eq:multitone-rate-limit}) establish simultaneous convergence at the source and Jim. Increasing the smoothing order increases the number of available tones while preserving the radiated mean power and charging duration.

The same construction applies when the beacon charges $N_U$ confidential uplink transmitters and $N_J$ friendly jammers. For each realized vector of flat charging-link gains, continuity of all ${N_U}+{N_J}$ rectifier maps implies $\max_i|H_i(P_n)-H_i(P)|\to0$. For a two-level target, the simultaneous error is at most $2(u-\ell)\max_i L_{\mathrm{Lip},i}/(\pi\sqrt n)$, where $L_{\mathrm{Lip},i}$ includes the realized charging gain. Under bounded rectifier outputs, or an integrable response envelope, dominated convergence extends the result to ensemble-average harvesting over fading charging links. The construction approximates all harvested powers simultaneously. The target distribution can be selected using the corresponding secrecy objective, as discussed in Section~\ref{sec:multiple-nodes}.

Let $R_{\mathrm{MT}}^\star(N)$ denote the supremum unclipped secrecy rate over all feasible multisine waveforms using at most $N$ equally spaced tones, with freely chosen complex coefficients and admissible tone spacing. Each multisine induces a feasible distribution, while Theorem~\ref{thm:multitone-density} can approach any distribution-optimal design. Therefore,
\begin{equation}\label{eq:multitone-global-limit}
{\lim_{N\to\infty}R_{\mathrm{MT}}^\star(N)
=\max_{P\in\Pset_M}\mathcal R(P).}
\end{equation}
Because additional coefficients may be set to zero, $R_{\mathrm{MT}}^\star(N+1)\ge R_{\mathrm{MT}}^\star(N)$. Unlike optimization of a multisine with a prescribed tone count~\cite{clerckx16}, this result allows the number of tones to increase. At fixed tone spacing, increasing the tone count to approach the distribution optimum can also increase occupied bandwidth. Spectral emission limits, PA distortion, frequency-selective charging links, and rectifier memory are outside the assumptions of this result.

A quantitative bound follows from the Jackson construction when the rectifier responses are Lipschitz continuous. For known uplink gains, define
\begin{equation}\label{eq:rate-lipschitz-constant}
C_R=\frac{\max\{a,b\}\rho_S L_{\mathrm{Lip},S}+\max\{\beta,d\}\rho_J L_{\mathrm{Lip},J}}{\ln 2}.
\end{equation}
The unclipped logarithmic rate difference in (\ref{eq:secrecy}) has partial derivatives bounded in absolute value by $\max\{a,b\}/\ln 2$ and $\max\{\beta,d\}/\ln 2$, respectively. For the latter, each of the two nonnegative terms inside the difference in (\ref{eq:partials}), including the factor $S$, is bounded by the corresponding interference gain. The positive-part operation is 1-Lipschitz. Thus, the secrecy-rate difference between two designs is bounded by $C_R$ times their mean absolute power-profile difference. By Theorem~\ref{thm:three}, an optimal distribution can use at most three levels, which can be arranged in increasing order on consecutive phase intervals. Its total variation is at most $2M$. For any budget $N\ge3$, choose the largest odd tone count no greater than $N$ in Proposition~\ref{prop:jackson-refinement}. Its tone count plus one is at least $N$. Consequently,
\begin{equation}\label{eq:finite-tone-rate-gap}
0\le R_{\mathrm{dist}}^\star-R_{\mathrm{MT}}^\star(N)\le\frac{3MC_R}{N}.
\end{equation}
For a prescribed absolute rate gap $\epsilon>0$ in bits/channel use, a sufficient tone budget is $N\ge\max\{3,\lceil3MC_R/\epsilon\rceil\}$, where $\lceil\cdot\rceil$ rounds up to the next integer. The inverse-tone-count bound quantifies convergence using worst-case constants. The constants in the numerical examples are conservative because the estimate combines worst-case rectifier slopes and secrecy sensitivities. It also holds for the gap between the distribution optimum and the constructed Jackson waveform. For channel-adaptive designs under fading, averaging (\ref{eq:finite-tone-rate-gap}) bounds the ASR gap by $3M\E[C_R]/N$ when $M$ is fixed and $\E[C_R]$ is finite. These bounds apply to perfect instantaneous CSI and Lipschitz memoryless rectifiers with harvested powers as in (\ref{eq:harvest}). For diode load power, which is a nonlinear function of the averaged moments, a separate Lipschitz constant for that mapping is needed. The stated constant also does not apply directly to an outage objective or a design subject to additional reception constraints.

Theorem~\ref{thm:multitone-density} requires continuity of the two rectifier maps and applies to polynomial, logistic, and sensitivity--saturation responses. More generally, let $\mathcal U(H_S,H_J\mid\mathcal I)$ be any continuous conditional performance functional for a fixed Eve-information state $\mathcal I$. Then the same construction gives $\mathcal U(H_S(P_n),H_J(P_n)\mid\mathcal I)\to\mathcal U(H_S(P),H_J(P)\mid\mathcal I)$. This includes continuous SOP functionals conditioned on CSI and the Bob-rate objective on their applicable feasible domains. For a two-level target, if $\mathcal U$ is Lipschitz in its harvested-power arguments with constants $K_S,K_J$, then the convergence error is bounded by $2(u-\ell)(K_SL_{\mathrm{Lip},S}+K_JL_{\mathrm{Lip},J})/(\pi\sqrt n)$. This bound requires the stated Lipschitz property and may fail at an SOP discontinuity. For the design without Eve information, a target on an active reception or jamming constraint also requires a separate finite-tone feasibility check. The available Eve CSI determines the optimal target distribution, whereas the synthesis procedure applies to any admissible target.

\endgroup

Any invertible transform of unrestricted Fourier-tone coefficients, including a discrete fractional Fourier transform~\cite{candan00}, preserves the feasible waveform set and optimum exactly, as does the complete ZC basis below. For Haar and other wavelet \emph{pulse} constructions, the harvested-power and secrecy convergence results remain valid when the synthesized normalized envelope preserves mean and peak power, $\E[T_N]=1$ and $0\le T_N\le M$, and converges to the target in $L^1$, $\|T_N-T^\star\|_1\to0$. Unlike Fej\'er and Jackson synthesis, these envelope conditions do not by themselves guarantee a realization using finitely many Fourier tones or compliance with a specified spectral emission mask.

\subsection{Multisine Clipping and Peak Feasibility}\label{sec:mt-clipping}
\begingroup
Although the constructed multisines already satisfy the peak cap, clipping changes their output power distributions. We quantify the limiting distribution after clipping and equal-mean normalization.
\begin{corollary}[Clipping convergence and two-level power distributions]\label{cor:clipping}
Let $T_n$ be the peak-feasible power profiles from Theorem~\ref{thm:multitone-density}. Define the operator that clips envelope power at $c$ and then restores unit mean as
$C_c(V)=\min\{V,c\}/\E[\min\{V,c\}]$ for a fixed $0<c\le M$. If $\mu_c=\E[\min\{T^\star,c\}]>0$, then $C_c(T_n)$ satisfies the same mean and peak constraints, and
\begin{equation}\label{eq:clippedconvergence}
{\lim_{n\to\infty}\mathcal R(P_{n,c})=\mathcal R(P_c),}
\end{equation}
where $P_{n,c}$ and $P_c$ are the distributions of $C_c(T_n)$ and $C_c(T^\star)$, respectively. For a two-level target $\Pr(T^\star=\ell)=p$ and $\Pr(T^\star=u)=1-p$, with $0\le\ell<1<u\le M$, clipping at $\ell<c\le u$ gives
\begin{equation}\label{eq:twolevelclip}
\begin{gathered}
\mu_c=p\ell+(1-p)c,\\
P_c:\quad \left\{\frac{\ell}{\mu_c},\frac{c}{\mu_c}\right\}
\ \text{with probabilities }\{p,1-p\},\\
M_c=\frac{c}{\mu_c},\qquad
\frac{dM_c}{dc}=\frac{p\ell}{\mu_c^2}\ge0.
\end{gathered}
\end{equation}
When $\ell=0$, $P_c=P$ and $M_c=1/(1-p)$ for every $0<c\le u$. Thus, ideal equal-mean clipping cannot change an exact on/off power distribution or reduce its PAPR.
\end{corollary}
\begin{proof}
Let $\mu_n=\E[\min\{T_n,c\}]$. The identity
$\mu_n=\int_0^c\Pr(T_n>z)\,dz$ follows by integrating the clipped power. Since $0\le T_n\le M$ and $\E[T_n]=1$, we have $\min\{T_n,c\}\ge(c/M)T_n$. Hence, $\mu_n\ge c/M$, and $0\le C_c(T_n)\le M$. Because $\min\{\cdot,c\}$ is 1-Lipschitz,
\begin{equation}\label{eq:clippingbound}
\left\|C_c(T_n)-C_c(T^\star)\right\|_1
\le \frac{2\|T_n-T^\star\|_1}{\mu_n}.
\end{equation}
Because $\|T_n-T^\star\|_1\to0$ and $\mu_n\ge c/M$, the right-hand side tends to zero by Theorem~\ref{thm:multitone-density}. Continuity of the rectifiers and secrecy function gives (\ref{eq:clippedconvergence}). For two levels, direct normalization yields (\ref{eq:twolevelclip}). Differentiating $c/[p\ell+(1-p)c]$ gives its peak derivative. If $\ell=0$, unit mean requires $u=1/(1-p)$, so $C_c(T^\star)$ still has levels $0$ and $u$ with the original probabilities.
\end{proof}
Equation (\ref{eq:clippedconvergence}) establishes convergence to the clipped target $P_c$, not necessarily to $P$. The result permits spectral regrowth and assumes fixed mean radiated power, unlike the variable-mean, PA-peak-constrained problem.

\endgroup
\subsection{ZC-Phased Multisine and Full Cyclic-Shift Basis}\label{sec:zc-basis-analysis}
\begingroup
\emph{Constant-envelope and ZC-phase distinctions.} Under the frequency-flat memoryless rectifier model, phase does not influence harvesting once the continuous-time envelope-power profile is fixed. A continuously constant-envelope chirp and a single sinusoid both yield $T\equiv1$ under the memoryless harvesting model. An odd-length ZC sequence~\cite{chu72} of length $N$ and root $q$ satisfying $\gcd(q,N)=1$ is
\begin{equation}\label{eq:zc-sequence}
z_q[k]=\exp\left(-\mathrm j\pi q\frac{k(k+1)}{N}\right).
\end{equation}
For even $N$, replace $k(k+1)$ by $k^2$. Its samples have $|z_q[k]|=1$. A multisine signal whose frequency-domain coefficients use ZC phases is different from a conventional time-domain ZC sequence. Even if its inverse discrete Fourier transform (IDFT) samples have constant magnitude, the interpolated continuous-time multisine signal can have varying envelope power.

We write the ZC-phase multisine as
\begin{equation}\label{eq:zc-multisine}
\begin{aligned}
x_{N,q}(t)&=\sqrt Q\sum_{k=0}^{N-1}w_ke^{\mathrm j2\pi k\Delta ft},\\
w_k&=a_kz_q[k],\quad\sum_ka_k^2=1.
\end{aligned}
\end{equation}
In this restricted family, we choose the valid ZC root $q$ and nonnegative amplitudes $a_k$, but the root fixes all relative tone phases. In an unrestricted multisine, $z_q[k]$ is replaced by $e^{\mathrm j\theta_k}$ with independently selectable phases $\theta_k$. Allowing all phases $\theta_k$ to vary independently removes the ZC-phase restriction. When the amplitudes $a_k$ are unequal, the frequency-domain coefficients are no longer a constant-amplitude ZC sequence, although they retain the selected ZC phase pattern. We therefore call this a \emph{ZC-phased multisine}, rather than an unmodified ZC waveform. Comparisons of these waveform families must therefore specify which roots, tone amplitudes, phases, tone counts, and clipping operations are permitted.

The restricted family in (\ref{eq:zc-multisine}) is a subset of unrestricted multisine, so its optimum cannot exceed the unrestricted optimum under identical constraints. We next show that a full cyclic-shift ZC basis, rather than a single ZC phase vector, spans all unrestricted coefficients.

\subsubsection{Full ZC basis as an alternative multisine coefficient representation}\label{thm:zc-basis}

To distinguish a prescribed ZC phase pattern from a complete coefficient representation, we examine the span of all circular shifts. Let $N\ge1$, let $q$ be coprime to $N$, and write $z_q[k]$ for the unit-modulus ZC sequence defined in~(\ref{eq:zc-sequence}), with indices taken modulo $N$. Define the $N\times N$ coefficient-basis matrix
\begin{equation}\label{eq:zc-basis-matrix}
(\mathbf Z_{\rm b})_{k,m}=N^{-1/2}z_q[(k-m)\bmod N],\quad 0\le k,m<N.
\end{equation}
Here, $(\cdot)^H$ denotes conjugate transpose, $I_N$ is the $N$-dimensional identity matrix, and $\mathbf Z_{\rm b}^H\mathbf Z_{\rm b}=I_N$. Every unrestricted $N$-tone coefficient vector $\mathbf w\in\mathbb C^N$ has the unique representation
\begin{equation}\label{eq:zc-basis-map}
{\mathbf w=\mathbf Z_{\rm b}\mathbf c_{\rm ZC},\qquad\mathbf c_{\rm ZC}=\mathbf Z_{\rm b}^H\mathbf w.}
\end{equation}
Consequently, for an identical unit-mean constraint, peak cap, tone spacing, and channel-conditioned secrecy objective,
\begin{equation}\label{eq:zc-basis-optimum}
{R_{\rm ZC,basis}^{\star}(N)=R_{\rm MT}^{\star}(N).}
\end{equation}
Equation~(\ref{eq:zc-basis-optimum}) compares the unclipped optima. Equality also holds between the two clipping-allowed optima when both families use the same optional equal-mean clipping operation. It holds for each fixed channel realization and therefore also after averaging the realization-specific optimized rates.

\par \emph{Derivation.} By the established zero cyclic autocorrelation property of ZC sequences~\cite{chu72}, the inner product between distinct normalized cyclic shifts is
\begin{equation}\label{eq:zc-orthogonal}
\frac1N\sum_{k=0}^{N-1}z_q[k-m]z_q^*[k-n]
=\delta_{mn}.
\end{equation}
Here, $\delta_{mn}$ is the Kronecker delta and $(\cdot)^*$ denotes complex conjugation. The difference between the two quadratic exponents is linear in $k$. For $m\ne n$, the resulting geometric sum vanishes because $q$ is coprime to $N$. For $m=n$, the sum equals one. Thus, the columns of $\mathbf Z_{\rm b}$ are orthonormal, proving $\mathbf Z_{\rm b}^H\mathbf Z_{\rm b}=I_N$. The mapping~(\ref{eq:zc-basis-map}) is therefore bijective and preserves coefficient energy, $\|\mathbf c_{\rm ZC}\|_2=\|\mathbf w\|_2$. It generates exactly the same continuous-time multisine waveform for each pair of mapped coefficients, so the radiated mean, pointwise peak, and two harvested powers are unchanged. Applying the same clipping operator to identical waveforms also produces identical clipped outputs. Hence, both coefficient descriptions generate the same feasible waveforms and attain the same optimal objective value.

\emph{Finite-tone and asymptotic implications.} Equation~(\ref{eq:zc-basis-optimum}) gives exact equivalence at finite $N$ for a complete basis with free complex weights. Combining it with Theorem~\ref{thm:multitone-density} yields
\begin{equation}\label{eq:zc-basis-limit}
\lim_{N\to\infty}R_{\rm ZC,basis}^{\star}(N)
=\max_{P\in\Pset_M}\mathcal R(P).
\end{equation}
The limit assumes frequency-flat charging links, continuous memoryless rectifier responses, and the stated peak cap. More precisely, for a fixed Eve-channel realization, define $R_N^{0,\star}=R_{\mathrm{MT}}^\star(N)$ as the optimal secrecy rate over all peak-feasible unrestricted waveforms using at most $N$ tones without clipping, $R_N^{c,\star}$ as the optimum when equal-mean clipping is optional, and $R_{\rm dist}^\star$ as the optimum over all feasible charging-power distributions. Since the first family is contained in the second and both are bounded by the distribution-optimal value,
\begin{equation}\label{eq:clip-advantage-vanishes}
0\le R_N^{c,\star}-R_N^{0,\star}
\le R_{\rm dist}^\star-R_N^{0,\star}\longrightarrow 0.
\end{equation}
The limit follows from Theorem~\ref{thm:multitone-density}. Under the Lipschitz assumptions of (\ref{eq:finite-tone-rate-gap}), the same inequality bounds the optimal clipping advantage by $3MC_R/N$, including the case where clipping introduces additional output frequencies. Averaging over fading retains convergence when the corresponding rates are integrable and gives an ASR clipping-gain bound of $3M\E[C_R]/N$ when $\E[C_R]$ is finite. Finite searches may attain lower rates. The asymptotic gap for the restricted ZC-phase family with $w_k=a_kz_q[k]$ remains open. The equivalence uses all $N$ freely weighted cyclic shifts in frequency-coefficient space, not a single ZC sequence.

Table~\ref{tab:zc-families} summarizes the admissible coefficient classes and clipping options.
\begin{table*}[t]
\caption{ZC and multisine families under equal-mean and peak constraints.}
\label{tab:zc-families}
\centering\footnotesize
\setlength{\tabcolsep}{5pt}
{\setlength{\tabcolsep}{3pt}\renewcommand{\arraystretch}{1.12}\begin{tabular}{|p{0.19\textwidth}|p{0.235\textwidth}|p{0.205\textwidth}|p{0.235\textwidth}|}
\hline
Family & Adjustable variables & No clipping & Optional equal-mean clipping \\\hline
Conventional ZC samples & Root and overall scale & Unit magnitude at defined sequence samples & No change to an ideal constant-envelope profile \\\hline
Restricted ZC-phase multisine & Valid ZC root and independently selected $a_k\ge0$ & Must satisfy input PAPR cap & Clipping can alter the harvesting tradeoff and improve secrecy \\\hline
Full cyclic-shift ZC basis & Arbitrary complex weights on all $N$ shifts & Exactly equivalent to unrestricted multisine & Exactly equivalent to clipped unrestricted multisine \\\hline
Unrestricted multisine & Independently chosen complex tone coefficients & Same feasible set as full ZC basis & Same feasible set as clipped full ZC basis \\\hline
\end{tabular}}
\end{table*}

\endgroup
\subsection{Waveform Moments, Clipping, and Diode Load Mapping}\label{sec:zc-moments-clipping}
\begingroup
\emph{Exact continuous-time 4th-order characterization.} With coefficients $w_k=a_ke^{\mathrm j\theta_k}$ and $\sum_k|w_k|^2=1$, define their \emph{aperiodic} correlations
\begin{equation}\label{eq:zc-correlation}
r_m=\sum_{k=0}^{N-1-m}w_{k+m}w_k^*,\quad 0\le m<N.
\end{equation}
Expanding $U(t)=|\sum_k w_ke^{\mathrm j2\pi k\Delta ft}|^2$ and averaging over one complete period gives
\begin{equation}\label{eq:zc-fourthmoment}
{\E[U^2]=1+2\sum_{m=1}^{N-1}|r_m|^2.}
\end{equation}
Indeed, $U(t)=\sum_{m=-(N-1)}^{N-1}r_m e^{\mathrm j2\pi m\Delta ft}$ with $r_{-m}=r_m^*$. Orthogonality of the harmonics over a complete period gives~(\ref{eq:zc-fourthmoment}). Even when full-length, equal-amplitude ZC phases yield constant-magnitude nominal IDFT samples, they generally produce nonzero \emph{aperiodic} correlations and continuous-time envelope fluctuations between those samples. For example, if all $a_k=1/\sqrt N$ and $N>1$, then $|r_{N-1}|=1/N$ and $\E[U^2]\ge 1+2/N^2>1$. Thus, constant-magnitude samples do not guarantee a constant continuous-time envelope. In the 4th-order rectifier model, $H_i=A_i+B_i\E[U^2]$. Increasing $\E[U^2]$ cannot reduce either harvested power. If additional jamming reduces Bob's rate more than Eve's, its secrecy penalty can offset the benefit of increased source power.

\emph{Equal-mean clipping, with and without ZC phases.} For either multisine family, apply the same ideal envelope clipper to the unmodified normalized power $U$,
\begin{equation}\label{eq:zc-clip}
T_c=\frac{\min\{U,c\}}{m_1(c)},\qquad
m_1(c)=\E[\min\{U,c\}],
\end{equation}
where clipping is optional. If $c\le\operatorname{ess\,sup}U$, its realized PAPR is $M_c=c/m_1(c)$, and the candidate is feasible only if $M_c\le M$. Otherwise, clipping is inactive and the original PAPR must already satisfy the cap. The harvested output is $H_i(c)=\E[F_i(T_c)]$. For a sensitivity-and-saturation model, it can be evaluated from the clipped power distribution.

The 4th-order rectifier permits an additional exact result. Define $m_2(c)=\E[\min\{U,c\}^2]$. For nonnegative $U$,
\begin{equation}\label{eq:zc-clipped-moments}
\begin{aligned}
m_1(c)&=\int_0^c\Pr(U>t)\,dt,\\
m_2(c)&=2\int_0^ct\Pr(U>t)\,dt,\\
\E[T_c^2]&=\frac{m_2(c)}{m_1(c)^2}.
\end{aligned}
\end{equation}
At continuity points of the power distribution, differentiation yields
\begin{equation}\label{eq:zc-clipping-monotonic}
{\frac{d\E[T_c^2]}{dc}=
\frac{2\Pr(U>c)\,[c m_1(c)-m_2(c)]}{m_1(c)^3}\ge0.}
\end{equation}
The inequality follows from $c m_1(c)-m_2(c)=\E[U_{\rm clip}(c-U_{\rm clip})]\ge0$, where $U_{\rm clip}=\min(U,c)$. Therefore, lowering the clipping threshold cannot increase $\E[T_c^2]$ for a fixed input waveform when the mean is restored to one. The conclusion holds for restricted ZC-phase and unrestricted multisine inputs alike. Nevertheless, clipping can improve secrecy under sensitivity-and-saturation models because it changes source and jammer harvesting differently.

\emph{A two-tone identity and the proper role of chirps.} With two nonzero tones separated by $\Delta f$, normalized power is $U(t)=1+2a_0a_1\cos(2\pi\Delta ft+\theta_1-\theta_0)$. Averaging over a full period eliminates the constant phase offset. Thus, for fixed tone amplitudes, ZC-constrained and unrestricted two-tone waveforms have identical harvested-power distributions, before or after identical clipping. For $N>2$, the correlation terms in (\ref{eq:zc-fourthmoment}) depend on phase relationships, so tone-root selection and amplitude optimization can matter. Similarly, superposing $L$ linear chirps with common chirp rate $\kappa_{\rm ch}$ and time shift $\tau_{\rm ch}$ over their common unwindowed interval gives
\begin{equation}\label{eq:chirp-superposition}
\sum_{m=0}^{L-1}e^{\mathrm j\pi\kappa_{\rm ch}(t-m\tau_{\rm ch})^2}
=e^{\mathrm j\pi\kappa_{\rm ch}t^2}\sum_{m=0}^{L-1}e^{\mathrm j\pi\kappa_{\rm ch}\tau_{\rm ch}^2m^2}e^{-\mathrm j2\pi\kappa_{\rm ch}\tau_{\rm ch} mt}.
\end{equation}
Thus, the superimposed chirps have the power envelope of a particular quadratic-phase multisine. A single chirp without amplitude modulation remains constant envelope. Optimality of a conventional ZC sequence, a single chirp, or a prescribed chirp superposition requires a separate analysis.

For any unit-modulus phase function $\psi(t)$, the mathematical construction $x(t)=\sqrt{QT^\star(t)}\psi(t)$ reproduces the chosen normalized-power profile. In particular, the same identity applies to $\psi(t)=1$, an ordinary sinusoid, a chirp, or suitably defined ZC phases. This follows from choosing the amplitude envelope independently of the phase, not from a special advantage of ZC phases. Arbitrary amplitude switching can broaden the spectrum and destroy the original constant-modulus or correlation properties. An amplitude profile imposed on ZC phases is therefore not a distinct envelope design. Finally, hard envelope clipping may introduce spectral components outside the $N$ input tones, and none of these ideal models establishes PA efficiency, mask compliance, or performance under frequency-selective charging and rectifier memory.
\endgroup

\subsection{Diode Load-Power Interpretation}\label{sec:diode-waveform}
The aperiodic-correlation formula~(\ref{eq:zc-fourthmoment}) supplies $v=\E[T^2]$ for the diode-current and load-power mappings in~(\ref{eq:clerckx-zdc}) and~(\ref{eq:diode-lambert})--(\ref{eq:diode-load-power}). For 6th-order rectification, the third moment $w_3=\E[T^3]$ must also be evaluated within the region of Proposition~\ref{thm:diode-sixth}. These mappings use carrier-cycle averaging and idealized steady-state output filtering, not broadband harmonic-balance simulation.

\section{Numerical Evaluation}\label{sec:numerical}
We first evaluate how much distribution optimization improves SOP and how this depends on the rectifier model and Eve CSI. We then quantify how much of the distribution-level gain can be retained by finite-tone waveforms under the same mean-power and peak-cap constraints. In the waveform experiments, the ASR is $\E_{\mathcal G}[R_{\mathrm s}(S,J)]$, where $\mathcal G$ denotes the random channel gains and charging inputs specified for each experiment. ASR is measured per uplink channel use. The theoretical bounds concern the exact optimum, whereas waveform experiments use numerical distribution benchmarks.
\subsection{Harvest Region and SOP Under Different Rectifier Models}
\begin{figure}[!t]
\centering
\includegraphics[width=\columnwidth]{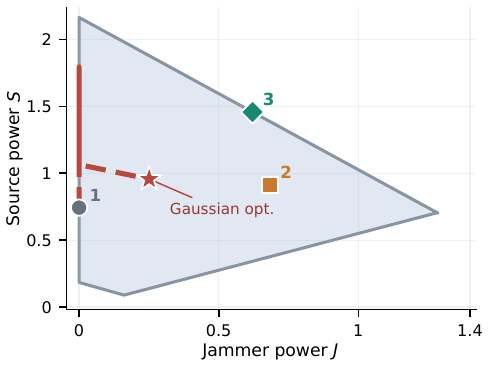}
\caption{Attainable source and jammer harvest region for $\E[T]=1$ and $M=4$, with the clipped-Gaussian locus and fixed-gain optima.}
\label{fig:harvest_geometry}
\end{figure}

\begin{figure*}[!t]
\centering
\begin{minipage}[b]{0.46\textwidth}\centering
\includegraphics[width=\linewidth]{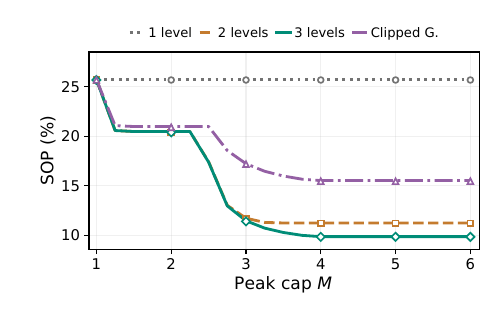}\par
\small (a)
\end{minipage}\hfill
\begin{minipage}[b]{0.46\textwidth}\centering
\includegraphics[width=\linewidth]{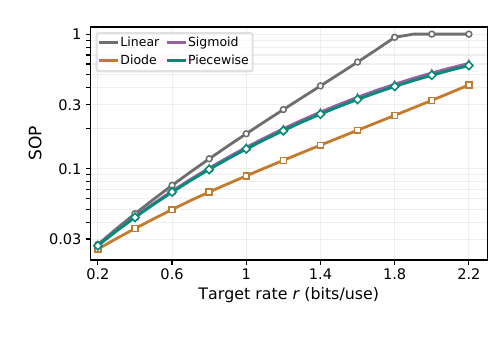}\par
\small (b)
\end{minipage}
\caption{SOP under Rayleigh fading: (a) versus peak cap $M$ for piecewise EH and (b) versus target confidential rate for linear, 4th-order diode-load, sigmoid, and piecewise EH. All EH responses are illustrative normalized models rather than measured rectifier efficiencies.}
\label{fig:sop_comparison}
\end{figure*}

\begin{figure*}[!t]
\centering
\begin{minipage}[b]{0.46\textwidth}\centering
\includegraphics[width=\linewidth]{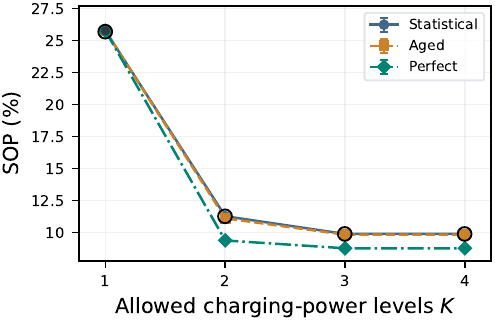}\par
\small (a)
\end{minipage}\hfill
\begin{minipage}[b]{0.46\textwidth}\centering
\includegraphics[width=\linewidth]{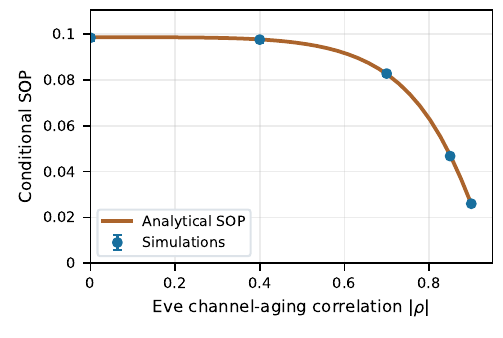}\par
\small (b)
\end{minipage}
\caption{Impact of Eve CSI on SOP: (a) statistical, aged, and perfect CSI for a common fading distribution and feasible codebook (open circles: statistical-CSI analytical SOP), and (b) analytical and simulated conditional SOP versus Eve channel correlation for a fixed charging design.}
\label{fig:csi_comparison}
\end{figure*}

For Figs.~\ref{fig:harvest_geometry}, \ref{fig:sop_comparison}, and \ref{fig:csi_comparison}, we set $\E[T]=1$, $(\rho_S,\rho_J)=(2.75,5)$, and Bob's gains $(a,\beta)=(4.9,0.26)$. The peak cap is $M=4$ except in Fig.~\ref{fig:sop_comparison}(a). The piecewise activation and saturation thresholds $(\eta_i/x_i,\zeta_i/x_i)$ are $(0.9,1.27)$ at the source and $(2.4,3.9)$ at Jim. In this numerical comparison, $K$ denotes the maximum number of power levels (the notation used in the figures), not the number of jammers. Figure~\ref{fig:harvest_geometry} fixes Eve's gains at $(1.65,2.1)$. Figure~\ref{fig:sop_comparison} and Fig.~\ref{fig:csi_comparison}(a) use independent exponential Eve gains with means $(\bar b,\bar d)=(1.65,2.1)$, while Fig.~\ref{fig:csi_comparison}(b) conditions them on earlier observations.

In Fig.~\ref{fig:harvest_geometry}, the axes are Jim's uplink power $J$ and the source uplink power $S$, respectively, as defined in (\ref{eq:powerbalance}). The blue polygon is the convex hull of mean-one mixtures of rectifier knots (Theorem~\ref{thm:knot}). For $K=1$, $T=1$ activates only the source, giving marker~1 at $(J,S)=(0,0.74)$. From marker~2 to marker~3, $S$ increases from $0.91$ to $1.46$ and $J$ decreases from $0.68$ to $0.62$. More source power and less interference at Bob outweigh the reduction in jamming at Eve. The dashed locus shows the harvest pairs as the Gaussian clipping threshold varies, and the red star gives its best known-gain secrecy rate. This family attains only part of the polygon.

Figure~\ref{fig:sop_comparison}(a) shows analytical SOP (lines) and independent simulation estimates (symbols) for $r=0.8$ bits/channel use. At $M=1$, only $T=1$ is feasible, so all curves start at $25.7\%$ and the one-level curve remains constant. Below Jim's activation threshold of $2.4$, only the source harvest can improve. At $M=1.27$, on/off charging reaches the instantaneous source saturation threshold, explaining the first plateau for two and three levels. Above $2.4$, the third level allows separate time allocation to source saturation and jammer activation. At $M=4$, the optimal two-level and polygon designs give SOPs of $11.25\%$ and $9.87\%$, respectively, compared with $15.52\%$ for optimized Gaussian clipping. The two-level search uses a grid including the knots and local refinement. Its best levels are $(0,3.41)$ with probabilities $(0.71,0.29)$. The three-level design uses $(0,1.27,3.9)$ with probabilities $(0.57,0.26,0.17)$. No further reduction occurs through $M=6$.

Figure~\ref{fig:sop_comparison}(b) varies $r$ from $0.2$ to $2.2$ bits/channel use and optimizes a fixed design for each target under statistical Eve CSI. Lines show (\ref{eq:outage}) and symbols show simulation estimates on a logarithmic axis. The linear response $T/4$ gives $(S,J)\approx(0.69,1.25)$ for every distribution. Bob's rate is then $1.82$ bits/channel use, beyond which outage is certain. Each unscaled sigmoid spans $10$--$90\%$ over the corresponding piecewise threshold interval and is normalized to zero at $T=0$ and one at $T=4$. Its harvest boundary is computed numerically. For the 4th-order diode-load model, $R_a=50~\Omega$, $R_L=10~\mathrm{k}\Omega$, $I_0=5~\mu\mathrm A$, $\vartheta=1.05(25.86~\mathrm{mV})$, and $(P_{\rm RF,S},P_{\rm RF,J})=(3,7)~\mu\mathrm W$. Each load power is normalized by its value at $v=\E[T^2]=4$.

At $r=0.8$ bits/channel use, the SOPs for the linear, diode-load, sigmoid, and piecewise models are $11.84\%$, $6.71\%$, $10.1\%$, and $9.87\%$, respectively. The piecewise value agrees with Fig.~\ref{fig:sop_comparison}(a) at $M=4$ under the same assumptions. Increasing the target rate expands the outage event for every design, but can change the optimal harvest allocation. In the piecewise model, $(S,J)$ changes from $(1.19,0.86)$ at $r=0.8$ to $(1.73,0.38)$ at $r=2.2$. More source power and less interference from Jim help preserve Bob's rate margin as the target increases. The curve ordering depends on the normalizations and operating points.

\subsection{Impact of Eve CSI and Channel Aging on SOP}
Figure~\ref{fig:csi_comparison}(a) compares the three CSI policies at $r=0.8$ bits/channel use using a common feasible codebook and distribution of current Eve gains. Both links follow independent stationary proper complex Gaussian Gauss--Markov models with correlation magnitude $0.75$. Statistical CSI selects one distribution for all frames, aged CSI uses earlier observations, and perfect CSI uses current gains. Since a controller can ignore additional information, the minimum SOP cannot increase as the available CSI improves.

For $K=1$, all policies use $T=1$. For $K=2$, the simulated SOPs are $11.22\%$, $11.07\%$, and $9.33\%$ with statistical, aged, and perfect CSI, respectively. For $K=3$, they are $9.85\%$, $9.76\%$, and $8.74\%$. The statistical designs use $(0,3.41)$ with probabilities $(0.71,0.29)$ at $K=2$ and $(0,1.27,3.9)$ with probabilities $(0.57,0.26,0.17)$ at $K=3$ (rounded). The open circles show the analytical statistical SOPs from Fig.~\ref{fig:sop_comparison}(a), agreeing with the simulation estimates. Aged CSI gives only a small improvement at this correlation for the chosen codebook. The $K=3$ and $K=4$ points coincide because the same three-level designs are retained, consistent with Theorem~\ref{thm:three}.

In Fig.~\ref{fig:csi_comparison}(b), we fix $(S,J)\approx(1.19,0.86)$ and the squared magnitudes of the earlier observations at the mean powers $(1.65,2.1)$. Both channels have the same correlation magnitude. At zero correlation, the observations provide no information and the SOP equals the statistical value of $9.87\%$. At unit correlation, the observed gains yield about $1.76$ bits/channel use, above the $0.8$ target. Increasing correlation concentrates the current gains around this favorable pair, reducing SOP to $8.27\%$ at $0.7$ and $2.59\%$ at $0.9$ for these observations. The simulation estimates and their $95\%$ confidence intervals agree with the series (\ref{eq:twoseries}). Unlike Fig.~\ref{fig:csi_comparison}(b), Fig.~\ref{fig:csi_comparison}(a) averages over both past and current gains.

\subsection{Finite-Tone Synthesis and Waveform Comparisons}
All experiments assume frequency-flat charging channels and the specified harvesting models. Numerical coefficient searches test peak feasibility on a time grid, whereas Fej\'er and Jackson synthesis satisfy the ideal continuous-time peak constraint analytically. The comparisons do not assess spectral emission-mask compliance.

\subsubsection{Waveform Design Under Joint Rayleigh Fading}
We evaluate the ASR using the logistic harvesting maps with $\kappa_S=\kappa_J=6$ and uplink utilization scales $(\rho_S,\rho_J)=(1.48,18.65)$. All waveform designs in this comparison use the same fixed radiated mean power, normalized peak cap $1\le M\le1.82$, and channel model. The uplink power gains and normalized charging inputs $(a,b,\beta,d,x_S,x_J)$ are independent exponential random variables with respective means $(3,2,0.5,1,2.5,0.4)$. For this full-CSI benchmark, the beacon selects its waveform or clipping threshold after observing all six quantities. This differs from designs with only statistical or delayed Eve-channel information. For the fixed-coefficient baseline, differential evolution with restarts searches $N\in\{2,4,8,16\}$ and screens candidates for sampled time-domain peak feasibility. The selected 16-tone coefficient vector remains fixed across channel states, while its ideal clipping threshold is selected adaptively. The 16-tone count identifies the selected baseline and is not a globally optimal tone count. For each channel state, the Gaussian baseline uses the analytically normalized clipped exponential power distribution, rather than a finite sampled Gaussian waveform. Both baselines adapt the clipping threshold to the channel, whereas the constructive design below adapts the complete coefficient vector. To evaluate the benefit of coefficient adaptation, we construct an unclipped multisine waveform for every channel state. We optimize that state's \emph{up-to-three-level} target distribution, smooth it with Fej\'er convolution, and obtain the tone coefficients by Fej\'er--Riesz factorization. The cap sweep evaluates 16, 32, 64, 128, and 256 tones, with degree $n=N-1$. At the largest cap we also evaluate 8 and 512 tones. We use the sweep to quantify convergence as the tone count increases. The resulting nonnegative power polynomial has mean one and continuous-time peak at most $M$ under the ideal model, without requiring clipping. The full weighted circular-shift ZC basis reconstructs these waveforms exactly, with the same constraints. The construction guarantees peak feasibility, while global finite-tone optimality and spectral compliance remain separate questions.

\begin{figure}[t]\centering
\includegraphics[width=0.83\columnwidth]{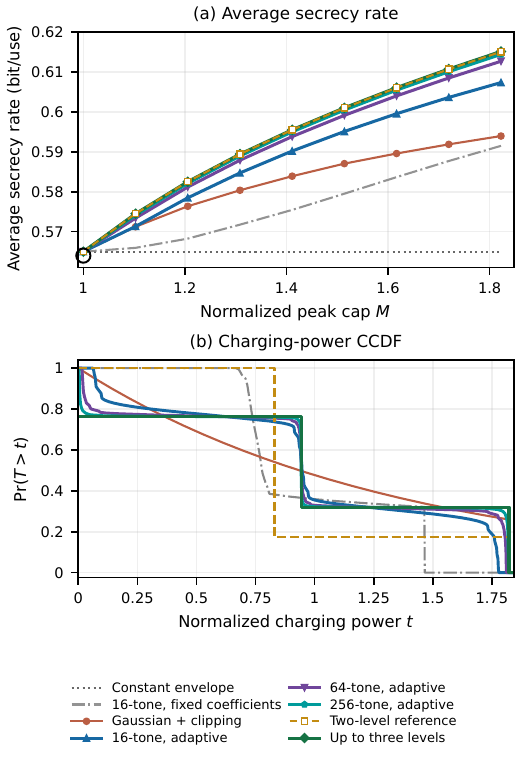}
\caption{(a) Average secrecy rate over Rayleigh fading versus normalized peak cap. (b) Charging-power CCDF for a representative channel state. Adaptive multisine waveforms approximate the up-to-three-level target. Distribution references are grid optimized. The open circle in (a) is the conditional analytical ASR averaged over the remaining gains.}\label{fig:gaussmultitone}
\end{figure}

For the distribution-level reference, we optimize two-level and up-to-three-level distributions separately for each channel state over the finite power grid and conditional joint-harvest geometry. Figure~\ref{fig:gaussmultitone} and Table~\ref{tab:gaussmultitone} compare the resulting ASRs. In panel (a), all plotted fixed-utilization curves start at the same rate to plotting precision. The open circle evaluates (\ref{eq:asrstatclosed}) at the constant-envelope powers, followed by numerical averaging over Bob and the charging links. The numerical average is $0.564$ bits/channel use, close to the sampled $0.565$ bits/channel use in the table. At $M=1$, the constraints $T\leq1$ and $\E[T]=1$ force $T=1$ almost surely. As the cap increases, the constant-envelope rate stays fixed. The optimized distribution can use the additional headroom to change the relative amounts harvested by the source and jammer in each channel state. The two distribution curves nearly coincide throughout the sweep. At the largest cap, only about $3.27\%$ of states gain more than $10^{-6}$ bits/channel use when a third level is allowed, which explains how a visible gain in the selected state can coexist with a small average gain. At $M\approx1.82$, adaptive Gaussian clipping and the fixed-coefficient 16-tone baseline both achieve about $0.59$ bits/channel use, with the Gaussian candidate ahead by about $0.4\%$. Because only its clipping threshold varies with the channel, this baseline cannot be used to judge fully CSI-adaptive multisine designs. When the multisine coefficients are adapted to approximate the state-dependent \emph{up-to-three-level} distribution, the reported average secrecy rate increases from about $0.61$ bits/channel use at 16 tones toward $0.62$ bits/channel use at 512 tones. Across the tone budgets reported in Table~\ref{tab:gaussmultitone}, the relative gain over adaptive Gaussian clipping increases from $2.25\%$ to approximately $3.5\%$. The grid-optimized two- and up-to-three-level benchmarks both round to $0.62$ bits/channel use. Their relative difference is below $0.02\%$ and is retained in the table. At 512 tones, the achieved rate is within $0.07\%$ of the up-to-three-level reference. The increasing ASR illustrates convergence toward the distribution benchmark, while global coefficient optimization at a finite tone count remains open.

The third level can nevertheless yield a larger improvement in individual channel states. For the particular state in Fig.~\ref{fig:gaussmultitone}(b), the two-level solution uses levels approximately $(0.83,1.82)$, whereas the up-to-three-level solution places probabilities approximately $(0.24,0.44,0.32)$ on power levels $(0,0.94,1.82)$. The jumps in the complementary cumulative distribution function (CCDF) equal the probabilities of the corresponding power levels. For $0<t<0.94$, approximately $0.76$ of the period lies above the threshold. Between the middle level and the peak, this fraction is approximately $0.32$. A finite-tone waveform transitions continuously between the target levels and therefore spends part of its period at intermediate powers, producing sloped portions in its CCDF. In contrast, hard clipping maps every input power above the threshold to the same normalized output level, producing a terminal jump in the CCDF. The best two- and three-level conditional secrecy rates found in the grid search are about $1.1$ and $1.14$ bits/channel use. A separate continuous local search gives a similar difference but does not prove a global optimum. 

The adaptive multisine CCDFs in Fig.~\ref{fig:gaussmultitone}(b) for 16, 64, and 256 tones approximate the \emph{three-level} distribution in that state. The gaps to the conditional reference decrease from approximately $0.03$ bits/channel use at 16 tones to less than $0.01$ bits/channel use at 256 tones, and decrease further at 1024 tones. Fej\'er smoothing cannot reproduce a discontinuous step exactly with finitely many tones, but the approximation converges while preserving normalized mean and peak power. In Fig.~\ref{fig:gaussmultitone}(b), the three-level distribution has probability approximately $0.24$ at zero power. Its CCDF therefore takes the value $0.76$ at $t=0$, whereas the finite-tone CCDFs take the value one because their smoothed power profiles are strictly positive. Convergence in distribution requires the finite-tone CCDFs to converge at the continuity points of the reference CCDF. Consequently, the visible difference near the mass at zero does not imply a comparably large difference in harvested power or in the conditional secrecy rate. For this channel state, the mean absolute envelope-power error falls from $0.1$ at 16 tones to less than $0.01$ at 512 tones.

\begin{table}[t]\centering
\caption{ASR (bits/channel use) at $M\approx1.82$. Adaptive multisine targets may use up to three power levels.}
\label{tab:gaussmultitone}
\footnotesize\setlength{\tabcolsep}{2.6pt}
\begin{tabular}{|l|r|r|r|}\hline
Design & Median $c$ & Mean PAPR & ASR \\ \hline
Constant envelope & -- & 1 & 0.565 \\ \hline
Gaussian, adaptive clipping & 1.35 & 1.19 & 0.5939 \\ \hline
16-tone fixed coefficients & 0.92 & 1.26 & 0.5915 \\ \hline
Full weighted ZC (fixed) & 0.92 & 1.26 & 0.5915 \\ \hline
16-tone adaptive multisine & -- & 1.28 & 0.6073 \\ \hline
32-tone adaptive multisine & -- & 1.29 & 0.6107 \\ \hline
64-tone adaptive multisine & -- & 1.3 & 0.6127 \\ \hline
128-tone adaptive multisine & -- & 1.3 & 0.6138 \\ \hline
256-tone adaptive multisine & -- & 1.3 & 0.6144 \\ \hline
512-tone adaptive multisine & -- & 1.3 & 0.6147 \\ \hline
Optimized two levels & -- & -- & 0.615 \\ \hline
Up to three levels & -- & -- & 0.6151 \\ \hline
\end{tabular}
\par\vspace{1pt}{\scriptsize Clip medians exclude constant-envelope selections. All finite-waveform candidates meet the stated sampled or analytical peak constraint.}
\end{table}

Under the assumed model, any continuously constant-envelope waveform has the same harvested outputs. The resulting reference ASR is approximately $0.57$ bits/channel use (Table~\ref{tab:gaussmultitone}), whether the waveform is a sinusoid, an ideal constant-envelope chirp, or another continuously constant-envelope signal. In the Gaussian and \emph{fixed-coefficient} 16-tone families, a nonconstant clipped member is selected in $28.77\%$ and $34.97\%$ of channel states, respectively. Otherwise, the constant-envelope member is used. The CSI-adaptive Fej\'er waveforms require no clipping. Their mean PAPRs are $1.28$ at 16 tones and approximately $1.3$ at the larger tone counts of 64 through 512. The spectral-factorization check for 16 tones reproduces the smoothed analytical power profile to numerical precision, rather than reproducing the original discrete-level target exactly. The complete weighted ZC basis matches unrestricted multisine to numerical precision, as established in Section~\ref{sec:zc-basis-analysis}. This equality does not extend to prescribed ZC-phase or conventional constant-envelope sequences. Figure~\ref{fig:gaussmultitone} does not include the restricted ZC-phase results because the separate experiment below uses different rectifier responses and channel assumptions. In particular, that experiment averages only over Eve fading, whereas the present comparison averages over all 6 links. For the clipped baseline, 16 tones describe the input before clipping, not the bandwidth of its output. In contrast, a degree-$n$ Fej\'er power profile can be realized without clipping using at most $n+1$ tones, as established in Theorem~\ref{thm:multitone-density}. The finite search identifies a baseline, not a globally optimal tone count.

\begin{figure}[!t]\centering
\includegraphics[width=0.9\columnwidth]{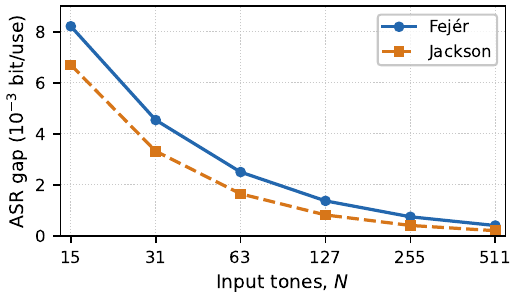}
\caption{Gap in average secrecy rate to the up-to-three-level distribution benchmark for peak-feasible Fej\'er and Jackson synthesis.}
\label{fig:jackson-gap}
\end{figure}

\subsubsection{Fej\'er and Jackson Convergence}
Figure~\ref{fig:jackson-gap} compares peak-feasible Fej\'er and Jackson realizations of the same channel-dependent up-to-three-level distribution benchmark. Each waveform is designed for the stated instantaneous channel information, then its secrecy rate is averaged over fading. The vertical axis shows the average secrecy-rate gap to the distribution benchmark, not an upper bound on the $L^1$ power-profile approximation error. Both curves use $M\approx1.82$ and the same input-tone budget at every comparison. We use odd tone budgets because the Jackson power polynomial of degree $2m-2$ requires at most $2m-1$ tones, allowing a comparison at equal tone counts. Relative to the same distribution benchmark, the Fej\'er and Jackson rate gaps fall from $1.34\%$ and $1.09\%$ at 15 tones to $0.07\%$ and $0.03\%$ at 511 tones, respectively. At 63 tones, the corresponding gaps are $0.41\%$ and $0.27\%$. These relative gaps complement the absolute-rate bound in (\ref{eq:finite-tone-rate-gap}). For the joint Rayleigh example, the fading-average upper bound is approximately $270/N$ bits/channel use, or $0.53$ bits/channel use at 512 tones. For the sensitivity-and-saturation example below, the corresponding constant is approximately $763$, giving a bound of $1.49$ bits/channel use at 512 tones. These estimates are much larger than the observed numerical gaps and should be interpreted as convergence bounds rather than tone-count recommendations. Jackson's squared kernel suppresses contributions from distant target intervals when smoothing a level transition. Both constructions preserve the mean and respect the same peak cap. The diminishing absolute separation therefore measures the effect of the smoothing choice on the harvested-power pair and its resulting secrecy rate. This ordering is observed for the tested tone budgets and does not imply finite-tone global optimality or superiority in every channel state.

\subsubsection{Fixed Mean and Absolute Peak Constraints}
The equal-mean constraint in Fig.~\ref{fig:gaussmultitone} is different from an absolute radiated-output peak $P_{\rm pk}$ with a variable mean, as formalized in~(\ref{eq:pa_clip})--(\ref{eq:pa_harvest}). We recompute these examples using the same fading states as in Fig.~\ref{fig:gaussmultitone} and $P_{\rm pk}=1.82Q_{\rm ref}$. Under fixed radiated mean $Q_{\rm ref}$, the two-level grid reference and clipped Gaussian give $0.62$ and $0.59$ bits/channel use. Under only the absolute output peak, always using a constant-envelope output at full peak gives $0.59$ bits/channel use. Selecting the beacon's constant-envelope output level in each fading state gives $0.69$ bits/channel use, at mean radiated output power $0.89Q_{\rm ref}$, and does not use the full peak in $67.5\%$ of channel states. A Gaussian clipped and rescaled to reach the permitted peak gives $0.63$ bits/channel use when its threshold is optimized per fade, at mean radiated output power $1.59Q_{\rm ref}$. Because their mean radiated powers differ, the fixed-peak results must not be read as equal-mean-power or equal-consumed-power gains. In all cases, the uplink powers are determined by the energy harvested from the selected beacon waveform. The results assume ideal radiated output and memoryless harvesting, not actual PA efficiency, spectral-mask compliance, or global waveform optimization.

\subsubsection{Two-Level Profile Approximation}
We evaluate the same Fej\'er construction without clipping for CSI-adaptive two-level targets. Table~\ref{tab:fejer-restored} reports ASR, the paired gap to the two-level grid reference, the mean $L^1$ power-profile approximation error, and its mean analytical upper bound for 16 to 257 tones, including adjacent degrees at small budgets. As the smoothing order $n$ increases, the $n+1$-tone waveforms approach the target transitions more closely, the power-profile error decreases, and the ASR increases. Spectral factorization reproduces the smoothed profile to numerical precision. The last two columns give the fading averages of $\|T_n-T^\star\|_1$ and the smaller of the bounds in (\ref{eq:fejer-bv-error}) and (\ref{eq:multitone-error}), respectively, with $n=N-1$. Neither column measures the secrecy-rate gap.
\begin{table}[t]\centering
\caption{Fej\'er convergence for the two-level target.}
\label{tab:fejer-restored}
\footnotesize\setlength{\tabcolsep}{2.5pt}
\begin{tabular}{|r|r|r|r|r|}\hline
Tones & ASR & Rate gap & Mean $L^1$ error & Mean $L^1$ error bound \\\hline
16 & 0.6073 & 0.0077 & 0.0377 & 0.1957 \\\hline
17 & 0.6077 & 0.0074 & 0.0359 & 0.1895 \\\hline
64 & 0.6126 & 0.0024 & 0.0121 & 0.0867 \\\hline
65 & 0.6126 & 0.0024 & 0.012 & 0.0857 \\\hline
257 & 0.6143 & 0.0007 & 0.0037 & 0.0280 \\\hline
\end{tabular}
\end{table}

\begin{figure}[t]
\centering
\includegraphics[width=0.83\columnwidth]{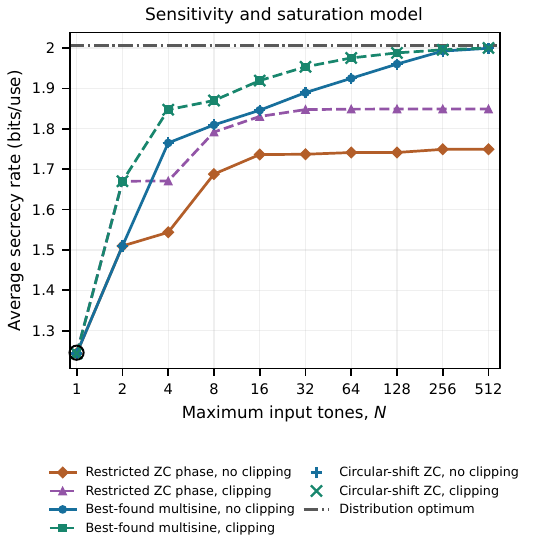}
\caption{Average secrecy rate over Eve fading versus input-tone budget, with equal mean power and sampled peak cap $M=4$. Restricted ZC-phase and unrestricted multisine searches include unclipped and optionally clipped candidates. The unrestricted search also includes constructive Fourier candidates. Full weighted ZC-basis markers overlap multisine. The dash-dotted line gives the fading average of the distribution-level optimum. The open circle at $N=1$ gives the exact ASR from (\ref{eq:asrstatclosed}). Finite searches report the best candidates found under sampled peak constraints. Continuous-time peak feasibility and global optimality require separate analysis.}
\label{fig:avg_realization_optimal}
\end{figure}

\subsubsection{ZC Phase Constraints and Multisine Clipping}\label{sec:mcmean}
We compare restricted ZC phases with independently selectable multisine phases using the sensitivity-and-saturation rectifier response in (\ref{eq:hardf}) and a sampled peak constraint. The common normalized peak cap is $M=4$. The normalized source and jammer activation and saturation thresholds $(\eta_i/x_i,\zeta_i/x_i)$ are $(0.9,1.27)$ and $(2.4,3.9)$, respectively, with uplink-power scales $(\rho_S,\rho_J)=(2.75,5)$. Bob's gains are $(a,\beta)=(4.9,0.26)$. Eve's source and jammer gains are independently exponential with means $\bar b=1.65$ and $\bar d=2.1$. Instantaneous Eve CSI is available to the charging-waveform controller. Unlike Fig.~\ref{fig:gaussmultitone}, this separate experiment randomizes only Eve gains while holding the other link gains fixed.

{We compare the coefficient families in Table~\ref{tab:zc-families} under the same mean and peak constraints. For each unrestricted coefficient vector, we also reconstruct the waveform using the complete cyclic-shift ZC basis~(\ref{eq:zc-basis-map}). Conventional ZC provides a one-level reference only if its radiated continuous-time envelope has constant power.

For each family, candidates without clipping must satisfy the sampled peak cap. With clipping allowed, the same candidates and additional clipped outputs are tested after equal-mean normalization. All curves with optional clipping are therefore at least as high as their corresponding unclipped curves. Since clipping creates additional spectral components, $N$ denotes the number of \emph{input} tones before clipping, not a bound on the output bandwidth. The search tests all coprime ZC roots at small tone counts and at most $64$ stratified roots at larger counts. Each root is combined with deterministic and randomized positive amplitude masks. The unrestricted search also evaluates multiple free phase profiles per mask, with 9 normalized clipping thresholds. All candidate envelope distributions are computed from time-domain waveforms generated using the inverse fast Fourier transform (IFFT). The unrestricted search pool contains the tested restricted candidates, additional amplitude and phase choices, and tapered Fourier approximations to optimized three-level targets.

For every evaluated Eve channel, the highest secrecy rate among the candidate waveforms is selected before averaging over Eve fading. Designs with at most $N$ input tones retain all feasible candidates from smaller tone budgets. The dash-dotted reference is the average over Eve fading of the secrecy rate optimized separately for each channel state over the distribution-level harvested-power region. The numerical curves report the best rates found under a sampled peak constraint. Exact continuous-time feasibility and global fixed-tone optimality require separate analysis. In particular, the apparent restricted-ZC gap cannot be extrapolated to $N\to\infty$.}

\begin{figure*}[!t]
\centering
\includegraphics[width=0.94\textwidth]{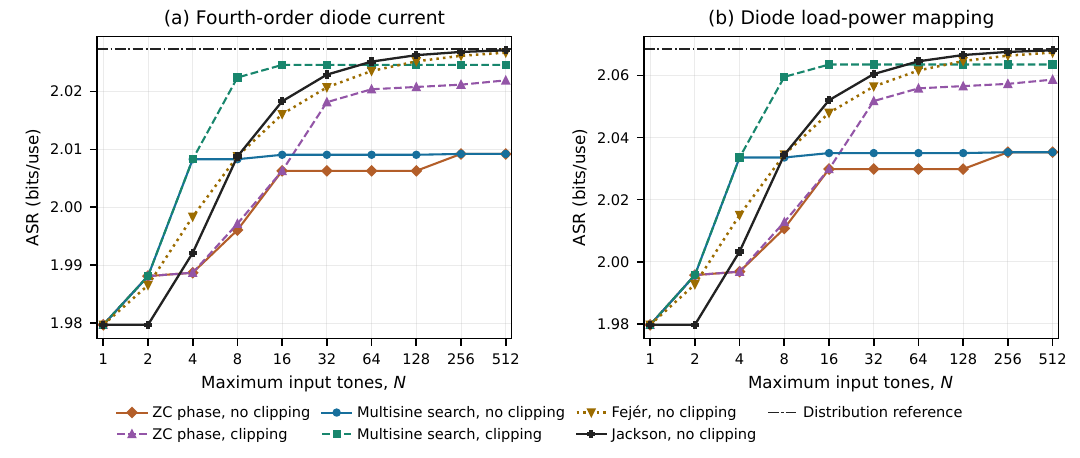}
\caption{Diode-model ASR with peak cap $M=4$. The finite searches use sampled peak tests. Fej\'er and Jackson constructions satisfy the continuous-time peak cap without clipping. All curves in each panel use the same Eve-channel realizations and distribution reference. The complete weighted ZC basis coincides with unrestricted multisine.}
\label{fig:diode-zc-multitone}
\end{figure*}

{Figure~\ref{fig:avg_realization_optimal} shows unrestricted multisine curves in blue (unclipped) and green (optional clipping). Markers show full ZC-basis reconstructions at the unrestricted multisine values, as predicted by the exact coefficient mapping. The restricted ZC-phase curves are separate. At $N=2$, the phase families give the same envelope-power distributions up to a time translation, which explains their exact two-tone equivalence under a common amplitude and clipping choice. With a single tone, every candidate has constant power and the simulated curves coincide at about $1.24$ bits/channel use. Equation~(\ref{eq:asrstatclosed}) gives $1.25$ bits/channel use, shown by the open circle at $N=1$. The small difference is consistent with sampling variation. With 2 tones, beating creates an adjustable envelope and optional clipping raises the rate from $1.51$ to $1.67$ bits/channel use in both families. The first visible separation between phase families occurs at 4 tones. With clipping allowed, the unrestricted search reaches $1.85$ bits/channel use while the restricted search remains near $1.67$. At 16 tones, optional clipping raises the average secrecy rate from $1.74$ to $1.83$ bits/channel use for restricted ZC phases and from $1.85$ to $1.92$ bits/channel use for unrestricted multisine. Relative to each family's unclipped rate, the gains are $5.43\%$ and $3.98\%$, respectively. The restricted design gains more from clipping. Even without clipping, the unrestricted multisine achieves a higher rate than the restricted design with clipping allowed. Holding the radiated mean fixed still permits different fractions of the waveform period to fall above the jammer activation threshold or beyond source saturation. These fractions govern the two harvested outputs. At larger tone counts, changing the ZC root and tone amplitudes can alter aperiodic coefficient correlations and the harvested-power tradeoff. The one-level constant-envelope benchmark is unchanged by ideal equal-mean clipping.

Clipping can increase secrecy for the sensitivity-and-saturation rectifiers, even though it cannot increase the normalized second moment of a \emph{fixed} waveform according to~(\ref{eq:zc-clipping-monotonic}). The reason is that the objectives and candidate sets differ. The 4th-order harvest model favors higher power variance in its weak-input validity range, while the saturated-source and sensitivity-limited jammer respond differently to the full normalized power distribution. The clipped and unclipped designs are separately searched under the same radiated-output mean. At $N=512$, restricted ZC-phase yields $1.75$ bits/channel use without clipping and $1.85$ bits/channel use with clipping allowed. Both unrestricted multisine and the independently reconstructed full circular-shift ZC basis achieve $2$ bits/channel use without clipping and $2$ bits/channel use when clipping is allowed, against the distribution benchmark $2.01$ bits/channel use. The unrestricted clipping gain falls from about $0.05$ bits/channel use at 64 tones to less than $0.01$ bits/channel use at 512. The restricted curves flatten much earlier, retaining a separation of about $0.1$ bits/channel use at 512 tones. A plateau records the best candidates retained at successive budgets. Independent ZC-basis reconstruction agrees with the unrestricted coefficients to numerical precision. All reported finite-tone coefficients are candidates selected by the finite search, and the restricted ZC-phase gap is not an established asymptotic limit. The full ZC-basis zero-gap limit instead follows from the unrestricted multisine construction through~(\ref{eq:zc-basis-limit}).

{\emph{High-PAPR harvesting versus secrecy-aware clipping.} Clerckx and Bayguzina~\cite{clerckx16} demonstrate that larger higher-order power moments can improve weak-input rectification. In the 4th-order model, $H_i=A_i+B_iv$ increases with $v=\E[T^2]$ for $B_i>0$, but PAPR does not uniquely determine $v$. On the positive secrecy-rate branch, the corresponding derivative is
\begin{equation}\label{eq:secrecy-v-derivative}
\frac{d\Rsec}{dv}=\rho_SB_SR_S+\rho_JB_JR_J,
\end{equation}
where $R_J<0$ when the rate at Bob decreases faster with jammer power than the rate at Eve. With sensitivity and saturation, the entire power distribution matters. Therefore, clipping can improve secrecy at small $N$ by changing the time spent at useful source and jammer power levels, even if the unmodified waveform already satisfies the PAPR cap. Clipping also creates output spectral components beyond the $N$ input tones.

At large $N$, the peak-feasible unclipped Fej\'er construction approaches the distribution optimum. Equation~(\ref{eq:clip-advantage-vanishes}) then proves that the \emph{globally optimized} unrestricted clipping gain tends to zero. The nearly coincident blue and green high-$N$ curves support this prediction, but remain finite-search results. No analogous vanishing-gain theorem is established for the restricted ZC-phase family. Thus, the benefit of larger moments for weak-input WPT does not imply that clipping always harms secrecy.}

As explained in Section~\ref{sec:zc-moments-clipping}, arbitrary amplitude modulation of ZC phases is not an independent envelope design and is therefore not plotted separately.}

\subsubsection{Diode-Model Waveform Comparison}\label{sec:diode-waveform-numerics}

{
Figure~\ref{fig:diode-zc-multitone} compares the 4th-order current metric and the load-consistent diode model using independently generated waveform candidates. These experiments are separate from the sensitivity-and-saturation results of Fig.~\ref{fig:avg_realization_optimal}. We assume $R_a=50\,\Omega$, $R_L=10\,\mathrm{k}\Omega$, $I_0=5\,\mu\mathrm{A}$, diode ideality $n=1.05$, and thermal voltage $V_T=25.86\,\mathrm{mV}$. The received mean RF powers are $P_{\rm RF,S}=3\,\mu\mathrm{W}$ and $P_{\rm RF,J}=7\,\mu\mathrm{W}$. For comparison in noise-normalized uplink units, we select $S(1)=1.7$ and $J(1)=1.2$. These effective normalization constants are illustrative rather than measured charging-to-uplink conversion efficiencies. Bob's gains are $a=4.9$ and $\beta=0.26$, while the independent Rayleigh Eve power gains have means $\bar b=1.65$ and $\bar d=2.1$. Each curve averages the channel-conditioned best candidate rate over Eve fading. The peak cap is $M=4$, with the same radiated mean power for all candidates.

For the current-metric comparison, $S(v)=1.7(d_{S0}+d_{S1}v)/(d_{S0}+d_{S1})$ and $J(v)=1.2(d_{J0}+d_{J1}v)/(d_{J0}+d_{J1})$, with $d_{i0},d_{i1}$ defined in~(\ref{eq:diode-coeff}). For the load-power comparison, we use the diode current $I_i(v)$ in~(\ref{eq:diode-lambert}) with $S(v)=1.7[I_S(v)/I_S(1)]^2$ and $J(v)=1.2[I_J(v)/I_J(1)]^2$. The panels apply different rectifier output mappings under the same channel model. Both panels have a one-tone ASR of $1.98$ bits/channel use because $T=1$ and $v=1$ give the same calibrated uplink powers under the common channel model. For $v>1$, the mappings generally predict different changes in those powers. In particular, the load-power calculation squares a current ratio separately for each rectifier. The distribution references are $2.03$ and $2.07$ bits/channel use for the current and load-power mappings, respectively, under this calibration. The horizontal reference is obtained by optimizing the secrecy rate for each channel state over the full admissible moment interval $1\le v\le4$ and then averaging over Eve fading.

The original finite searches use sampled peak tests. The complete weighted ZC basis yields the unrestricted multisine curves. At 512 tones, the best-found unclipped ASRs are about $2.01$ and $2.04$ bits/channel use in panels (a) and (b), increasing to $2.02$ and $2.06$ bits/channel use with optional clipping. The clipped unrestricted curves are nearly flat from 16 tones onward. The restricted clipping-allowed curves improve between 16 and 32 tones. The persistent gaps motivate a constructive search over the feasible moment interval.

To address this limitation, construct a mean-one rectangular power profile of height $M$ and duty cycle $1/M$. Let $T_K$ be its Fej\'er- or Jackson-smoothed version using a unit-mean nonnegative kernel of degree at most $N-1$. For Jackson, use the largest odd tone count no greater than $N$, with constant power for $N<3$. The profile $1+\alpha_K(T_K-1)$, $0\le\alpha_K\le1$, preserves mean and peak feasibility. By Parseval's identity its second moment is $1+\alpha_K^2(v_K-1)$, where $v_K=1+2\sum_{k=1}^{N-1}|\widehat K(k)\operatorname{sinc}(k/M)|^2$, $\widehat K(k)$ is the normalized kernel coefficient (zero beyond its degree), and $\operatorname{sinc}(x)=\sin(\pi x)/(\pi x)$. Spectral factorization realizes each profile with at most $N$ tones. We select the best moment on a grid over $[1,v_K]$ for each channel state, including both endpoints, and average the resulting rates. The distribution reference uses the same fading realizations and optimization over $[1,M]$.

At 512 tones, Jackson smoothing reaches $v_K=3.98$, and the ASR is within $0.01\%$ and $0.02\%$ of the corresponding numerical distribution references. The gap to each corresponding reference contracts with the tone budget. Since the two diode mappings are continuous in $v$, the convergence $v_K\to M$ also establishes a vanishing optimal clipping advantage for these models, consistent with~(\ref{eq:clip-advantage-vanishes}). Stronger clipping of a fixed input cannot increase its second moment, but can make an otherwise peak-infeasible candidate admissible. The deterministic construction approaches the distribution benchmark without clipping.}

\section{Conclusion}\label{sec:conclusion}
For continuous memoryless rectifiers, a one-dimensional search along the upper source-harvest boundary yields a globally optimal charging-power distribution with at most three power levels. Affine 4th- and 6th-order and piecewise rectifiers admit finite-candidate solutions with known gains, including boundary polynomials of degree at most six for the 6th-order model. The diode load-power model retains its scalar or two-moment formulation. The harvest-boundary approach also yields exact conditional ASR and SOP optimization with statistical Eve CSI. With aged CSI, the single aged jammer link admits polynomial-root optimization of degree at most six on piecewise-affine boundaries (five for a saturated source), while the two-aged-link SOP series has a bounded truncation error. At $M=4$ and $r=0.8$ bits/channel use, distribution optimization reduces SOP from $15.52\%$ for optimized Gaussian clipping to $9.87\%$. We also characterize the minimum peak for attaining the source-saturated secrecy bound under the stated assumptions, high-SNR outage limits, absolute PA output-peak constraints, and multiple harvesting nodes. Without Eve CSI or statistics, the boundary supports constrained Bob-rate maximization but cannot guarantee secrecy.

Fej\'er and Jackson smoothing with spectral factorization achieve peak-feasible finite-tone synthesis, with bounded-variation approximation errors of $O((\log N)/N)$ and $O(1/N)$, respectively. At 63 tones, the corresponding ASRs are within $0.41\%$ and $0.27\%$ of the grid-optimized benchmark, with both gaps at most $0.07\%$ at 511 tones. A complete weighted circular-shift ZC basis spans the unrestricted multisine space, whereas prescribed ZC phases restrict the envelope. At 16 input tones in the sensitivity-and-saturation example, optional clipping improves the best-found unrestricted and restricted ZC-phase ASRs from $1.85$ to $1.92$ and from $1.74$ to $1.83$ bits/channel use, respectively. Under Lipschitz rectifier responses and known gains, the distribution-optimality gap and optimal unrestricted clipping advantage have inverse-tone-count upper bounds, extending to ASR under the stated integrability condition. Although conservative, these bounds establish that clipping is not required for asymptotic optimality or peak feasibility. Future work can address frequency-selective charging, rectifier memory, and joint PA-efficiency and emission-mask constraints.

\begin{IEEEbiography}[{\includegraphics[width=1in,height=1.25in,clip,keepaspectratio]{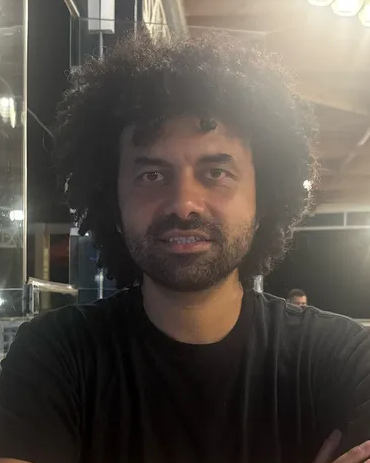}}]{Ahmed El Shafie} (Senior Member, IEEE) received the Ph.D. degree in electrical engineering from The University of Texas at Dallas, USA, in 2018.

He is currently a Wireless Systems Engineer with Apple Inc., San Diego, CA, USA. From February 2018 to March 2023, he was a Senior/Staff Systems Engineer with Qualcomm Technologies, Inc., San Diego, where he contributed to product development and represented Qualcomm as a research and development delegate in the Third Generation Partnership Project (3GPP) Radio Access Network Working Group 1 (RAN1). He is a named inventor on 420 granted U.S. patents and more than 690 U.S. patent applications, with over 1,000 patent applications worldwide.

He received the 2026 IEEE Communications Society Exemplary Editor Award for \emph{IEEE Communications Surveys \& Tutorials}, the David Daniel Best Doctoral Thesis Award in 2018, the Jonsson School Industrial Advisory Council Fellowship Award in 2017, the IEEE Transactions on Communications Exemplary Reviewer Award in 2015, 2016, and 2017, and multiple Qualcomm Star (Qualstar) Awards. He was nominated for the 2018 Council of Graduate Schools (CGS)/ProQuest Distinguished Dissertation Award.

He currently serves as an Editor of the \emph{IEEE Transactions on Communications}, as an Editor and Senior Editor of the \emph{IEEE Communications Letters}, and as an Editor of the \emph{IEEE Communications Surveys \& Tutorials} and the \emph{IEEE Internet of Things Journal}. He has also served as an Editor of \emph{Physical Communications}, the \emph{IEEE Open Journal of the Communications Society}, and \emph{Transactions on Emerging Telecommunications Technologies}, and as a Guest Editor of the \emph{IEEE Transactions on Cognitive Communications and Networking} and the \emph{IEEE Journal on Selected Areas in Communications}.

His research interests include massive multiple-input multiple-output (MIMO), MIMO orthogonal frequency-division multiplexing (MIMO-OFDM), physical-layer security, simultaneous wireless information and power transfer (SWIPT), reconfigurable intelligent surfaces and intelligent reflecting surfaces (RIS/IRS), cooperative communications, full-duplex systems, resource allocation, compressive sensing, power-line communications, communication networks, and performance evaluation of communication systems.
\end{IEEEbiography}

\end{document}